\documentclass[10pt,onecolumn]{article}
\usepackage[a4paper, hmargin={2.8cm, 2.8cm}, vmargin={2.5cm, 2.5cm}]{geometry}

\usepackage[utf8]{inputenc}

\usepackage{amsmath} 
\numberwithin{equation}{section}
\usepackage{amssymb}  
\usepackage{amsthm}
\usepackage{amsfonts}
\usepackage{graphicx}
\usepackage{amscd,dsfont,stmaryrd}
\usepackage{cancel}
\usepackage{mathrsfs}

\usepackage{bbm}
\usepackage{url}
\usepackage{enumerate} 
\usepackage{ upgreek }
\usepackage{dsfont}
\usepackage{color}
\usepackage{subcaption}
\usepackage{comment}

\usepackage{makecell}
\usepackage{diagbox}
\usepackage{wrapfig}
\usepackage{rotating}
\usepackage{tabularx}

\usepackage{hyperref}
\hypersetup{
    colorlinks=true,
    linkcolor=blue,
    citecolor=red,
    filecolor=magenta,      
    urlcolor=cyan,
}

\newcommand{\tr}{\textnormal{Tr}}

\newcommand{\id}{\ensuremath{\mathds{1}}}

\newcommand{\cA}{\mathcal{A}}

\newcommand{\cC}{\mathcal{C}}
\newcommand{\cD}{\mathcal{D}}

\newcommand{\cH}{\mathcal{H}}

\newcommand{\cK}{\mathcal{K}}
\newcommand{\cL}{\mathcal{L}}
\newcommand{\cM}{\mathcal{M}}

\newcommand{\cP}{\mathcal{P}}
\newcommand{\cQ}{\mathcal{Q}}

\newcommand{\cU}{\mathcal{U}}
\newcommand{\cV}{\mathcal{V}}

\newcommand{\scD}{\mathscr{D}}

\newcommand{\scM}{\mathscr{M}}

\newcommand{\niton}{\not\owns}

\newcommand{\ba}{{\boldsymbol \alpha}}
\newcommand{\bb}{{\boldsymbol \beta}}

\def\beq{\begin{equation}}
\def\eeq{\end{equation}}
\def\bq{\begin{quote}}
\def\eq{\end{quote}}
\def\ben{\begin{enumerate}}
\def\een{\end{enumerate}}
\def\bit{\begin{itemize}}
\def\eit{\end{itemize}}

\def\r|{\right|}

\def\one{\id}
\def\bu{{\bf u}}
\def\bv{{\bf v}}

\newcommand\C{\mathbbm{C}}

\newcommand\R{\mathbbm{R}}

\newcommand\N{\mathbbm{N}}

\newcommand{\U}{\mathcal{U}}

\theoremstyle{plain}
\newtheorem{thm}{Theorem}[section]
\newtheorem{lem}[thm]{Lemma}
\newtheorem{cor}[thm]{Corollary}

\newtheorem{defn}[thm]{Definition}

\theoremstyle{definition}

\newtheorem{rem}{Remark}[section]

\renewcommand{\leq}{\leqslant}
\renewcommand{\geq}{\geqslant}

\begin{document}

\title{Non-equilibrium steady states  and long-time behavior of a boundary driven fermion system}

\author{Eric A. Carlen\footnote{Department of Mathematics, Rutgers University, Piscataway, NJ 08854-8019 USA}, \ 
David A. Huse\footnote{Department of Physics, Princeton University, Princeton, NJ 08544, USA}\ \  and\   Joel L. Lebowitz
\footnote{Departments of Mathematics and Physics, Rutgers University, Piscataway, NJ 08854-8019 USA} 
}

\maketitle

\begin{abstract} We study a one-dimensional system of noninteracting fermions on $N$ sites with nearest-neighbor hopping that is coupled to a reservoir acting directly on the two leftmost sites. The interaction with the reservoir is modeled by a Lindbladian dissipator, and hence the evolution of the states of the system is described by a Lindblad generator $\cL_\gamma \rho  = -i[\widehat{H},\rho] + \gamma \cD\rho$ where $\gamma$ is a coupling constant. We are interested in the steady states and long time behavior of non-stationary solutions of the corresponding Lindblad equation. We choose $\widehat{H}$ and $\cD$ so that both can be diagonalized explicitly, but so that they do not commute, and thus it is not so simple to diagonalize $\cL_\gamma$.  For the system we describe below, we find for all $N$ and all $\gamma$ a unique steady state $\bar\rho_\gamma$, and we prove the existence of non-zero currents in the non-equilibrium steady state $\bar\rho_\gamma$; these currents carry energy and other two-site coherences.  
We also determine the full spectrum of $\cL_\gamma$ for all $\gamma$ using non-unitary second quantization. We determine the nature of $\bar\rho_\gamma$ in both the small and large coupling limits. In the large coupling limit, we obtain additional information on the long-time behavior of non-stationary solutions.  In this limit, there is a reduced dynamics on the ``bulk'' of the system for which we obtain detailed information. 
\end{abstract}

\tableofcontents

\section{Introduction}

We study a system with $N$ fermionic degrees of freedom whose dynamics is given by a Lindblad equation  for its density matrix $\rho$,
\begin{equation}\label{LINDEQ1}
\frac{{\rm d}}{{\rm d}t}\rho = - i  [\widehat{H},\rho] + \gamma \cD \rho =: \cL_\gamma \rho\ .
\end{equation}
The state space  is a Hilbert space $\cH$  of dimension $2^N$ on which there is a preferred set $\{a_1,\dots,a_N\}$ of  fermionic annihilators; that is, operators on $\cH$ satisfying the canonical anti-commutation relations (CAR)
\begin{equation}\label{CARDEF}
a_j a_k + a_ka_j = 0 \quad{\rm and}\quad a_j^\dagger a_k + a_k a_j^\dagger = \delta_{j,k}\one\ 
\end{equation}
for all $1 \leq j,k\leq N$.  

We are concerned with the steady state solutions of \eqref{LINDEQ1}, and the long-time behavior of its non-stationary solutions. We choose $\widehat{H}$ and $\cD$ so that the coherent and dissipative dynamics that they separately generate are both easy to describe in full detail, but which combine to yield a richer structure that is physically and mathematically interesting. We begin by introducing the simple components.  

For any self-adjoint $N\times N$ matrix $K$, define the self-adjoint operator $\widehat{K}$ on $\cH$ by 
\begin{equation}\label{QUADHAM}
\widehat{K} = \sum_{j,k=1}^N K_{j,k}a_j^\dagger a_k\ .
\end{equation}
We refer to such operators on $\cH$ as {\em quadratic Hamiltonians}, although sometimes this term is used to refer to a broader class of Hamiltonians that include terms of the form $a_ja_k$ and $a_k^\dagger a_j^\dagger$.   By the CAR, for any two self-adjoint $N\times N$ matrices $K_1,K_2$,
\begin{equation}\label{QUADHAMCOM}
i[\widehat{K_1},\widehat{K_2}] = \widehat{i[K_1,K_2]}\ .
\end{equation}
The choice $K= \one$, the $N\times N$ identity matrix, yields the {\em number operator}, which we denote by $\widehat{N}$ instead of $\widehat{\one}$:
\begin{equation}\label{NUMOPDEF}
\widehat{N} := \sum_{j=1}^N a_j^\dagger a_j\ .
\end{equation}
By \eqref{QUADHAMCOM}, every quadratic Hamiltonian commutes with the number operator. 

Let $U$ be an $N\times N$ unitary such that $ K  = U \Lambda U^\dagger$ where $\Lambda$ is the real diagonal matrix whose $j^{{\rm th}}$ diagonal entry is $\lambda_j$. That is,
${\displaystyle K_{j,k} = \sum_{\ell =1}^N\lambda_\ell  U_{j,\ell}  \overline U_{k,\ell}}$. Then defining $\{b_1,\dots,b_N\}$ by
\begin{equation}\label{NEWMODES}
b_\ell = \sum_{k=1}^N \overline U_{k,\ell} a_k\ ,
\end{equation}
one readily checks that  the set $\{b_1,\dots,b_N\}$  satisfies the CAR, and hence is another set of fermionic annihilators. We can then write 
${\displaystyle 
\widehat{K} = \sum_{\ell=1}^N \lambda_\ell b_\ell^\dagger b_\ell}$
which displays $\widehat{K}$ as the Hamiltonian of a system of non-interacting fermions.  For this reason, the dynamics described by $\cL_\gamma$ is trivial for $\gamma =0$ for any choice of the quadratic Hamiltonain $\widehat{H}$.  Here we focus on  the standard nearest neighbor hopping Hamiltonians $\widehat{H}$ 
where
\begin{equation}\label{SYMH}
H_{j,k} := \begin{cases} -1 & |j-k|=1\\ 
\phantom{-}0 & {\rm otherwise}\end{cases}\ 
\end{equation} 
 in which case
\begin{equation}\label{WHATHDEF}
 \widehat{H} = - \sum_{j=1}^{N-1} (a_j^\dagger a_{j+1} + a_{j+1}^\dagger a_j)\ .
\end{equation}
Define the super-operator $\cK$ on $\cL(\cH)$, the space of all linear operators on $\cH$, by 
\begin{equation}\label{KOPDEF}
\cK(X) = -i[\widehat{H},X] \quad{\rm so \ that}\quad \cL_\gamma = \cK + \gamma \cD\ .
\end{equation}
It is easy to explicitly diagonalize $H$ (see Lemma~\ref{HAMSYMDIAG}), and therefore it is easy to explicitly diagonalize $\widehat{H}$ (see Lemma~\ref{HPSPECDECN}), and therefore  $\cK$.

The dissipator $\cD$ in \eqref{LINDEQ1} is built out of another set $\{c_1,\dots,c_N\}$  of annihilators related to the $\{a_1,\dots,a_N\}$ as in \eqref{NEWMODES} for a specific choice of $U$, but
to avoid trivialities,  we {\em do not} choose $U$ so that it diagonalizes $H$. We shall always take $N\geq 3$ and the  dissipator $\cD$ will act non-trivially only on the first two fermionic degrees of freedom. The phenomena that we investigate here would not occur if the dissipation acted only on a single degree of freedom, and two is the first case of interest. We focus on it for the rest of the introduction.  

Let $U$ be any unitary whose lower right $(N-2)\times (N-2)$ block is the identity matrix; we call such a unitary {\em admissible}.  Then for $j = 1,\dots,N$ define 
\begin{equation}\label{UTRANS}
c_j := \sum_{k=1}^N \overline{U_{k,j}}a_k\ .
\end{equation}
By the admissibility  requirement imposed on $U$, $c_j =a_j$ for all $j\geq 3$. 

Fix parameter $\mu_1,\mu_2\in [0,1]$ and define
\begin{equation}\label{MEHLERG1B}
\cD_{j,\mu_j}(\rho) :=  \mu_j\left(2 c_j^\dagger \rho  c_j -( c_j  c_j^\dagger\rho + \rho  c_j c_j^\dagger)\right)  + (1-\mu_j)\left(2 c_j \rho  c_j^\dagger -
( c_j^\dagger  c_j\rho + \rho c_j^\dagger c_j)\right)\ .
\end{equation}
Note that $\cD_{j,\mu_j}$ is a convex combination of $\cD_{j,0}$ and $\cD_{j,1}$. It is easy to see from the CAR that 
$ \cD_{j,0}(c_jc_j^\dagger) = \cD_{j,1}(c_j^\dagger c_j) = 0$. The dissipator $\cD_{j,0}$ drives the system towards a state in which the $j^{{\rm th}}$ $c$-mode is  fully un-occupied, while 
 $\cD_{j,1}$ drives it towards a state in which the $j^{{\rm th}}$ $c$-mode is fully occupied.
 In the bosonic analog,  studied in quantum optics, the corresponding Lindblad generators  are called  ``attenuators'' and ``amplifiers'', although in the bosonic setting 
there is no upper bound on the occupation so that pure amplifiers have no steady  state.

 Let $U$ and $V$ be two admissible unitaries.  We say that they are {\em equivalent} in case $UV^\dagger$ is diagonal. This is the case if and only if the sets of annihilators defined in terms of 
 $U$ and $V$ through \eqref{UTRANS} differ only by phases. It is clear from \eqref{MEHLERG1B} that the phases drop out in forming $\cD_{1,\mu_1}$ and $\cD_{2,\mu_2}$, and so 
 equivalent unitaries lead to the same generators.  

Let $\cU$ denote any equivalence class of admissible unitaires, and let $\{c_1,\dots,c_N\}$ be  given by \eqref{UTRANS}. Let $\mu_1,\mu_2\in [0,1]$, and then let  $\cD_{1,\mu_1}$ and 
$\cD_{2,\mu_2}$ be given by  \eqref{MEHLERG1B}. Then for $r_1,r_2>0$ we can form $r_1\cD_{1,\mu_1} + r_2\cD_{2\,\mu_2}$, except it will be convenient to 
normalize the 
strength of the dissipator by requiring $r_1+r_2 =2$; we can absorb a factor of $\frac{r_1+r_2}{2}$  into the coupling constant $\gamma$ in \eqref{LINDEQ1}, 
so that this entails no loss of generality.  Therefore, fix $\lambda \in (0,1)$ and define 
\begin{equation}\label{GENDISSDEFN}
\cD_{\cU,\mu_1,\mu_2,\lambda}  := 2\lambda \cD_{1,\mu_1} + 2(1-\lambda)\cD_{2\,\mu_2}\ .
\end{equation}

For two fermionic degrees of freedom, the  Lindblad dissipators that we have just introduced are the femionic analogs of the generators of the classical Mehler (oscilator) semigroups first studied by Mehler in 1866 \cite{M66}, 
who showed how they can all be diagonalized in terms of Hermite polynomials.  The fermionic analog is a true analog; the dissipators  \eqref{GENDISSDEFN} can all be explicitly 
diagonalized using fermionic analogs of Hermite polynomials. This is discussed Appendix~\ref{GIGSTATESAPP}.

Many of our considerations apply to this full range of  dissipators, but we single out a particular extreme case that we shall investigate in particular detail. Choose $U$ to be the $N\times N$ unitary whose  upper-left $2\times2$ block is 
\begin{equation}\label{UPLEFBLOCK}
\frac{1}{\sqrt{2}}\left[\begin{array}{cc}1 & \phantom{-}1\\ 1 & -1\end{array}\right]\ ,
\end{equation}
 and  whose lower right $(N-2)\times (N-2)$ block is the identity. 
Then take $\lambda =\frac12$, $\mu_1 = 1$ and $\mu_2 =0$, so that with this choice of $U$, \eqref{GENDISSDEFN}
becomes 
\begin{equation}\label{AMPATENINT}
\cD(\rho)  = \left(2 c_1^\dagger \rho  c_1 -( c_1  c_1^\dagger\rho + \rho  c_1 c_1^\dagger) \right)\  +  \ 
\left(\cD_2(\rho) := 2 c_2 \rho  c_2^\dagger -( c_2^\dagger  c_2 \rho + \rho c_2^\dagger c_2)\right)\ .
\end{equation}
For  any unit vector ${\boldsymbol \varPsi}\in \cH$ such that $c_1^\dagger {\boldsymbol \varPsi} = c_2 {\boldsymbol \varPsi} = 0$,
$\cD(|{\boldsymbol \varPsi}\rangle\langle {\boldsymbol \varPsi}|)= 0$, 
and it is easy to see that the general density matrix $\rho$ such that $\cD\rho =0$ is a mixture of such pure states.

Because the unitary $U$ in \eqref{UTRANS}  does not diagonalize $H$, $\cK$ and $\cD$ do not commute, and $\cL_\gamma$ has complex eigenvalues so that it does not satisfy any sort of detailed balance condition.  While it  is easy to diagonalize    $\cK$, and  also easy to diagonalize $\cD$, it is not so easy to diagonalize $\cL_\gamma$, even for relatively small values of $N$. However, the separate diagonalizations of $\cK$ and $\cD$, or rather their duals $\cK^\dagger$ and $\cD^\dagger$,  are useful for determining the eigenvalues, if not the eigenvectors,  of $\cL_\gamma$, as we show here.

Lindblad generators of the form that we consider, in which the Hamiltonian is of the form \eqref{QUADHAM} and the dissipator is a positive linear combination of attenuators and amplifiers, are well known to preserve the set $\mathfrak{S}_{GIG}$  of  {\em gauge invariant gaussian} (GIG) states, which, by definition,  is the closure of the set of density matrices of the form 
\begin{equation}\label{GIG}
\rho = \frac{1}{Z} e^{-\widehat{K}}  
\end{equation}
$\widehat{K}$ is a quadratic Hamiltonian and  $Z$ is the normalization constant.  The {\em gauge group} is the group of transformations sending the density matrix $\rho$ to the density matrix
$e^{-it \widehat{N}}\rho e^{it \widehat{N}}$, $t\in\R$, where $\widehat{N}$ is the number operator. Because $\widehat{N}$ commutes with every quadratic Hamiltonian, when $\rho$ has the from 
\eqref{GIG}, then for all $t\in \R$, $e^{-it \widehat{N}}\rho e^{it \widehat{N}} = \rho$, and this is the gauge invariance referenced in the name.

There is a larger class of non-gauge invariant Gaussian density matrices, which is also the closure of the set of density matrices of the form $\frac{1}{Z}e^{-\widetilde{H}}$ except that in  this case 
$\widetilde{H}$ is a self-adjoint quadratic expression involving terms of the form $a_ja_k$ and  $a_k^\dagger a_j^\dagger$ as well as $a_j^\dagger a_k$. 
There is also a class of Lindblad generators that preserves this wider class of fermionic gaussian density states, and the spectral theory of these generators has been  studied by Prosen and others \cite{BZ22,Pr08,Pr10}. However, in the gauge invariant case there are more specialized tools available  \cite{C26,DFP08,FR80} that we shall take advantage of. Appendix~\ref{GIGSTATESAPP} provides a self-contained account of the facts concerning GIG states and their evolution that we use here, and Appendix~\ref{NUSQAPP} explains the  non-unitary second quantization method that we employ to determine the spectrum of $\cL_\gamma$.

As recalled in  Appendix~\ref{GIGSTATESAPP}, by Wick's Theorem, a GIG state is completely determined by its covariance, or {\em symbol}, which is the $N\times N$ matrix $Q(\rho)$ given by
\begin{equation}\label{COVRHODEF}
Q(\rho)_{j,k} = \tau(\rho a_k^\dagger a_j)
\end{equation}
and $\tau$ is the normalized trace.   (It is convenenient in the fermionic setting to normalize density matrices so that $\tau(\rho) =1$, and we do so here).   The symbol $Q(\rho)$ is essentially the two-point correlation function of $\rho$, but note the switch in the order of indices in \eqref{COVRHODEF}. The terminology is taken from the mathematical physics literature; see e.g. \cite[Section 4]{DFP08}.

It is easy to see that for any 
density matrix $\rho$, $0 \leq Q(\rho) \leq \one$. Define 
$\cQ$ to be the set of $N\times N$ matrices given by
\begin{equation}\label{QDEFN}
\cQ := \{\ Q \ :\ 0 \leq Q \leq \one \ \}\ .
\end{equation}
  Not only does the function $Q$ 
defined in \eqref{COVRHODEF} map 
${\mathfrak S}_{GIG}$ into $\cQ$, this function is one-to-one and onto. That is, the {\em symbol map} $Q$ defined in \eqref{COVRHODEF} provides a one-to-one correspondence between GIG 
density matrices and  $N\times N$ matrices $Q \in \cQ$, the {\em symbol space}. Moreover,  by Wick's Theorem, given $Q\in \cQ$, all expectations with respect to $\rho_Q$, the 
GIG state with  symbol $Q$, can be readily computed in terms of $Q$. Thus, in a very practical sense, all information about $\rho_Q$ is contained in $Q$.

Therefore, because ${\mathfrak S}_{GIG}$ is mapped into itself by $e^{t\cL_\gamma}$,  for initial data $\rho\in \mathfrak{S}_{GIG}$, all of the information in $e^{t\cL_\gamma}\rho$ is contained in 
$Q(e^{t\cL_\gamma}\rho)$, and hence for such initial data, we need only track the evolution of the $N\times N$ covariance matrix to know everything about the evolution of the $2^N \times 2^N$ density matrix itself.  

\begin{defn}\label{SYMSEM} For any Lindblad generator such that for all $t\geq 0$, $e^{t\cL}$  maps ${\mathfrak S}_{GIG}$ into itself,
define $\Gamma_{\cL,t}: \cQ \to \cQ$ by 
\begin{equation}\label{GAMMTDEF}
\Gamma_{\cL,t}(Q) = Q(e^{t\cL}\rho_Q)
\end{equation}
where $\rho_Q$ is the GIG density matrix with symbol $Q$, and $Q$ is the symbol map defined in \eqref{COVRHODEF}.  
\end{defn}

Because $e^{s\cL}e^{t\cL} = e^{(s+t)\cL}$, $\Gamma_{\cL,s}(\Gamma_{\cL,t}(Q)) = \Gamma_{\cL,s+t}(Q)$, so that $\{\Gamma_{\cL,t}\}_{t\geq 0}$ is a semigroup acting on $\cQ$ which is called the {\em symbol semigroup}. 
Because $\cQ$ is a compact convex set, and not a linear space, this semigroup has a particular form.  In Theorem~\ref{SYMSEMLGAMM}, we show that for the generator 
$\cL_\gamma$ introduced here with $\cD$ given by \eqref{AMPATENINT},
\begin{equation}\label{SYMSEMGRA}
\Gamma_{\cL_\gamma,t}(Q)  = 2\gamma \int_0^t e^{sG}|{\boldsymbol \eta}\rangle \langle {\boldsymbol \eta}| e^{s G^\dagger}{\rm d}s + e^{tG} Q e^{tG^\dagger}
\end{equation}
where ${\boldsymbol \eta} = \frac{1}{\sqrt{2}}(1,1,0,\dots,0)$,
 \begin{equation}\label{GENDER}
G_\gamma := -\gamma P + i H \ ,
\end{equation}
and $P$ is the orthogonal projection in $\C^N$ onto the span of the first two basis vectors.   

Let $\omega$ be the vacuum state; i.e., $\omega(X) =
 \langle{\boldsymbol \varOmega}, X{\boldsymbol \varOmega}\rangle$ where ${\boldsymbol \varOmega}$ is the unique (up to a phase) unit vector such that $a_j{\boldsymbol \varOmega} =0$ for all $j$.  Evidently, $\omega\in {\mathfrak S}_{GIG}$ and  $Q(\omega) =0$. Then by \eqref{SYMSEMGRA},
 \begin{equation}\label{QBARLIM}
 \lim_{t\to\infty}\Gamma_{\cL_\gamma,t}(\omega) =  2\gamma \int_0^\infty  e^{sG_\gamma }|{\boldsymbol \eta}\rangle \langle {\boldsymbol \eta}| e^{s G_\gamma^\dagger}{\rm d}s =: \bar Q_\gamma\ ,
 \end{equation}
 and since convergence of symbols is equivalent to convergence of states (via Wick's Theorem),
 ${\displaystyle \lim_{t\to\infty}e^{t\cL_\gamma}\omega}$ exists, and is the GIG state with symbol $\bar Q_\gamma$ given by \eqref{QBARLIM}, which we denote by $\bar \rho_\gamma$. 
 Evidently, $\bar\rho_\gamma$ is a stationary state for $\cL_\gamma$. Similar reasoning show that for any choice of the parameters defining $\cD$ in \eqref{GENDISSDEFN}, and any 
 choice of the quadratic Hamiltonian $\widehat{H}$, $\cL_\gamma$ always has at least one GIG steady state.

Note that $2\gamma |{\boldsymbol \eta}\rangle \langle {\boldsymbol \eta}| \leq 2\gamma P = G_\gamma + G_\gamma^\dagger$,
from which it follows via \eqref{QBARLIM} that 
$0 \leq \bar Q_\gamma \leq \one$,
so that indeed, $\bar Q_\gamma\in \cQ$, as must be the case.
 
Because $\cL_\gamma$ has complex spectrum and therefore does not satisfy any sort of detailed balance condition, $\bar\rho_\gamma$ is necessarily a non-equilibrium steady state (NESS).  
While it is not possible to explicitly diagonalize $G_\gamma$ for large $N$, we have enough information about $G_\gamma$ to draw significant conclusions from 
 \eqref{QBARLIM}, as we now explain. 
 
 For an $N\times N$ matrix $M$, define $\|M\|$, the operator norm of $M$, by
\begin{equation}\label{MATRIXNORMDEF}
\|M\| = \sup\{ \|M{\boldsymbol \varphi}\| \ :\  {\boldsymbol \varphi} \in \C^N \ {\rm such \ that}\ \|{\boldsymbol \varphi}\| = 1\ \}
\end{equation}
where $\|{\boldsymbol \varphi}\|$ denotes the Euclidean norm of ${\boldsymbol \varphi} \in \C^N$. 
 
 In Lemma~\ref{GSPEC} we show that for $\cD$ given by \eqref{AMPATENINT},  $\lim_{t\to \infty}\|e^{t G_\gamma}\| = 0$, and in fact, the convergence is exponentially fast. 
 This has the consequence that $\lim_{t\to\infty}\Gamma_{\cL_\gamma,t}(Q) = \bar Q_\gamma$ for all $Q\in \cQ$. In particular, $\bar \rho_Q$ is the only solution of $\cL_\gamma \rho =0$ in ${\mathfrak S}_{GIG}$, and for all $\rho\in {\mathfrak S}_{GIG}$, $\lim_{t\to\infty}e^{t\cL_\gamma}\rho = \bar\rho_\gamma$ with the rate of convergence determined by the spectral properties of $G_\gamma = \gamma P + i H$.   (See Theorem~\ref{UNIQGIGSS} below). Evidently, the same is true whenever $\rho$ can be written as a convex combination of GIG states.

However, it is not the case that every density matrix $\rho$ on $\cH$ can be written as a convex combination of GIG density matrices, because every GIG density matrix $\rho$ satisfies $[\widehat{N},\rho]= 0$.  Define $\cA_{AW}$ to be the subset of $\cL(\cH)$ consisting of operators $X$ such that 
$[\widehat{N},X]= 0$. $\cA_{AW}$   is not only a linear subspace of 
$\cL(\cH)$,  it is also closed under multiplication, and closed under the taking of adjoints because $\widehat{N}$ is self-adjoint. 
Evidently it contains the identity $\one$.  This makes it a von Neumann subalgebra of $\cL(\cH)$.    It was systematically studied by Araki and Wyss \cite{AW64}, and is known as the 
{\em Araki-Wyss algebra}.  While the dimension of $\cL(\cH)$ is $2^{2N}$, the dimension of $\cA_{AW}$ is only $\binom{2N}{N} \sim \frac{1}{\sqrt{\pi N}}2^{2N}$; see \eqref{DIMAW}. 

Every GIG density matrix lies in $\cA_{AW}$, and it is known that  $\cA_{AW}$ is the complex linear span of the set of GIG density matrices; see \cite[Appendix D]{C26}.  Therefore, information about how fast $e^{t G_\gamma}$ converges to $0$ 
provides rather complete information on how fast $e^{t\cL_\gamma}$ converges to $\bar\rho_\gamma$ for initial data $\rho\in \cA_{AW}$. However, 
$\cA_{AW}$ is a proper subalgebra of $\cL(\cH)$, 
even for one fermionic degree of freedom, and it is natural to ask about the behavior of $e^{t\cL_\gamma}\rho$ when $\rho$ does not belong to  $\cA_{AW}$.

We are particularly interested in steady states.  As we have noted, there is exactly one solution of $\cL_\gamma \rho =0$ in $\cA_{AW}$, but this by itself  
does not exclude the existence of solutions that that lie outside of $\cA_{AW}$.  We ask the following questions:

\smallskip
\noindent{\it(1)} What is the structure $\bar\rho_\gamma$, and  is its non-equilibrium nature manifest in the presence of any currents?

\smallskip
\noindent{\it(2)} For GIG initial data $\rho$, how fast does  $e^{t\cL_\gamma}\rho$ approach $\bar\rho_\gamma$?

\smallskip
\noindent{\it(3)} Is $\bar\rho_\gamma$ the unique solution of $\cL_\gamma \rho = 0$ within the class of all density matrices, not necessarily GIG?

\smallskip
\noindent{\it(4)} When the answer to {\it (3)} is positive, does   $e^{t\cL_\gamma}\rho$ approach $\bar\rho_\gamma$ for general initial data $\rho$, and if so, how fast? 
How does the rate of relaxation for general initial data compare with the rate of relaxation for GIG initial data?

Regarding the first question, we prove: 

\begin{thm}\label{SSSPOS} Let $\widehat{H}$ and $\cD$  be given  by \eqref{WHATHDEF} and \eqref{AMPATENINT}. The unique GIG steady state $\bar\rho_\gamma$ is strictly positive if and only if $3$ does not divide $N+1$. 
When $3$  divides $N+1$, both $0$ and $1$ are eigenvalues of $\bar Q_\gamma$ of multiplicity one, and consequently the support of $\bar\rho_\gamma$ is a subspace of dimension $2^{N-2}$ in the $2^N$ dimensional Hilbert space $\cH$. 
\end{thm}

Theorem~\ref{SSSPOS} summarizes some of the information contained in Theorem~\ref{UNIQGIGSS} below.   Theorem~\ref{UNIQGIGSS}  is proved using the integral representation \eqref{QBARLIM}.  To extract more information about the structure of $\bar\rho_\gamma$, we find an explicit form for the equation
${\displaystyle 
\frac{{\rm d}}{{\rm d}t}\Gamma_{\cL_\gamma, t}(Q)\bigg|_{t=0} = 0}$
that its symbol must satisfy; see Lemma~\ref{KEYEQLEM}.  Analysis of this equation leads to:

\begin{thm}\label{STRTHM} Let $\widehat{H}$ and $\cD$  be given  by \eqref{WHATHDEF} and \eqref{AMPATENINT}. For all $N\geq 3$, and all $\gamma > 0$,  the symbol $\bar Q_\gamma$ of $\bar\rho_\gamma$ satisfies:

\smallskip
\noindent{\it (i)}  For all $j=1,\dots,N$, $(\bar Q_\gamma)_{j,j} = \tfrac12$. 

\smallskip
\noindent{\it (ii)}  $(\bar Q_\gamma)_{1, 2k+1}$ is non-zero and purely imaginary for all $k$ such that $3 \leq 2k+1 \leq N$, and all other entries above the diagonal are real. 

\smallskip
\noindent{\it (iii)}  There are explicit formulas for every entry of $\bar Q_\gamma$. Lemma~\ref{X13Y12Z} specifies the first two rows of $\bar Q_\gamma$, and then \eqref{ROWRED1} of Remark~\ref{ROWRED} specifies the remaining entries.  
\end{thm}

For example, for $N=3$, the formulas referred to in part {\it (iii)} yield 
$$
\bar Q_\gamma = \left[\begin{array}{ccc} \frac12   & \frac{\gamma^2 + 1}{2\gamma^2 + 3} & i \frac{\gamma}{2\gamma^2 + 3}\\
* &  \frac12  & -\frac{1}{2\gamma^2 + 3}\\ 
* & * & \frac12
\end{array}\right] \ ,
$$
where, since $\bar Q_\gamma$ is necessarily self-adjoint,  the entries indicated by $*$ are the complex conjugates of the corresponding entries in the transpose.

The purely imaginary entry in the upper right corner corresponds to a current in the NESS as we discuss in Section~\ref{CURRNESS}.   By part {\it (ii)} of Theorem~\ref{STRTHM}, there are 
non-zero currents induced throughout the bulk of the system even though the dissipator acts on the two left-most sites, and not on sites at each end. If instead the dissipator acted on a 
single site anywhere in the chain, there would be no currents. Indeed, fix $1 \leq j_0 \leq N$, $0 \leq \mu \leq 1$ and $\gamma>0$. Define $\cL_{j_0,\mu,\gamma}$  by 
$\cL_{j_0,\mu,\gamma}(\rho) = -i[\widehat{H},\rho] + \cD_{j_0,\mu}$ where $\cD_{j_0,\mu}$ is given by \eqref{MEHLERG1B} with the left Jordan-Wigner annihilators $\{a_1,\dots,a_N\}$ in place of 
$\{c_1,\dots,c_N\}$ (since now there is no unitary transformation to make).  We show in Theorem~\ref{ONESITE} that for this generator, the GIG state $\rho_{\mu\one}$ whose symbol is 
$\mu\one$ is always a steady state, and in many case the unique steady state. Evidently there are no imaginary entries in its symbol, and hence no currents. In fact, as explained 
in Remark~\ref{ONESITEREM}, $\rho_{\mu\one}$ has the from $\frac{1}{Z} e^{\nu(\mu) \widehat{N}}$ so that it may be viewed as an infinite temperature Gibbs state at some chemical 
potential depending on $\mu$.  However, when the boundary consists of more than one site, even at one end of the chain there can be currents throughout the bulk of the system.

The answer to question {\it (2)} comes down to controlling the rate at which $\Gamma_{\cL_\gamma,t}(Q)$ approaches $\bar Q_\gamma$, and hence, as explained above, 
the rate at which $e^{tG_\gamma}$ approaches zero.  As part of Theorem~\ref{UNIQGIGSS}  below, we prove

\begin{thm}\label{SYMBCONV} Let $\widehat{H}$ and $\cD$  be given  by \eqref{WHATHDEF} and \eqref{AMPATENINT}, and let $G_\gamma$ be given by \eqref{GENDER}.
For all $Q\in \cQ$, 
\begin{equation}\label{SYMBCONV1INT}
\frac12 \|e^{tG_\gamma }\|^2  \leq  \sup_{Q\in \cQ}\left\{ \left\Vert \Gamma_{t, \cL_\gamma}(Q) - \bar Q_\gamma\right\Vert \right\} \leq  \|e^{tG_\gamma }\|^2 \ .
\end{equation}
\end{thm}

For all $\gamma >0$, $G_\gamma$ is a {\em  contraction semigroup generator} meaning that $\|e^{tG_\gamma}\| \leq 1$ for all $t \geq 0$.    An $N\times N$ matrix $C$ is a contraction semigroup generator if and only if $C+C^\dagger \leq 0$; see \eqref{COSGGEN}.  All of the eigenvalues of a contraction semigroup generator $C$ must have non-positive real parts, and the 
{\em spectral gap} of $C$, is, by definition, the minimum value of $-\Re(\lambda)$, $\lambda$ a non-zero  eigenvalue of $C$. 

We prove:

\begin{thm}\label{GSPECINT}  Let $\widehat{H}$ and $\cD$  be given  by \eqref{WHATHDEF} and \eqref{AMPATENINT}, and let $G_\gamma$ be given by \eqref{GENDER}. For all $\gamma>0$, all of the eigenvalues of $G_\gamma$ have a strictly negative real part, so that its null-space is trivial, and its spectral gap $a_{G_\gamma}$ is strictly positive.  
Consequently, for all $b < a_{G_\gamma}$, $\lim_{t\to\infty}e^{tb}\|e^{t G_\gamma}\| =0$. 
However, there is a strictly positive constant $c_\gamma$ such that 
\begin{equation}\label{INDAAC2}
\|e^{tG_\gamma}\| = 1 - c_\gamma  t^{2N-3} + \mathcal{O}(t^{2N-2})\ .
\end{equation}
\end{thm}

Contraction semigroup generators leading to  this type of behavior are known as {\em hypocoercive}. There is a large literature on hypocoercivity because such contraction semigroups arise naturally in many settings, particularly kinetic theory \cite{V09}, but also in quantum sysstems \cite{FLT}.  The second part of Theorem~\ref{GSPECINT} is an application results concerning the {\em index of hypocoercivity} which 
was introduced in \cite{AAC1} and further studied in \cite{AAC2}.  The definition is recalled in Section~\ref{SYMSGSEC}, and we prove there that the index of hypocercivity of $G_\gamma$ is $N-2$ independent of $\gamma$. Then applying
Theorem 2.7 of \cite{AAC2}, one obtains \eqref{INDAAC2}.

Thus, because $G_\gamma$ is a hypocoercive contraction semigroup generator, the manner in which $\|e^{tG_\gamma}\|$ approaches zero is somewhat complicated, and is not well-described by the spectral gap alone. There can be a long ``plateau''  before $\|e^{tG_\gamma}\|$ begins any appreciable decrease below its maximal value. 
We also complement the asymptotic information in \eqref{INDAAC2}, which describes the flatness of the plateau at the origin,  by showing in Theorem~\ref{LONGTIME} that for all
$t \leq \frac{N-1}{2e(2+\gamma)}$,
$\|e^{t G_\gamma}\| \geq 1 - \sqrt{\frac{32}{\pi(N-1)}}2^{-N}$.   
For more information on the time dependence of $\|e^{t G_\gamma}\|$, see Section~\ref{SYMSGSEC}.

There is more information to be gleaned from the analysis of $G_\gamma$. We answer  questions {\it (3)} and  {\it (4)} by  showing that   the contraction semigroup generator $G_\gamma$ determines the entire spectrum of $\cL_\gamma$ acting on all of $\cH$ and not only $\cA_{AW}$.

\begin{thm}\label{SPCREDUCTHMINT} Let $\widehat{H}$ and $\cD$  be given  by \eqref{WHATHDEF} and \eqref{AMPATENINT}, and let $G_\gamma$ be given by \eqref{GENDER}. Let $\{\lambda_1,\dots,\lambda_N\}$ be the eigenvalues of $G_\gamma$ repeated according to their algebraic multiplicities. Then the 
set of all eigenvalues of  $\cL_\gamma$, $\sigma(\cL_\gamma)$ acting on $\cL(\cH)$ is 
\begin{equation}\label{SPCREDUCTHMINT1}
\{ \lambda_{J,L}\ :\ J,L\subseteq\{1,\dots,N\}\ \}\ .
\end{equation}
where
\begin{equation}\label{SPCREDUCTHMINT2}
\lambda_{J,L} = \sum_{k\in J}\lambda_k + \sum_{k\in L}\overline{\lambda_k}
\end{equation}
Moreover, the set of all eigenvalues of  $\cL_\gamma$, $\sigma(\cL_\gamma)$ acting on $\cA_{AW}$ is 
\begin{equation}\label{SPCREDUCTHMINT3}
\{ \lambda_{J,L}\ :\ J,L\subseteq\{1,\dots,N \ {\rm such\ that}\ |J| = |L|\ \}\ .
\end{equation}
Finally, $\bar\rho_\gamma$ spans the null space of $\cL_\gamma$. 
\end{thm}

The final part of Theorem~\ref{SPCREDUCTHMINT} answers question {\it (3)}, and the other parts answer question {\it (4)}.  The spectral gap of $\cL_\gamma$ is exactly $a_{G_\gamma}$, the spectral gap of $G_\gamma$. (For $\cL_\gamma$, which has $0$ an eigenvector, the spectral gap is defined to be the minimum of $-\Re(\lambda)$ where $\lambda$ is a {\em non-zero} eigenvalue of 
$\cL_\gamma$).   Theorem~\ref{SPCREDUCTHMINT} also says that the spectral gap of $\cL_\gamma$ restricted to $\cA_{AW}$ is exactly twice as large, $2a_{G_\gamma}$.  

The proof of Theorem~\ref{SPCREDUCTHMINT}  is given in Appendix~\ref{NUSQAPP}, and is based on ``non-unitary second quantization'', a subject investigated in the 1970's on 
which there has been recent progress. Note that the ``third quantization'' method of Prosen reduces the computation of the spectrum of a class of  Linblad generators in $N$ fermionic 
degrees of freedom to the
spectral  analysis of a $4N\times 4N$ matrix, but our approach which is applicable in the presence of gauge invariance, reduces the task further to the spectral analysis of an $N\times N$ matrix, 
and is firmly within the framework of second quantization. 

We next study the weak coupling limit. For $\gamma = 0$, any density matrix $\rho$ that commutes with $\widehat{H}$ is a steady sate, However, for all $\gamma> 0$, there is a unique
steady state $\bar\rho_\gamma$ which is the GIG state with symbol $\bar Q_\gamma$. In Section~\ref{WEAKCOUPLIM} we show that $\bar Q_0 := \lim_{\gamma\to 0}\bar Q_\gamma$ exists, and is the symbol of a particular GIG state that commutes with $\widehat{H}$. In fact, $\bar Q_0$ is a function of $H$, and for $\widehat{H}$ given by \eqref{WHATHDEF} we exactly compute the function $r_0$ such that $\bar Q_0 = r_0(H)$. 

There is more to say about the long time behavior  in the large $\gamma$ limit.  As we have seen, the spectral gap of $G_\gamma$ by itself does not give 
complete information on how long one has to wait for the system to relax, in part because of the high index of hypocoercivity.  For many purposes, we would like to estimate the 
{\em mixing time} (see \cite[Appendix E]{CHL26})  for $e^{t\cL_\gamma}$, and this cannot be obtained by analysis of $G_\gamma$ because the mixing time depends also on the eigenvectors, and not only the 
eigenvalues, of $\cL_\gamma$.

To make further progress, we take advantage of the fact that our system can be viewed as a spin chain on $\cH = (\C^2)^{\otimes N}$,
and that as such, it is a boundary driven non-equilibrium system, in which the dissipator acts only on the two left-most spins in the chain.  The utility of passing back and forth between a spin chain perspective and a fermionic perspective using the ``Jordan-Wigner transform'' has been widely appreciated since the seminal work of  Lieb, Schultz and Mattis \cite{LSM61}. Here it is essential for making contact with the theory of boundary driven spin chains, and then taking advantage of  the simplifications that arise in their analysis when the coupling to the reservoir is strong.

Going forward, we always take $\cH = (\C^2)^{\otimes N}$.  Define $\cH_A := (\C^2)^{\otimes 2}$ and 
$\cH_B := (\C^2)^{\otimes (N-2)}$ so that $\cH =  (\C^2)^N = \cH_A\otimes \cH_B$. We show that when we translate our fermionic Lindblad equation into spin chain terms,  the dissipator acts 
locally on part $A$ of this bipartite system.   That is, 
our dissipator $\cD$ will have the property that in the spin chain representation, it has the form $\cD_A = \cD_A\otimes \one_B$ where $\cD_A$ is a super-operator acting on system $A$, and 
$\one_B$ is the super-operator for system $B$.  

We use the construction of Jordan-Wigner which yields two sets $\{a_1,\dots,a_N\}$ and $\{\tilde a_1,\dots,\tilde a_N\}$ of fermionic annihilators
acting on $\cH$, both of which are useful to us. 
Let $\sigma_x$, $\sigma_y$ and $\sigma_z$ be the three Pauli matrices:
$$
\sigma_x := \left[\begin{smallmatrix} 0 & 1\\ 1 & 0\end{smallmatrix}\right] \ ,\quad  \sigma_y := \left[\begin{smallmatrix} 0 & -i\\ i & \phantom{-}0\end{smallmatrix}\right]\ , \quad
\sigma_z := \left[\begin{smallmatrix} 1 & \phantom{-}0\\ 0 & -1\end{smallmatrix}\right]\ ,
$$
which are self adjoint, unitary, and they anti-commute:
$\{\sigma_x,\sigma_y\} = \{\sigma_y,\sigma_z\} = \{\sigma_z,\sigma_x\} = 0$. Define
$$
\sigma_\pm = \frac{1}{2 }(\sigma_x \pm i\sigma_y)\ 
$$
so that 
${\displaystyle
\sigma_+ =  \left[\begin{smallmatrix} 0 & 1\\ 0 & 0\end{smallmatrix}\right]  \quad{\rm and}\quad  \sigma_- =  \left[\begin{smallmatrix} 0 & 0\\ 1 & 0\end{smallmatrix}\right]}$.
Then
$\{\sigma_+,\sigma_-\} = \one$ and $\sigma_-^2 = 0$ so that $\{\sigma_-,\sigma_-\} =0$, and taking $a_1 = \sigma_-$ on $\C^2$ gives a representation of the CAR for $N=1$. 
The key idea of Jordan and Wigner \cite{JW28} is to use the fact that $\{\sigma_z,\sigma_\pm\} =0$  to construct sets of operators satisfying the CAR for arbitrary finite $N$. 

For a $2\times 2$ matrix $A$ and $1\leq j \leq N$, define
\begin{equation}\label{AJDEF1}
(A)_j := X_1\otimes \cdots \otimes X_N
\quad{\rm where}\quad 
X_k = \begin{cases} A & k =j\\ \one & k\neq j\end{cases}\ .
\end{equation}
That is, 
$(A)_j =\one \otimes \cdots \otimes \one \otimes A\otimes \one \otimes \cdots \otimes \one$
where $A$ is in the $j^{{\rm th}}$ place. Note that for all $A,B\in M_2(\C)$, for $j\neq k$, $[(A)_j,(B)_k] =0$.

Define operators $\{a_1,\dots,a_N\}$ on $(\C^2)^{\otimes N}$ by 
\begin{equation}\label{ZJDEF}
a_j := \left(\prod_{\ell< j}(-\sigma_z)_\ell\right)(\sigma_-)_j\ .
\end{equation}
That is, 
$a_j :=   (-\sigma_z)\otimes \cdots \otimes (-\sigma_z)\otimes \sigma_-\otimes \one \otimes \cdots \otimes \one$
where the $\sigma_-$ is in the $j$th place.  Using $\{\sigma_+,\sigma_-\} = \one$ and $\{\sigma_z,\sigma_\pm\} = 0$,
one readily verifies that \eqref{CARDEF} is satisfied.    One can also put  factors of $-\sigma_z$ on the right and factors of $\one$ on the left. Define
\begin{equation}\label{ZJDEFALT}
\tilde a_j := (\sigma_-)_j\left(\prod_{\ell>j}(-\sigma_z)_\ell\right)\ .
\end{equation}
Then one readily checks the $\{\tilde a_1,\dots,\tilde a_N\}$ is another set of $N$ operators on $(\C^2)^{\otimes N}$ that satisfy the CAR. 
We refer to $\{a_1,\dots,a_N\}$ as the {\em left Jordan Wigner annihilators}, and to $\{\tilde a_1,\dots,\tilde a_N\}$ as the {\em right Jordan Wigner annihilators}.

Because $(-\sigma_z)\sigma_- = \sigma_-$ and hence $\sigma_+(-\sigma_z) = \sigma_+$, it follows from  \eqref{ZJDEF} and \eqref{ZJDEFALT} that 
\begin{equation}\label{HFORMS}
a_j^\dagger a_{j+1} + a_{j+1}^\dagger a_j= \tilde a_j^\dagger\tilde a_{j+1} + \tilde a_{j+1}^\dagger \tilde a_j = (\sigma_+)_j (\sigma_-)_{j+1} + (\sigma_-)_j(\sigma_+)_{j+1}\ ,
\end{equation}
Hence the standard hopping Hamiltonian ${\displaystyle \widehat{H} := -\sum_{j=1}^{N-1} (a_{j+1}^\dagger a_j + a_j^\dagger a_{j+1})}$ can be written as
\begin{equation}\label{WHATHDEF3}
\widehat{H} = -\sum_{j=1}^{N-1} (\sigma_+)_j (\sigma_-)_{j+1} + (\sigma_-)_j(\sigma_+)_{j+1}\ ,
\end{equation}
and this is true also if we used the right Jordan-Wigner annihilators.  

As for the spin-chain representation of the Dissipator $\cD$,  which for the rest of this introduction we take to be given by \eqref{AMPATENINT},
 if we define $\{c_1,\dots,c_N\}$ in terms of the left Jordan-Wigner annihilators $\{a_1,\dots,a_N\}$  and the 
unitary transformation $U$ specified around \eqref{UPLEFBLOCK}, 
$$
c_1 = b_1\otimes \one_B \quad{\rm and}\quad c_2 := b_2\otimes \one _B\ 
$$
where $\{b_1,b_2\}$ is a set of fermionic annihilators acting on $\cH_A$.  Then defining
$$
\cD_A(\rho) := \left(2 b_1^\dagger \rho  b_1 -( b_1  b_1^\dagger\rho + \rho  b_1 b_1^\dagger) \right) +  \left(2 b_2 \rho  b_2^\dagger -( b_2^\dagger  b_2 \rho + \rho b_2^\dagger b_2)\right)\ ,
$$
we have that $\cD = \cD_A\otimes \one B$ where now $\one_B$ denotes the super-operator identity on $\cL(\cH_B)$.   

When one uses the left Jordan-Wigner annihilators to define the jump operators, as we have here, it turns out the the right Jordan-Wigner annihilators enter naturally in the spectral analysis of the dissipator, as we explain below. In any case, in the model we consider, $\cD_A$ has a unique steady state denoted by $\pi_A$, and a strictly positive spectral gap. Then it is known \cite{ZC} that for all $X\in \cL(\cH)$,
$$\lim_{t\to\infty} e^{t\cD} X = \pi_A\otimes \tau_A(X) =: \cP(X)$$
where $\tau_A$ denotes the normalized partial trace over $A$.  
Let $\scM$ denote the set of density matrices $\rho$  on $\cH$ of the form $\rho = \pi_A\otimes R$ where $R$ is any density matrix on $\cH_B$.  

The large $\gamma$ limit is known as the {\em Zeno limit}. For large values of $\gamma$, the dissipation will dominate in the evolution generated by $\cL_\gamma = \cK + \gamma \cD$,  and therefore one can expect that for any initial density matrix $\rho_0$ on $\cH$, 
$e^{t\cL_\gamma}\rho_0$ will quickly approach $\scM$ and then stay close to $\scM$ for all time. This is indeed the case, and after the initial approach, $e^{t\cL_\gamma}\rho_0 \approx \pi_A\otimes R(t)$ for some density matrix $R(t)$.  Equations of motion for $R(t)$ have been considered by several groups of researchers \cite{PEPS,ZC}.  It has been proved that under the hypothesis that $\cD_A$ has a unique steady state $\pi_A$ and a strictly positive spectral gap,  there is a finite constant $C$ such that for all $T>0$ and $t\leq T$, 
\begin{equation}\label{PROJMOT1}
\| e^{t\cL_\gamma}\pi_A\otimes R_0 - \pi_A\otimes e^{\cL_{P,\gamma}}R_0\|_1 \leq \frac{CT}{\gamma^2}\ 
\end{equation}
where $\cL_{P,\gamma}$ is a Lindblad generator on $\cL(\cH_B)$ of the form 
\begin{equation}\label{PROJLIND}
\cL_{P,\gamma}(R) = -i[\widehat{H}_P,R] + \frac{1}{\gamma}\cD_P(R)\ .
\end{equation} 
Notice that in contrast to \eqref{LINDEQ1}, the coupling constant $\gamma$ is now in the denominator.  Because $\cL_{P,\gamma}$  describes the evolution projected onto $\scM$, it is called the 
 the {\em projected Lindbladian}, while $\widehat{H}_P$ is called 
{\em projected Hamiltonian} and  $\cD_P$ is called the {\em projected dissipator}.  $\widehat{H}_P$ was introduced and studied in \cite{ZC}; it is given by
$\widehat{H}_P = \tr_A[ \pi_A\otimes \one_B \widehat{H}]$.  $\cL_{P,\gamma}$ was introduced and studied in \cite{PEPS}, who gave a formula for $\cD_P$ in terms of the data specifying $\cL_\gamma$; we recall this formula later when we compute $\cD_P$ for our model. 

The projected Lindbladian $\cL_{P,\gamma}$  is not much simpler that the original Linbladian $\cL_\gamma$  if $A$ is a small system and $B$ is a large system.  In the model we consider, 
 $A$ is the ``boundary'', and $B$ the ``bulk''.  There are only $2$ degrees of freedom in the boundary, but the boundary can be arbitrarily large.  Moreover, the coherent and dissipative generators of the evolution still act on different time scales,  and while \eqref{PROJMOT1} gives useful information on the evolution up to times that are small compared to $\gamma^2$, it does not directly address the approach to a steady state.  However, see \cite{PP21} on how the spectra of $\cL_{P,\gamma}$ and $\cL_\gamma$ are related.

Another Linbladian generator, $\cD_P^\sharp$, acting on $\cL(\cH_B)$, which was introduced in \cite{CHL26}  yield information on the approach to a steady state, as well as uniqueness of the steady state. 
This Lindbladian is related to the projected dissipator by
\begin{equation}\label{DAVLIM56}
 \cD_P^\sharp(X)  := \lim_{T\to\infty}\frac{1}{2T}\int_{-T}^T e^{t\cK_P}\cD_P( e^{-t\cK_P} X)  {\rm d}t\ ,
 \end{equation}  
 where
 $\cK_P(X) = -i[H_P,X]$.
 
 The {\em sharp transform} \eqref{DAVLIM56} arises in Davies' analysis of the weak coupling limit \cite{Da74}, and the notation is his. The  sharp transform of a Lindblad generator is another Lindblad generator,
 and formulas derived in \cite{CHL26} specify the jump operators of $\cD_p^\sharp$ in terms of the jump operators of $\cD_P$ and the spectral projections of $H_P$.  It is proved in \cite{CHL26} that  for all sufficiently large $\gamma$, $\cL_\gamma$ is ergodic and has a spectral gap if and only if $\cD_P^\sharp$ is ergodic and has a spectral gap, and moreover, for all sufficiently large $\gamma$, the mixing time associated to  $\cL_\gamma$ divided by $\gamma$ is close to the mixing time associated to $\cD_P^\sharp$.   We therefore refer to $\cD_P^\sharp$ as the {\em zeno limit Dissipator} since it governs the long time behavior near the Zeno limit. 
 
 Of course, all of this is useful only in case $\cD_P^\sharp$ can be computed and analyzed. Here we carry this out for all $N\geq 3$ starting from for the Lindblad generator $\cL_\gamma$
 when $\widehat{H}$ and $\cD$  are given  by \eqref{WHATHDEF} and \eqref{AMPATENINT}. In particular, for all $N\geq 3$ we explicitly compute both the projected Lindbladian $\cL_{P,\gamma}$ and $\cD_P^\sharp$, and we explicitly compute the exact spectral gap of 
 $\cD_P^\sharp$.  
 
 The Lindbladian $\cD_P^\sharp$  is in many ways much simpler than either $\cL_\gamma$ or $\cL_{P,\gamma}$. Unlike these two generators, which have complex spectrum and thus  are not self adjoint for any inner product, $\cD_P^\sharp$ is self-adjoint with respect to the Hilbert-Schmidt inner product, and its unique steady state is the normalized identity, as shown in Section~\ref{SAZLD}.  
 Consequently, all of its eigenvalues are non-positive. It is easy to see from the explicit form of $\cD_P^\sharp$, computed in Theorem~\ref{ZLDISSFORM},   that $\cD_P^\sharp\one = 0$. The spectral gap $a_{Z}$, of $\cD_P^\sharp$, 
 which we call the {\em Zeno limit spectral gap},  is defined by
 \begin{equation}\label{SGZLDEF}
 a_{Z} = \inf\{\ -\tau(X^\dagger,\cD_P^\sharp X)\ : \tau(X^\dagger X) = 1 \quad{\rm and}\quad \tau(X) =0 \ \}\ .
 \end{equation}
 That is, $a_{Z}$ is the least negative eigenvalue of $\cD_P^\sharp$ for which there is an eigenvector orthogonal to $\one$. 
 
 \begin{thm} \label{ZLSGINT}
The null space of the  Zeno limit dissipator $\cD_P^\sharp$  is spanned by $\one$ and its spectral gap is given by
\begin{equation}\label{ZLSG1INT}
a_{\cD_P^\sharp} = \frac{2}{N-1}\sin^2\left(\frac{\pi}{N-1}\right)\ .
\end{equation}
\end{thm}
Thus for large $N$, $a_{Z}\sim \frac{2\pi^2}{(N-1)^3}$.   As we shall see, $\cD_P^\sharp$ also turns out to be a  fermion Lindblad 
generator on $\cL(\cH_B) = \cL((\C^2)^{N-2})$ that maps ${\mathfrak S}_{GIG}$ into itself.  Therefore, $\cD_P^\sharp$  leaves $\cA_{AW}$ invariant, and we can also ask for its spectral gap 
$\widetilde{a}_{SG}$ in $\cA_{Z}$ which is given by \eqref{SGZLDEF} except that now we require that $X\in \cA_{AW}$, or in other words, that $X$ commutes with the number 
operator. As we shall see prove below,  $\widetilde{a}_{Z} =2 a_{Z}$. That is,  the rate of relaxation in 
$\cA_{AW}$, as measured by the spectral gap,  is exactly twice as fast as it is for general initial data. 

We can now apply to results of \cite{CHL26} to draw conclusions from Theorem~\ref{ZLSGINT} about the mixing time of the dynamics generated by $\cL_\gamma$. We recall the relevant definitions for the reader's convenience. 
For any two density matrices $\rho_0$, $\rho_1$ on 
$\cH$, define their {\em total variation distance} 
\begin{equation}\label{TVDDEF}
d_{{\rm TV}}(\rho_0,\rho_1) = \frac12 \tau\left( \left((\rho_0 - \rho_1)^\dagger(\rho_0 - \rho_1)\right)^{1/2}\right)\ ,
\end{equation} 
which is simply half of their trace norm distance. 
The $\epsilon$-{\em mixing time} of $\cL$ is defined by
\begin{equation}\label{MIXTIMEDEF}
t_{{\rm mix}}(\cL,\epsilon) := \inf\left\{ \ t > 0\ :\ d_{{\rm TV}}(e^{t\cL}\rho_0,e^{t\cL}\rho_1 ) <  \epsilon\ \quad{\rm for\ all\ density\ matrices}\ \rho_0\ \ ,\  \rho_1 \right\}
\end{equation}
with the convention that $t_{{\rm mix}}(\cL,\epsilon) =\infty$ if there is no finite time $t$ such that  $d_{{\rm TV}}(e^{t\cL}\rho_0,e^{t\cL}\rho_1) < \epsilon$ for all choices of $\rho_0$ and $\rho_1$. This will certainly be the case if $\cL$ is not ergodic.   It is well known that  if $t_{{\rm mix}}(\cL,\epsilon) =\infty$ for some $0 < \epsilon < \frac12$, then this is true for all such $\epsilon$. 
In our finite dimensional setting, a spectral gap implies a finite mixing time, but the mixing time does not depend on the spectral gap alone.  For more information on mixing times, see Appendix E of \cite{CHL26} as well as \cite{FLT}. 

In Theorem 7.5 of \cite{CHL26} is is proved that for all but countably many $\epsilon \in (0,\frac12)$,
\begin{equation}\label{MIXTIMELIM}
\lim_{\gamma\to\infty}\frac{t_{{\rm mix}}(\cL_\gamma,\epsilon)}{\gamma} = t_{{\rm mix}}(\cD_P^\sharp,\epsilon)\ .
\end{equation}

Because $\cD_P^\sharp$ has a strictly positive spectral gap, it follows that $t_{{\rm mix}}(\cD_P^\sharp,\epsilon)$ is finite for all $\epsilon\in (0,\frac12)$. The result just quoted shows that, at least in the large $\gamma$ limit, determining $t_{{\rm mix}}(\cL_\gamma,\epsilon)$ comes down to determining $t_{{\rm mix}}(\cD_P^\sharp,\epsilon)$. For this, one needs to go beyond the spectral gap and compute a logarithmic Sobolev inequality, or a modified logarithmic Sobolev inequality. While we do not do this here, the explicit form of $\cD_P^\sharp$ that has been found here is imple enough that this seems feasible to do.  

The fact that $\cD_P^\sharp$ has a strictly positive  spectral gap can be used to give another proof that for all $\gamma>0$, $\cL_\gamma$ has a strictly positive spectral gap, 
at least when 3 does not divide $N+1$, and we now discuss this as an illustration of how study of the large $\gamma$ limit can shed light on the behavior of the system for all $\gamma$. 

We have seen in Theorem~\ref{SSSPOS}  that when 3 does not divide $N+1$, $\bar\rho_\gamma$ is strictly positive for all $\gamma$. As is well-known, the problem of proving uniqueness of steady state solutions to Lindblad equations is simplest when there is faithful steady state (that is, one   with a strictly positive density matrix); see \cite{CHL,ZB24} Then a theorem of Frigerio \cite{Fr78} applies,  and the proof of uniqueness  reduces to proving  that multiples of $\one$ are the only operators that commute with 
$\widehat{H}$ and the jump operators in $\cD$ together with their adjoints.  In Theorem~\ref{IMEIGNO} we prove a variation on Frigerio's theorem which says that  when a  Lindblad generator has a faithful steady sate, it has a non-zero purely imaginary eigenvalue if and only if there is an eigenvector $X$ with this eigenvalue which commutes with all of the jump operators.  
This leads to another proof, independent of non-unitary second quantization, but valid only when 3 does not divide $N+1$, of the facts that $\bar\rho_\gamma$ is the unique steady state of $\cL_\gamma$ and that $\cL_\gamma$ has a strictly positive spectral gap.  These proofs may be useful in other non-fermionic contexts in which second quantization tools will not be available.

\section{Spectral analysis and symbol semigroups  for  $\cD$ and $\cK$}\label{Dissipator}

Let $\{a_1,\dots,a_N\}$  be the fermionic annihilators given by \eqref{ZJDEF}, the ``left'' Jordan-Wigner construction.  Let $\{c_1,\dots,c_N\}$ be the fermionic annihilators given by
\eqref{UTRANS} for the $N\times N$ unitary specified around \eqref{UPLEFBLOCK} so that
\begin{equation}\label{parthole7}
c_1 = \frac{1}{\sqrt{2}}(a_1+a_2)\ ,\quad   c_2 = \frac{1}{\sqrt{2}}(a_1-a_2)  \quad{\rm and\ for} \ j > 2\ ,\quad c_j = a_j\quad   \ .
\end{equation}

We take $\cD$ to be given by \eqref{AMPATENINT}, and for the rest of this section we introduce the convenient  notation
\begin{equation}\label{AMPATENI}
\cD_1(\rho) := 2 c_1^\dagger \rho  c_1 -( c_1  c_1^\dagger\rho + \rho  c_1 c_1^\dagger) 
\quad{\rm and}\quad \cD_2(\rho) := 2 c_2 \rho  c_2^\dagger -( c_2^\dagger  c_2 \rho + \rho c_2^\dagger c_2)\ ,
\end{equation}
so that $\cD= \cD_1+\cD_2$.

As in the introduction, let $\cH_A$ denote $\C^2\otimes \C^2$, corresponding to the first two factors in $(\C^2)^{\otimes N}$. Then let $\cH_B$ correspond to the final $N-2$ factors, so that 
$\cH = \cH_A\otimes \cH_B$.  Let $\one_B$ denote the identity operator on $\cH_B$. Using \eqref{ZJDEF}  in the definition \eqref{parthole7}, one finds 
\begin{equation}\label{LOCFORM}
 c_1^\dagger   =  b_1^\dagger  \otimes \one_B  \quad{\rm and}\quad   c_2 =  b_2 \otimes \one_B 
\end{equation}
where $ b_1$ and $ b_2$ acting on $\cH_A$ are given by 
\begin{equation}\label{B1B2}
 b_1  := \frac{1}{\sqrt{2}}(\sigma_-\otimes \one-\sigma_z\otimes \sigma_-)  \quad{\rm and}\quad   b_2 := \frac{1}{\sqrt{2}}(\sigma_-\otimes \one+ \sigma_z\otimes\sigma_-) \ .
\end{equation}

Define  Lindblad dissipators $\cD_{A,1}$ and $\cD_{A,2}$ acting on $\cL(\cH_A)$ by
$$
\cD_{A,1}(\rho) := 2 b_1^\dagger  \rho  b_1  - ( b_1  b_1^\dagger  X + X  b_1  b_1^\dagger ) \quad{\rm and}\quad \cD_{A,2}(\rho)  :=  2 b_2\rho  b_2^\dagger - 
( b_2^\dagger  b_2 \rho + \rho  b_2^\dagger b_2)\ ,
$$
and then define $\cD_A := \cD_{A,1} + \cD_{A,2}$. 
Since $\{b_1,b_2\}$ is a set of fermionic annihilators on $\cH_A$, $\cD_A$ is a {\em fermionic Mehler dissipator}; see Definition~\ref{FMDISS}  in Appendix~\ref{GIGSTATESAPP}.  Therefore, it may be diagonalized by separation of variables; see Theorem~\ref{FMDIAG}.
By \eqref{LOCFORM}, $\cD = \cD_A\otimes \one_B$, where now $\one_B$ is the identity super-operator on $\cL(\cH_B)$.  Thus from the spin chain perspective, $\cD$ is a local dissipator, 
acting only on the left two sites of the chain. 

The diagonalization of $\cD_A$  supplied by Theorem~\ref{FMDIAG} involves a second set $\{\tilde b_1,\tilde b_2\}$ of fermionic annihilaors on $\cH_A$. 
In the Jordan-Wigner representation of the CAR in two degrees of freedom, the unitary $W = e^{i\pi \widehat{N}}$  is given by
$W = \sigma_z\otimes \sigma_z$. Define $\tilde b_1 := W b_1$ and $\tilde b_2 := Wb_2$. Then as a direct application of Theorem~\ref{FMDIAG} we have:

\begin{lem}\label{EIGBASDA} Define $\{Y_{(j,k)}\ : (j,k)\in \{-1,0,1,2\}^2\}$ by 
\begin{equation}\label{PRIMBAS0}
Y_{(0,0)} := \pi_A = 4 \tilde b_1^\dagger \tilde b_1 \tilde b_2\tilde b_2^\dagger\ ,\quad Y_{(2,2)} := (\tilde b_1^\dagger \tilde b_1 - \tilde b_1 \tilde b_1^\dagger)(\tilde b_2^\dagger \tilde b_2 - \tilde b_2 \tilde b_2^\dagger)\ ,
\end{equation}\begin{equation}\label{PRIMBAS1}
Y_{(0,-1)} := \tilde b_1^\dagger \tilde b_1 \tilde b_2\ ,\quad  Y_{(0,1)} := \tilde b_1^\dagger \tilde b_1 \tilde b_2^\dagger\ ,\quad  Y_{(-1,0)} := \tilde b_1 \tilde b_2 \tilde b_2^\dagger \ ,\quad Y_{(1,0)} := \tilde b_1^\dagger \tilde b_2 \tilde b_2^\dagger\ .
\end{equation}
\begin{multline}\label{PRIMBAS2}
Y_{(-1,-1)} := \tilde b_1 \tilde b_2\ ,\quad  Y_{(1,-1)} := \tilde b_1^\dagger \tilde b_2\ ,\quad  Y_{(-1,1)} :=   \tilde b_1 \tilde b_2^\dagger\ ,\quad Y_{(1,1)} := \tilde b_1^\dagger \tilde b_2^\dagger\ ,\\ 
Y_{(0,2)} := \tilde b_1^\dagger \tilde b_1(\tilde b_2^\dagger \tilde b_2 - \tilde b_2 \tilde b_2^\dagger)\ ,\quad Y_{(2,0)} := (\tilde b_1^\dagger \tilde b_1 - \tilde b_1 \tilde b_1^\dagger) \tilde b_2 \tilde b_2^\dagger\ ,
\end{multline}
\begin{multline}\label{PRIMBAS3}
Y_{(2,-1)} := (\tilde b_1^\dagger \tilde b_1 - \tilde b_1 \tilde b_1^\dagger)  \tilde b_2\ ,\quad  Y_{(2,1)} := (\tilde b_1^\dagger \tilde b_1 - \tilde b_1 \tilde b_1^\dagger)  \tilde b_2^\dagger\ ,\\  Y_{(-1,2)} := \tilde b_1 (\tilde b_2^\dagger \tilde b_2 - \tilde b_2 \tilde b_2^\dagger)\ ,\quad Y_{(1,2)} := \tilde b_1^\dagger (\tilde b_2^\dagger \tilde b_2 - \tilde b_2 \tilde b_2^\dagger)\ .
\end{multline}

Then  $\{Y_{(j,k)}\ : (j,k)\in \{-1,0,1,2\}^2\}$ is a basis of $\cL(\cH)$ consisting of eigenvectors of $\cD_A$. In particular, $\cD_A Y_j = \lambda_j Y_j$ where 
\begin{equation}\label{LAMJDEF}
\cD_A Y_{(j,k)} = (|j|+|k|)Y_{(j,k)}\ .
\end{equation}
Finally $Y_{(0,0)}$ is a density matrix, and hence is the unique steady state for $\cD_A$. 
\end{lem}

We shall also need the dual basis to $\{Y_{(j,k)}\ : (j,k)\in \{-1,0,1,2\}^2\}$; that is,   the unique basis $\{X_{(j,k)}\ : (j,k)\in \{-1,0,1,2\}^2\}$ of $\cL(\cH_A)$ such that $\langle X_{(j,k)},Y_{(\ell,m)}\rangle = \delta_{j,\ell}\delta_{k,m}$ for all $(j,k)$ and $(\ell,m)$,  where
$\langle X,Y\rangle := \tau(X^*Y)$ is the normalized Hilbert-Schmidt inner product on $\cL(\cH_A)$.

\begin{lem}\label{DUALBASIS} The dual basis $\{X_{(j,k)}\ : (j,k)\in \{-1,0,1,2\}^2\}$ to the basis  of $\cL(\cH_A)$ consisting of eigenvectors of $\cD_A$ specified in Lemma~\ref{EIGBASDA} is given by 
\begin{equation}\label{DUALBASIS1} 
X_{(0,0)} = \one \quad{\rm and}\quad X_{(2,2)} = -4\tilde b_1\tilde b_1^\dagger \tilde b_2^\dagger \tilde b_2\ ,
\end{equation}
\begin{equation}\label{DUALBASIS2} 
X_{(0,-1)} = 4\tilde b_2\ ,\quad X_{(0,1)} = 4\tilde b_2^\dagger\ , \quad X_{(-1,0)}  = 4\tilde b_1\, \quad X_{(1,1)}  = 4\tilde b_1^\dagger\ ,
\end{equation}
\begin{multline}\label{DUALBASIS3} 
X_{(-1,-1)}  = 4\tilde b_1\tilde b_2\ ,\quad X_{(1,1)}  = 4\tilde b_1^\dagger \tilde b_2\ , \quad X_{(-1,1)}  = 4 \tilde b_1 \tilde b_2^\dagger \, \\ 
X_{(1,1)}  = 4\tilde b_1^\dagger \tilde b_2^\dagger\ ,\quad X_{(0,2)}  = 4\tilde b_2^\dagger \tilde b_2\ , \quad X_{(2,0)}  = -4 \tilde b_1 \tilde b_1^\dagger\ ,
\end{multline}
\begin{equation}\label{DUALBASIS4} 
X_{(2,-1)}  = -4\tilde b_1\tilde b_1^\dagger \tilde b_2\ ,\quad X_{(2,1)}  = -4\tilde b_1\tilde b_1^\dagger \tilde b_2^\dagger\ , \quad 
X_{(-1,2)}  = 4\tilde b_1\tilde b_2^\dagger \tilde b_2\, \quad X_{(1,2)}  = 4\tilde b_1^\dagger \tilde b_2^\dagger \tilde b_2\ .
\end{equation} 
Moreover, for all $(\ell,m)$, 
\begin{equation}\label{DUEIGVEC}
  \cD_A^\dagger X_{(\ell,m)} = (|\ell|+|m|) X_{(\ell,m)}\ .
  \end{equation}
\end{lem}

\begin{proof} Since  $\cD Y_{(j,k)} =(|j|+|k|)  Y_{(j,k)}$ 
for all $j,k$, 
$$(|\ell|+|m|)  \delta_{\ell,j} \delta_{(k,m)}= \langle X_{(\ell,m)} ,\cD Y_{(j,k)})\rangle =  \langle \cD^\dagger X_{(\ell,m)}, Y_{(j,k)}\rangle$$
from which it follows that for all $(\ell,m)$,  $\cD^\dagger(X_{(\ell,m)}) =(|\ell|+|m|) X_{(\ell,m)}$. 

 Therefore, the basis $\{X_{(j,k)}\ : (j,k)\in \{-1,0,1,2\}^2\}$ consists of eigenvectors of $\cD_A$, with eigenvalues specified in \eqref{DUEIGVEC}.  As in Remark~\ref{DUGENSV}, one can again 
use separation of variables to diagonalize $\cD_A^\dagger$, and the dual basis elements will  be products.  Simple  computations then
yield the dual basis. 
The results, which can be readily verified,  are summarized in \eqref{DUALBASIS1}, \eqref{DUALBASIS2}, \eqref{DUALBASIS3} and \eqref{DUALBASIS4}.
 \end{proof}
 
  Recall that for a Lindblad generator $\cL$ acting on operators on a  $2^n$ dimensional Hilbert space equipped with a set  of  fermionic annihilators $\{a_1,\dots,a_n\}$, for $t\geq 0$
the symbol semigroup $\Gamma_{t,\cL}: \cQ \to \cQ$ is given by
 \begin{equation}\label{SYMMAPTDEF}
\left( \Gamma_{t,\cL}(Q) \right)_{j,k} = \tau\left(e^{t\cL}(\rho_Q) a^\dagger_k a_j\right)\ .
 \end{equation} 
 As a first application of Lemma~\ref{EIGBASDA}, we compute the symbol semigroup  of $e^{t\cD_A}$.  
 
 \begin{lem}\label{SYMMAP22} With respect to the fermion  annihilators $\{b_1,b_2\}$ action on $(\C^2)^{\otimes 2}$, the symbol map $\Gamma_{t,\cD_A}$ is given by
 \begin{equation}\label{SYMMAPTDA}
 \Gamma_{t,\cD_A}(Q) = (1-e^{-2t})\left[\begin{array}{cc} 1 & 0\\ 0 & 0\end{array}\right] + e^{-2t}Q\ . 
 \end{equation}
 \end{lem}
 
 \begin{proof} By \eqref{SYMMAPTDEF},
\begin{equation}\label{SYMMAPTDA1}
 \left[ \Gamma_{t,\cD_A}(Q)\right]_{j,k} = \tau\left(e^{t\cD_A}(\rho_Q) b^\dagger_k b_j\right) = \tau\left(\rho_Q e^{t\cD_A^\dagger}(b^\dagger_k b_j)\right) \  .
 \end{equation}

 Note that for $j,k= 1,2$, $b_j^\dagger b_k = \tilde b_j \tilde b_k$. Therefore,  by Lemma~\ref{EIGBASDA},
 $b_1^\dagger b_2$, $b_2^\dagger b_1$ and  $b_2^\dagger b_2$ are eigenvectors of $\cD_A^\dagger$ with eigenvalue $-2$.   Next, $b_1^\dagger b_1 = \one - b_1b_1^\dagger$, and 
 $b_1b_1^\dagger$ is also an eigenvector of $\cD_A^\dagger$ with eigenvalue $-2$. 
 $$
 e^{t\cD_A^\dagger} b_1^\dagger b_1 = e^{t\cD_A^\dagger}(\one - b_1b_1^\dagger) = \one - e^{-2t} (b_1b_1^\dagger) = (1-e^{-2t})\one + e^{-2t}b_1^\dagger b_1 \ .
 $$
 Altogether,
 $$e^{t\cD_A^\dagger} b_k^\dagger b_j =  \delta_{(j,k),(1,1)}(1-e^{-2t})\one  + e^{-2t} b_k^\dagger b_j\ ,$$
 and now \eqref{SYMMAPTDA} follows from \eqref{SYMMAPTDA1}.
  \end{proof}

  We next compute $\Gamma_{t,\cD}$, the symbol map for $\cD$, with respect to the left Jordan-Wigner annihilators.

  \begin{lem}\label{DISSSYMMAP} Let $S$ and $P$  be the $N\times N$ matrices given in block form by
\begin{equation}\label{TDEFN}
S =  \left[\begin{array}{cc} \frac12 \left[\begin{smallmatrix} 1 & 1\\1 & 1\end{smallmatrix}\right] & 0 \\ 0 & 0\end{array}\right] \quad{\rm and}\quad 
P = \left[\begin{array}{cc} \left[\begin{smallmatrix} 1 & 0\\0 & 1\end{smallmatrix}\right] & 0 \\ 0 & 0\end{array}\right] 
\ .
\end{equation}
where the $0$ in the lower right denotes the $(N-2)\times (N-2)$ zero matrix.  
The symbol map $\Gamma_{t,\cD}$ with resect to $\{a_1,\dots,a_N\}$, the set of left Jordan-Wigner annihilators is given as by
\begin{equation}\label{DISSSYMMAP1Y}
  \Gamma_{t,\cD}(Q) = (1-e^{-2t}) S + e^{-t P} Q e^{-t P}\ .
  \end{equation} 
  \end{lem}
  
\begin{proof} Let $\rho_Q$ be the GIG state whose symbol is $Q\in \cQ$ for the annihilators $\{a_1,\dots,a_N\}$. It is easiest to compute the symbol of $e^{t\cD}\rho_Q$ using  the annihilators $\{c_1,\dots,c_N\}$, out of which we have constructed eigenvectors of $\cD$. 
  Since $c_j = \sum_{k=1}^NU_{j,\ell}c_\ell$, where $U$ is the {\em self-adjoint} $N\times N$ unitary matrix specified below \eqref{UTRANS}, the symbol of $\rho_Q$ for these annihilators; i.e., the $N\times N$ matrix whose $j,k^{{\rm th}}$ entry is $\tau(r_Q c_k^\dagger c_j)$, is given by $U Q U $.

To compute the symbol semigroup $\{\widetilde{\Gamma}_{t,\cD}\}_{t\geq 0}$ with respect to the annihilators $\{c_1,\dots,c_N\}$,   note as before that $\tau\left(e^{t\cD}(\rho_Q) c_k^\dagger c_j\right) = 
  \tau\left(\rho_Q e^{t\cD}(c_k^\dagger c_j)\right)$
  For $j,k>2$, $\cD^\dagger(c_k^\dagger c_j) = 0$, and hence for $j,k > 2$, $\left[\tau\left(e^{t\cD}(\rho_Q) c_k^\dagger c_j\right)\right]_{j,k} = (U Q U)_{j,k}$. 
Next, for $k>2$, $\cD(c_j) = 0$, while $\cD(c_j^\dagger) = -c_j^\dagger$ for $k=1,2$. Then by the separation of variables formula,  for $j=1,2$ and $k> 2$, 
$\left[\tau\left(e^{t\cD}(\rho_Q) c_k^\dagger c_j\right)\right]_{j,k} = e^{-t}(U Q U^*)_{j,k}$. Now making essentially the same computations that were made in the proof of Lemma~\ref{SYMMAP22},
we find for $1 \leq j,k\leq 2$,  $\left[\tau\left(e^{t\cD}(\rho_Q) c_k^\dagger c_j\right)\right]_{j,k} = (1-e^{-2t}) \delta_{j,1}\delta_{k,1} + e^{-2t}(U Q U)_{j,k}$\ .
Therefore, defining ${\displaystyle S' := 
\left[\begin{array}{cc} \left[\begin{smallmatrix} 1 & 0\\0 & 0\end{smallmatrix}\right] & 0 \\ 0 & 0\end{array}\right] }$, all of this can be summarized as 
$$
\widetilde{\Gamma}_{t,\cD}(UQU) =  (1-e^{-2t}) S' + e^{-tP} UQU e^{-tP}\ .
$$
Therefore, the symbol semigroup $\{\Gamma_{t,\cD}\}_{t\geq 0}$with respect to the annihilators $\{a_1,\dots,a_N\}$ is given by
$$
\Gamma_{t,\cD}(Q) = (1-e^{-2t}) U S'U + U e^{-tP} UQU e^{-tP} U\ .
$$
Because of the block structure of $U$,  $US'U = S$ and $Ue^{-tP} U = e^{-tP}$, and this proves 
\eqref{DISSSYMMAP1Y}. 
\end{proof}

As is well known, if $\rho_{Q}$ is the GIG state with symbol $Q$ (with respect to the left Jordan-Wigner annihilators), then $e^{-it\widehat{H}} \rho_Q  e^{it\widehat{H}}$ is the GIG state with symbol 
$e^{-itH}Q e^{it H}$.   (See \eqref{SQ1} and \eqref{SQ2} in Appendix~\ref{GIGSTATESAPP}). That is, with  $\cK(\rho) = -i[\widehat{H},\rho]$ as in \eqref{KOPDEF}, so that $\cK$ is a coherent Lindblad generator, its symbol map  $\Gamma_{t,\cK}$ is given by 
\begin{equation}\label{SYMSEMK}
\Gamma_{t,\cK}(Q) = e^{-it H} Q  e^{it H}\ .
\end{equation}

We are now in a position to write down an equation  that must be satisfied by the symbol  of any GIG steady state $\rho_Q$  for $\cL_\gamma = \cK + \gamma \cD$. 

\begin{lem}\label{KEYEQLEM}   Let $S$ and $P$  be the $N\times N$ matrices specified in \eqref{TDEFN}.
Define $D$ mapping $\cQ$ to the self-adjoint $N\times N$ matrices by
\begin{equation}\label{DMAPONQ}
D(Q) :=   2S - PQ - QP \ .
\end{equation}
Then a GIG density matrix $\rho_Q$ satisfies $\cL_\gamma \rho_Q = 0$ if and only if its symbol $Q$ satisfies
\begin{equation}\label{GIGSSEQN}
i[H,Q] = \gamma D(Q)\ .
\end{equation}
\end{lem}

\begin{proof} The GIG state $\rho_Q$ satisfies $\cL_\gamma \rho_Q = 0$ if and only if $\Gamma_{\cL_\gamma, t}(Q) = Q$ for all $t\geq 0$, and hence if and only if 
${\displaystyle  \frac{{\rm d}}{{\rm d}t}\Gamma_{\cL_\gamma,t}(Q)\bigg|_{t=0}= 0}$. The $j,k^{{\rm th}}$ entry of this matrix is
$$
\tau(\cL_\gamma(\rho_Q) a_k^\dagger a_j) = \tau(\cK (\rho_Q) a_k^\dagger a_j)  + \gamma \tau(\cD(\rho_Q) a_k^\dagger a_j)\ .
$$
Therefore,
$$
\frac{{\rm d}}{{\rm d}t}\Gamma_{\cL_\gamma,t}(Q)\bigg|_{t=0}  = \frac{{\rm d}}{{\rm d}t}\Gamma_{\cK,t}(Q)\bigg|_{t=0}  + \gamma \frac{{\rm d}}{{\rm d}t}\Gamma_{\cD,t}(Q)\bigg|_{t=0} 
$$
Differentiating \eqref{SYMSEMK} yields $\frac{{\rm d}}{{\rm d}t}\Gamma_{\cK,t}(Q)\bigg|_{t=0} = -i[H,Q]$. 
Next, 
differentiating the formula \eqref{DISSSYMMAP1Y} provided in Lemma~\ref{DISSSYMMAP}  yields
${\displaystyle 
\frac{{\rm d}}{{\rm d}t}\Gamma_t^{\cD}(Q)\bigg|_{t=0}   =  D(Q)}$
where
$D(Q) =  2 S -PQ - QP$.
\end{proof}

Up until now in this section, we have discussed the particular choice of the dissipator $\cD$ specified in \eqref{AMPATENINT}.  It is easy to adapt these considerations to the full set of 
dissipators $\cD_{\cU,\mu_1,\mu_2,\lambda}$ specified in \eqref{GENDISSDEFN}.  Recall that the case we have considered up to this point is given by $\mu_1=1$, $\mu_2= 0$, $\lambda = \frac12$ and the admissible unitary $U$ whose upper-left $2\times 2$ block is given by \eqref{UPLEFBLOCK} represents $\U$.  

Theorem~\ref{FMDIAG} provides the explicit diagonalization of all of  these dissipators. The spectrum  depends only on $\lambda$.  There is a unique zero mode, which is independent of 
$\lambda$, and while the non-zero eigenvalues depends on $\lambda$, the corresponding eigenspaces do not; that is, if $X$ is an eigenvector of the dissipator for some values of 
$\lambda$, and is not in the null space,  it is an eigenvector for every value of $\lambda$ although the eigenvalue will  depends on $\lambda$.  For these reasons, the computation we have made of $\Gamma_{t,\cD}$ is easily adapted to yield the computation of 
$\Gamma_{t,\cD_{\cU,,\mu_1,\mu_2,\lambda}}$. We record the result, first for the case in which $\cU$ is the equivalence class of the identity; i.e., $\cU = \{\one\}$.

  \begin{lem}\label{DISSSYMMAPV} Let $S_{\mu_1,\mu_2}$ and $P_\lambda$  be the $N\times N$ matrices given in block form by
\begin{equation}\label{TDEFNVARIANT}
S_{\mu_1,\mu_2} :=  \left[\begin{array}{cc}  \left[\begin{smallmatrix} \mu_1 & 0\\0 & \mu_2\end{smallmatrix}\right] & 0 \\ 0 & 0\end{array}\right] \quad{\rm and}\quad 
P_\lambda  := 2\left[\begin{array}{cc} \left[\begin{smallmatrix} \lambda  & 0\\0 & 1-\lambda \end{smallmatrix}\right] & 0 \\ 0 & 0\end{array}\right] 
\ .
\end{equation}
where the $0$ in the lower right denotes the $(N-2)\times (N-2)$ zero matrix.  
The symbol semigroup  $\{\Gamma_{t,\cD_{\{\one\},\mu_1,\mu_2,\lambda}}\}_{t\geq 0}$  is given as by
\begin{equation}\label{DISSSYMMAP1}
  \Gamma_{t,\cD_{\lambda,\mu_1,\mu_2}}(Q) = (1-e^{-2t}) S_{\mu_1,\mu_2} + e^{-t P_\lambda } Q e^{-t P_\lambda}\ .
  \end{equation} 
  \end{lem}
  
  \begin{proof} This is essentially a repetition of the first part of the  proof of Lemma~\ref{DISSSYMMAP}, requiring only a somewhat more intricate notation. 
  \end{proof} 
  
  This can be translated into the symbol semigroup  $\{\Gamma_{t,\cD_{\cU,\mu_1,\mu_2,\lambda}}\}_{t\geq 0}$ for any other equivalence class of admissible unitaries as in the second part of the
  proof of Lemma~\ref{DISSSYMMAP}. Let $U$ be an admissible unitary representing $\cU$. Then 
\begin{equation}\label{DISSSYMMAP1B}
  \Gamma_{t,\cD_{\lambda,\mu_1,\mu_2}}(Q) = (1-e^{-2t}) U S_{\mu_1,\mu_2}U ^\dagger  + e^{-t U P_\lambda U ^\dagger } Q e^{-t U P_\lambda U^\dagger}\ .
  \end{equation} 
Note that  $US_{\mu_1,\mu_2}U^\dagger$ and $U P_\lambda U ^\dagger$ always commute. 
  
  It is now a simple matter to extend Lemma~\ref{KEYEQLEM} to this more general case. Define $D_{\cU,\mu_1,\mu_2,\lambda}$ mapping $\cQ$ to the space of self-adjoint $N\times N$ matrices by
  \begin{equation}\label{NEWDDEF}
  D_{\cU,\mu_1,\mu_2,\lambda}(Q) = 2U S_{\mu_1,\mu_2}U^\dagger  - U P_\lambda U^\dagger  Q - Q U P_\lambda U^\dagger\ 
  \end{equation}
  where $U$ represents $\cU$. 
  
  Then a GIG state $\rho_Q$ satisfies $\cK(\rho_Q) + \gamma \cD_{\cU,\mu_1,\mu_2,\lambda}(\rho_Q) =0$ if and only if
  \begin{equation}\label{NEWDDEF2}
  i [H,Q] = \gamma D_{\cU,\mu_1,\mu_2,\lambda}(Q)\ .
  \end{equation}

\begin{rem}\label{PHSSG} Replacing $\mu_j$ by $1-\mu_j$ for $j=1,2$ is a particle-hole transform of the generator because it replaces 
annihilators with creators and {\em vice-verse} in  the jump operator defining the dissipator. Doing the same in the Hamiltonian changes $\widehat{H}$ into $-\widehat{H}$. 
The results collected here will be applied later to investigate the particle-hole symmetry of our models. 
\end{rem}

The rest of this section concerns the diagonalization of $H$, from which diagonalizations of $\widehat{H}$ and $\cK$ readily follow. This is well-known, but to fix the notation we  briefly recall the relevant facts.

\begin{lem}\label{HAMSYMDIAG} For $\ell=1,\dots,N$, define ${\boldsymbol \varphi}_\ell\in \C^N$ by
\begin{equation}\label{HPDIAGN1}
({\boldsymbol \varphi}_\ell)_j  := \sqrt{\frac{2}{N+1}}\sin\left(\frac{\pi \ell j}{N+1}\right)
\end{equation}
and define $\lambda_\ell\in \R$ by
\begin{equation}\label{HPDIAGN2}
\lambda_\ell  := -2\cos\left(\frac{\pi\ell}{N+1}\right)\ .
\end{equation}
Then $\{{\boldsymbol \varphi}_1,\dots,{\boldsymbol \varphi}_N\}$ is an orthonormal basis of $\C^N$ and  for $H = -\sum_{j=1}^{N-1}(\delta_{j,j+1}+ \delta_{j+1,j})$,
\begin{equation}\label{HPEIGVECN2}
H = \sum_{\ell=1}^N  \lambda_\ell |{\boldsymbol \varphi}_\ell\rangle\langle {\boldsymbol \varphi}_\ell|\ .
\end{equation}
The spectrum of $H$ is non-degenerate, and moreover, for $1 \leq j < k \leq N$,  $\lambda_j < \lambda_k$. 
\end{lem}

\begin{proof} This lemma is the solution of the discrete ``particle in a box'' problem, which is elementary and well-known.  The final statement follows from the fact that $-\cos(\theta)$ is strictly increasing on $(0,\pi)$. 
\end{proof}

Now standard methods of second quantization yields the diagonalization of $\widehat{H} = \sum_{j,k=1}^N H_{j,k}a_j^\dagger a_k$ for this choice of $H$. 

\begin{lem}\label{HPSPECDECN}  Let  $\{a_1,\dots,a_N\}$ be the set of left Jordan-Wigner  annihilators, and define another set of annihilators 
$\{\widehat{{\boldsymbol \varphi}}_1,\dots, \widehat{{\boldsymbol \varphi}}_N\}$ in terms of the orthonormal basis 
$\{{\boldsymbol \varphi}_1,\dots,{\boldsymbol \varphi}_N\}$ of $\C^N$ using \eqref{SQ1} in Appendix~\ref{GIGSTATESAPP}. Let $\{\ {\boldsymbol \varPhi}_K\ :\ K\subset \{1,\dots,N\ \}\}$ be the orthonormal basis of $\cH$ defined as in \eqref{PHIKDEF} of Appendix~\ref{GIGSTATESAPP}
using  $\{\widehat{{\boldsymbol \varphi}}_1,\dots, \widehat{{\boldsymbol \varphi}}_N\}$ in place of $\{\tilde a_1,\dots,\tilde a_N\}$.  Then for 
$\widehat{H} = -\sum_{j=1}^{N-1}(a_j^\dagger a_{j+1} + a_{j+1}^\dagger a_j)$, 

\begin{equation}\label{HPSPECDECN1} 
\widehat{H} = \sum_{K\subset\{1,\dots,N\} }\lambda_K |{\boldsymbol \varPhi_K}\rangle\langle {\boldsymbol \varPhi_K}|
\end{equation}
where for $\ell\in \{1,\dots,N\}$ and $K \subseteq \{1,\dots,N\}$
\begin{equation}\label{HPDIAGN2X} 
\lambda_\ell  := -2\cos\left(\frac{\pi\ell}{N+1}\right)\quad{\rm and}\quad \lambda_K := \sum_{\ell\in K}\lambda_\ell\ 
\end{equation} 
with the understanding that $\lambda_\emptyset = 0$.  
\end{lem}

\begin{rem} Since ${\boldsymbol \varphi}_j$ is real for all $j$, the formula for $\widehat{\boldsymbol \varphi}_j$ simplifies to 
\begin{equation}\label{TRANSIMP}
\widehat{\boldsymbol \varphi}_j = \sum_{k=1}^N (\widehat{\boldsymbol \varphi}_j )^{{\phantom \dagger}}_k a_k^{{\phantom \dagger}}\ .
\end{equation}
\end{rem}

\begin{proof}  By \eqref{HPEIGVECN2}, \eqref{TRANSIMP} and the definition \eqref{GIG} of $\widehat{H}$ in terms of $H$, 
$$
\widehat{H} = \sum_{j=1}^N \lambda_j  \widehat{{\boldsymbol \varphi}}_j^\dagger  \widehat{{\boldsymbol \varphi}}_j\ .
$$
By \eqref{SQCQUANZ} in Appendix~\ref{GIGSTATESAPP},  $\widehat{{\boldsymbol \varphi}}_\ell^\dagger \widehat{{\boldsymbol \varphi}}_\ell^{\phantom{\dagger}} |{\boldsymbol \varPhi}_K\rangle\langle {\boldsymbol \varPhi}_K| = 
|{\boldsymbol \varPhi}_K\rangle\langle {\boldsymbol \varPhi}_K|$ for 
$\ell\in K$ and $\widehat{{\boldsymbol \varphi}}_\ell^\dagger \widehat{{\boldsymbol \varphi}}_\ell^{\phantom{\dagger}}|{\boldsymbol \varPhi}_K\rangle\langle {\boldsymbol \varPhi}_K| =0$ for 
$\ell\notin K$, and hence
$$
\widehat{H}  =  \sum_{\ell=1}^N \lambda_\ell \left(\sum_{K\ni \ell} |{\boldsymbol \varPhi}_K\rangle\langle {\boldsymbol \varPhi}_K|\right) = 
\sum_{K\subset\{1,\dots,N\} }\left(\sum_{\ell\in K}\lambda_\ell\right) |{\boldsymbol \varPhi}_K\rangle\langle {\boldsymbol \varPhi}_K| \ ,
$$
and this proves \eqref{HPSPECDECN1} and \eqref{HPDIAGN2X}. 
\end{proof}

\section{The  symbol semigroup of $\cL_\gamma$}\label{SYMSGSEC}

This section is devoted to  the symbol semigroup of $\cL_\gamma$ which completely describes the evolution of GIG states under that action of $\cL_\gamma$. 
We make extensive use of the explicit diagonalization of $H = -\sum_{j=1}^{N-1}(\delta_{j,j+1}+ \delta_{j+1,j})$ provided by Lemma~\ref{HAMSYMDIAG}, and hence throughout this section, we restrict our attention to this choice of $H$. 

We also restrict our attention to case in which $\cD$ is given by \eqref{AMPATENINT} which turns out to be a  case requiring greater care. The analysis extends
easily to the more general case in which we replace $\cD$ by $\cD_{\cU,\mu_1,\mu_2,\lambda}$ as in \eqref{GENDISSDEFN} for any equivalence class $\cU$ if admissible unitaries, any 
$0 \leq \mu_1,\mu_2 \leq 1$ and any $0 < \lambda < 1$. The analysis would even simplify significantly for $0 < \mu_1,\mu_2 < 1$ since in that case the upper-left $2\times 2$ block of $US_{\mu_1,\mu_1}U^\dagger$ would have  both its eigenvalues in the open interval $(0,1)$.  Instead, we explicitly treat the more subtle case in which  the spectrum of $U S_{\mu_1,\mu_2}U^\dagger$ is $\{0,1\}$. This makes both the statement and the proof of Theorem~\ref{UNIQGIGSS} more intricate than it otherwise would be; see Remark~\ref{SSSYMSC} below.

\begin{thm}\label{SYMSEMLGAMM}
 Let $P$   be the $N\times N$ matrix specified in \eqref{TDEFN}. Let $H = -\sum_{j=1}^{N-1}(\delta_{j,j+1}+ \delta_{j+1,j})$.    
Define 
\begin{equation}\label{GDEFN}
G_\gamma = -\gamma P + iH\ .
\end{equation}
Then 
\begin{equation}\label{SOLNINT}
\Gamma_{t,\cL_\gamma}(Q) = 2\gamma \int_0^t e^{s G_\gamma}S e^{sG_\gamma^\dagger} {\rm d}s + e^{tG_\gamma} Q e^{tG_\gamma^\dagger}
\end{equation}
\end{thm}

\begin{proof} One can combine the expressions  for $\Gamma_{\cD_t}$ and $\Gamma_{\cK,t}$ using the Trotter product formula  to obtain \eqref{SOLNINT}. This is done in a somewhat more general setting in 
Theorem 5.19 of \cite{C26}.
\end{proof}

Because $G_\gamma+G_\gamma^\dagger = -2\gamma P \leq 0$, $G_\gamma$ is a contraction semigroup generator; see \eqref{COSGGEN}  in Appendix~\ref{GIGSTATESAPP}.   If $G_\gamma {\boldsymbol \varphi} = \lambda {\boldsymbol \varphi}$, then for all $t\geq 0$,
$$
e^{t\Re(\lambda)}\|{\boldsymbol \varphi}\| = \|e^{tG_\lambda }{\boldsymbol \varphi}\| \leq \|{\boldsymbol \varphi}\|\ .
$$
It follows that $\Re(\lambda) \leq 0$ for all  $\lambda\in  \sigma(G_\gamma)$, the set of all eigenvlaues of $G_\lambda$. 
The {\em spectral gap} of $G_\gamma$  is the number
$a_{G_\gamma}$ given by
\begin{equation}\label{SGAPDEF}
a_{G_\gamma} = \min\{ -\Re \lambda\ :\ \lambda \in \sigma(K) \ \}\ .
\end{equation}

\begin{lem}\label{GSPEC}  The contraction semigroup generator $G_\gamma$ defined by \eqref{GDEFN} has a strictly positive spectral gap $a_{G_\gamma}$.   For 
all $b < a_{G_\gamma}$, there  is a constant $M_{\gamma,b}$ such 
$$
\|e^{tG}\| = \|e^{t G^\dagger}\| \leq M_{\gamma,b} e^{-bt}\ .
$$

\end{lem}

\begin{proof} Let ${\boldsymbol \varphi}$ be a unit vector in $\C^N$ such that $G_\gamma {\boldsymbol \varphi} = \lambda {\boldsymbol \varphi}$.  Then by the definition \eqref{GDEFN}, 
and because $P$ is an orthogonal  projection,
\begin{equation}\label{GSPEC1} 
\lambda = \gamma\langle {\boldsymbol \varphi} ,P {\boldsymbol \varphi} \rangle + i \langle {\boldsymbol \varphi} , H  {\boldsymbol \varphi} \rangle = -\gamma \|P {\boldsymbol \varphi}\|^2 + 
 i \langle {\boldsymbol \varphi} , H  {\boldsymbol \varphi} \rangle \ .
\end{equation}
Since $H$ is self-adjoint $\langle {\boldsymbol \varphi} , H  {\boldsymbol \varphi} \rangle$ is real, and this much implies that $\lambda$ is in the closed left side of the complex plane. 
By \eqref{GSPEC1}, $\lambda$ is purely imaginary if and only if 
$P{\boldsymbol \varphi} = 0$ in which case ${\boldsymbol \varphi}$ is an eigenvector of $H$. We have seen in 
Lemma~\ref{HAMSYMDIAG} that all of the eigenspaces of $H$ are one dimensional, and hence up to a phase, ${\boldsymbol \varphi} = {\boldsymbol \varphi}_\ell$ for some $\ell \in \{1,\dots,N\}$. 
By \eqref{HPDIAGN1},
 $$
\|P{\boldsymbol \varphi_\ell}\|^2 = \frac{2}{N+1}\sum_{j=1}^2\sin^2\left(\frac{\pi \ell j}{N+1}\right) > 0\ ,
$$
and hence  $P{\boldsymbol \varphi} = 0$ is impossible. 
This contradiction  proves that no eigenvalue of $G$ is purely imaginary.  The final statement is a standard consequence of the existence of the spectral gap, and if $G$ is diagonalizable, one can take $b=a$. 
\end{proof}

Lemma~\ref{GSPEC} provides enough information about the rate of relaxation of $e^{tG_\gamma}$ to prove uniqueness of the GIG steady state, and to determine when it is, or is not, strictly positive. 

\begin{thm}\label{UNIQGIGSS} There is a unique GIG state $\bar\rho_\gamma$ such that $\cL_\gamma \bar \rho_\gamma = 0$. Moreover:

\smallskip
\noindent{\it (1)}  The symbol of $\bar\rho_\gamma$ is given by 
\begin{equation}\label{UNIQGIGSS1} 
\bar Q_\gamma = 2\gamma \int_0^\infty e^{s G}S e^{sG^\dagger} {\rm d}s\ ,
\end{equation}
where $S$ is given by \eqref{TDEFN}.   

\smallskip
\noindent{\it (2)} If $3$ does not divide $N+1$, then for all $\gamma$, $0 < \bar Q_\gamma < \one$, so that all eigenvalues of  $\bar Q_\gamma$ lie in the open interval $(0,1)$. 
 If $3$ divides $N+1$, then the null spaces of $\bar Q_\gamma$ and $\one - \bar Q_\gamma$,  are exactly the one dimensional eigenspaces of $H$ with eigenvalues 
$\lambda_{\frac{2}{3}(N+1)}$ and $\lambda_{\frac{1}{3}(N+1)}$ respectively. 

\smallskip
\noindent{\it (3)} If $3$ does not divide $N+1$, then for all $\gamma$, the density matrix $\bar\rho_\gamma$ is strictly positive, so that $\bar\rho_\gamma$
is a faithful state. If $3$ divides $N+1$, then  the null space of $\bar\rho_\gamma$ is spanned by the vectors ${\boldsymbol \varPsi}\in \cH$ such that either 
$$
 \left( \sum_{j=1}^N ({\boldsymbol \varphi}_{\frac23(N+1)})^{\phantom{\dagger}}_j a_j^\dagger  \right){\boldsymbol \varPsi} = 0 
 \quad{\rm or }\quad \left( \sum_{j=1}^N ({\boldsymbol \varphi}_{\frac13(N+1)})_j a_j^{\phantom{\dagger}}  \right){\boldsymbol \varPsi} = 0
$$ 
where $\{ {\boldsymbol \varphi}_1,\dots,{\boldsymbol \varphi}_N\}$ is the eigen-basis of $H$ defined in \eqref{HPDIAGN1}. That is, ${\boldsymbol \varPsi}$ is in the null space if and only if  in this state the ${\boldsymbol \varphi}_{\frac23(N+1)}$ mode is occupied, or the ${\boldsymbol \varphi}_{\frac13(N+1)}$ mode is unoccupied, or both.

\smallskip
\noindent{\it (4)} 
\begin{equation}\label{SYMBCONV1}
\frac12 \|e^{tG}\|^2  \leq \sup_{Q\in \cQ}\left\{ \left\Vert \Gamma_{t, \cL_\gamma}(Q) - \bar Q_\gamma\right\Vert \right\} \leq  \|e^{tG}\|^2 \ .
\end{equation}
\end{thm} 

\begin{proof} Let $\rho_Q$ be a GIG steady state of $\cL_\gamma$. Then by \eqref{SOLNINT}, for all $t\geq 0$,
\begin{equation}\label{SOLNINT2}
Q = 2\gamma \int_0^t e^{s G_\gamma}S e^{sG_\gamma^\dagger} {\rm d}s + e^{tG_\gamma} Q e^{tG_\gamma^\dagger}
\end{equation}
By Lemma~\ref{GSPEC}, $\lim_{t\to\infty}e^{tG} =0$ and therefore, $\lim_{t\to\infty}e^{tG_\gamma} Q e^{tG_\gamma^\dagger} = 0$. Therefore,
$$Q = \lim_{t\to\infty} 2\gamma \int_0^t e^{s G_\gamma}S e^{sG_\gamma^\dagger} {\rm d}s  = 2\gamma \int_0^\infty e^{s G_\gamma}S e^{sG_\gamma^\dagger} {\rm d}s\ .$$
Thus, there can be at most one GIG steady state for $\cL_\gamma$, and since there is at least one, there is exactly one such steady state, $\bar\rho_\gamma$, and its 
symbol is given by \eqref{UNIQGIGSS1}.
This proves part {\it (1)}. 

We next investigate the null-space of $\bar Q_\gamma$.  Define ${\boldsymbol \eta} := \frac{1}{\sqrt{2}}(1,1,0,\dots,0)$ in $\C^N$. Note that $S =  |{\boldsymbol \eta}\rangle\langle {\boldsymbol \eta}|$, and hence 
for any ${\boldsymbol \psi}\in \C^N$,
$\langle {\boldsymbol \psi}, \bar Q_\gamma {\boldsymbol \psi}\rangle = 2\gamma \int_0^\infty |\langle e^{sG_\gamma} {\boldsymbol \eta}, {\boldsymbol \psi}\rangle|^2{\rm d}s$. Therefore, 
\begin{equation}\label{FAITHf1}
\langle {\boldsymbol \psi}, \bar Q_\gamma {\boldsymbol \psi}\rangle \quad  = 0 \iff \quad  \langle e^{sG_\gamma} {\boldsymbol \eta}, {\boldsymbol \psi}\rangle = 0 \quad{\rm for\ all} \ s\geq 0\ .
\end{equation}
In this case, for all $s>0$, using the fact that $P {\boldsymbol \eta} ={\boldsymbol \eta}$, 
\begin{eqnarray*}
0 = \frac{{\rm d}}{{\rm d}s} \langle e^{sG_\gamma} {\boldsymbol \eta}, {\boldsymbol \psi}\rangle &=& \langle e^{sG_\gamma} (\gamma P + i H) {\boldsymbol \eta}, {\boldsymbol \psi}\rangle\\
&=& \gamma \langle e^{sG_\gamma} {\boldsymbol \eta}, {\boldsymbol \psi}\rangle + i \langle e^{sG_\gamma} H {\boldsymbol \eta}, {\boldsymbol \psi}\rangle
=  i \langle e^{sG_\gamma}  {\boldsymbol \eta}, H {\boldsymbol \psi}\rangle
\end{eqnarray*}
This shows that the null space of $\bar Q_\gamma$ is invariant under $H$, and therefore under $e^{tH}$ for all $t>0$. 

Now expand $0=\langle  {\boldsymbol \eta}, e^{t G}{\boldsymbol \psi}\rangle$ in the eigenbasis $\{{\boldsymbol \varphi}_1,\dots,
{\boldsymbol \varphi}_N\}$ of $H$ that we have computed above.  Then for all $t$, 
$$
0 = \sum_{\ell=1}^N e^{t \lambda_\ell} \langle {\boldsymbol \eta} ,{\boldsymbol \varphi}_\ell \rangle\langle {\boldsymbol \varphi}_\ell , {\boldsymbol \psi}\rangle 
$$
 As we have noted above, the eigenvalues  $\lambda_\ell$, given by \eqref{HPDIAGN2}, are strictly increasing in $\ell$.  If ${\boldsymbol \psi} \neq 0$, the is some $\ell_0$ such that 
$\langle {\boldsymbol \varphi}_{\ell_0} , {\boldsymbol \psi} \rangle \neq 0$, but $\langle {\boldsymbol \varphi}_\ell , {\boldsymbol \psi}\rangle = 0$ for all $\ell > \ell_0$.   Then 
\begin{equation}\label{FAITHf2}
0 = \lim_{t\to\infty}e^{-t\lambda_{\ell_0}} \left(\sum_{\ell=1}^N\left(e^{t \lambda_\ell} \langle {\boldsymbol \eta} ,{\boldsymbol \varphi}_\ell \rangle\langle {\boldsymbol \varphi}_\ell , {\boldsymbol \psi}\rangle\right)\right) =  \langle {\boldsymbol \eta} ,{\boldsymbol \varphi}_{\ell_0} \rangle\langle {\boldsymbol \varphi}_{\ell_0} , {\boldsymbol \psi}\rangle\ .
\end{equation}
By \eqref{HPDIAGN1},
\begin{equation}\label{FAITHf52}
 \langle {\boldsymbol \eta} ,{\boldsymbol \varphi}_\ell \rangle =  \frac{1}{\sqrt{N+1}}\left(\sin\left(\frac{\pi \ell }{N+1}\right) +\sin\left(\frac{2\pi \ell  }{N+1}\right)\right)\ .
\end{equation}
Let $\theta:= \frac{\pi\ell}{N+1}$ and note that $0 < \theta < \pi$ for all $\ell$. Because $\sin(\theta) + \sin(2\theta) = \sin(\theta)(1 + 2 \cos(\theta))$,
$\sin(\theta) + \sin(2\theta) =0$ if and only if $\cos(\theta) = -\frac12$, and hence $\theta = \frac{2\pi}{3}$.  Therefore, $\langle {\boldsymbol \eta} ,{\boldsymbol \varphi}_\ell \rangle =0$
only for $\ell = \frac{2}{3}(N+1)$, which is possible only if $3$ divides $N+1$.  If $3$ does not divide $N+1$, then  $\langle {\boldsymbol \eta} ,{\boldsymbol \varphi}_\ell \rangle \neq 0$
for any $\ell =1,\dots, N$. In particular, returning to \eqref{FAITHf2}, $\langle {\boldsymbol \eta} ,{\boldsymbol \varphi}_{\ell_0} \rangle \neq 0$, and hence 
$\langle {\boldsymbol \varphi}_{\ell_0} , {\boldsymbol \psi}\rangle$, contradicting the choice of $\ell_0$, This shows that when $3$ does not divide $N+1$, then 
$\langle {\boldsymbol \psi}, \bar Q_\gamma {\boldsymbol \psi}\rangle =0$ only for ${\boldsymbol \psi} =0$, and for other values of $N$, the null space is contained in the span of 
${\boldsymbol \varphi}_\ell = {\boldsymbol \varphi}_{\frac23 (N+1)}$.  
Moreover, 
$$
G_\lambda^\dagger   {\boldsymbol \varphi}_{\frac23 (N+1)} = (-\gamma - i\lambda_{\frac23 (N+1)}){\boldsymbol \varphi}_{\frac23 (N+1)}
$$
and 
$$
\langle {\boldsymbol \varphi}_{\frac23 (N+1)}, \bar Q_\gamma {\boldsymbol \varphi}_{\frac23 (N+1)}\rangle  = 
2\gamma \int_0^\infty e^{-2\gamma t} |\langle {\boldsymbol \eta}, {\boldsymbol \varphi}_{\frac23 (N+1)}\rangle|^2 = 0 \ .
$$
Therefore, the null space of $\bar Q_\gamma$ is exactly the span on ${\boldsymbol\varphi}_{\frac23 (N+1)}$. 

We next investigate the null space of $\one - \bar Q_\gamma < \one$.  Define the unit vector ${\boldsymbol \xi}\in \C^N$ by 
${\boldsymbol \xi} = \frac{1}{\sqrt{2}}(1,-1,0,\dots,0)$, noting that once again $P{\boldsymbol \xi}  = {\boldsymbol \xi}$. Define the $N\times N$ matrix $M$ by
$$
M := 2\gamma \int_0^\infty e^{t G_\gamma} |{\boldsymbol \xi} \rangle \langle {\boldsymbol \xi} |e^{t G_\gamma^\dagger}{\rm d} t\ .
$$
Since $P = |{\boldsymbol \xi} \rangle \langle {\boldsymbol \xi}| + |{\boldsymbol \eta } \rangle \langle {\boldsymbol \eta}|$,
$$
M +\bar Q_\gamma = 2\gamma \int_0^\infty e^{tG_\gamma} P e^{t G_\gamma^\dagger}{\rm d} t  = -\int_0^\infty e^{tG_\gamma} (G_\gamma + 
G_\gamma^\dagger) e^{t G_\gamma^\dagger}{\rm d} t = -\int_0^\infty \frac{{\rm d}}{{\rm d}t} e^{tG_\gamma}e^{tG_\gamma^\dagger} {\rm d}t = \one
$$
We now claim that $M$ is strictly positive when $3$ does not divide $N+1$, from which it then follows from $M +\bar Q_\gamma = \one$ that $\bar Q_\gamma < \one$. This proceeds just as in the analysis of the null-space of $\bar Q_\gamma$.  Since $P{\boldsymbol \xi} = {\boldsymbol \xi}$, we need only determine the set of  all $\ell$ such that  
$\langle {\boldsymbol \xi}, {\boldsymbol \varphi}_\ell\rangle = 0$. By direct computation  using
\eqref{HPDIAGN1},
\begin{equation}\label{FAITHf53}
 \langle {\boldsymbol \xi} ,{\boldsymbol \varphi}_\ell \rangle =  \frac{1}{\sqrt{N+1}}\left(\sin\left(\frac{\pi \ell }{N+1}\right) -\sin\left(\frac{2\pi \ell  }{N+1}\right)\right)\ .
\end{equation}
As before, define $\theta := \frac{\pi \ell}{N+1}$, noting for all $\ell = 1,\dots,N$,  $0 < \theta. < \pi$.  The only solution of $\sin(\theta) = \sin(2\theta)$ for such $\theta$ is  
$\theta = \frac{\pi}{3}$. If $N+1$ is not divisible by $3$, there is no $\ell$ such that $\frac{\pi \ell}{N+1} = \frac{\pi}{3}$, and in this case, arguing as with $\bar Q_\gamma$, we conclude $M >0$. 

If $N+1$ is divisible by $3$, define $\ell'' := \frac{N+1}{3}$, and one sees as above that the null space of $M$ is spanned by ${\boldsymbol \varphi}_{\frac13(N+1)}$. 
Hence the null space of $\one - \bar Q_\gamma$ is spanned by   ${\boldsymbol \varphi}_{\frac13(N+1)}$.

The passage from {\it(2)} to {\it (3)} follows easily from \eqref{SPECDEC}, \eqref{SQ1} and \eqref{RHOQ} in Appendix~\ref{GIGSTATESAPP} which show how to construct the unique GIG density matrix with symbol $Q$. 
For $K \subseteq\{1,\dots,N\}$ 
define an orthonormal basis $\{{\boldsymbol \varPhi}_K\}_{K\subseteq \{1,\dots,N\}}$ by
\begin{equation}\label{PHIKDEFVAR}
{\boldsymbol \varPhi}_K := \prod_{j=1}^{N} (\widehat{{\boldsymbol \psi}}_j  ^\dagger)^{({\boldsymbol \alpha}_K )_j} {\boldsymbol \varOmega}\ ,
\end{equation}
as in \eqref{PHIKDEF} except now use the fermionic modes $\{\widehat{\boldsymbol \psi}_1,\dots,\widehat{\boldsymbol \psi}_N\}$ where $\bar Q_\gamma = \sum_{j=1}^N \mu_j 
|{\boldsymbol \psi}_j\rangle \langle {\boldsymbol \psi}_j|$ is a diagonalization of $\bar Q_\gamma$ and 
\begin{equation}\label{SQ1VAR }
\widehat{{\boldsymbol \psi}}_j  = \left(\sum_{k=1}^N ({\boldsymbol \psi}_j)_k a_k^\dagger\right)^\dagger  = \sum_{k=1}^N \overline{({\boldsymbol \psi}_j)_k} a_k\ .
\end{equation}
It then follows from \eqref{RHOQ}  that 
$$
\bar\rho_\gamma {\boldsymbol \varPhi}_K = \left(\prod_{k\in K} \mu_k\right) \left( \prod_{j\notin K} (1-\mu_k)\right){\boldsymbol \varPhi}_{K}\ .
$$
Thus $\bar\rho_\gamma > 0$ exactly when $\mu_j\in (0,1)$ for all $j$, and by {\it (2)}, this is the case exactly when $N+1$ is not divisible by $3$.   Moreover, it is now clear that when $N+1$ is divisible by $3$,  
$\bar\rho_\gamma {\boldsymbol \varPhi}_K = 0$ exactly when $\frac{2}{3}(N+1)\in K$ or $\frac{1}{3}(N+1)\notin K$. This proves {\it (3)}. 

Next,  for any $Q\in \cQ$,  and any unit vector ${\boldsymbol \psi}\in \C^N$, 
\begin{eqnarray*}
|\langle {\boldsymbol \psi}(\Gamma_{\cL_\gamma,t}(Q) - \bar Q_\gamma){\boldsymbol \psi}\rangle|   &=& \left\vert  \langle {\boldsymbol \psi},e^{t G} Q e^{t G^\dagger}{\boldsymbol \psi}\rangle
 - 2\gamma\int_t^\infty  \langle {\boldsymbol \psi}, e^{sG} S e^{sG^\dagger}{\boldsymbol \psi}\rangle{\rm d}s\right\vert  \\
 &\leq& \max\left\{ \langle {\boldsymbol \psi},e^{t G} Q e^{t G^\dagger}{\boldsymbol \psi}\rangle \ ,\ 
2\gamma \int_t^\infty  \langle {\boldsymbol \psi}, e^{sG} S e^{sG^\dagger}{\boldsymbol \psi}\rangle{\rm d}s \right\}\\
&\leq&
\max\left\{ \langle {\boldsymbol \psi},e^{t G} Q e^{t G^\dagger}{\boldsymbol \psi}\rangle \ ,\ 
2\gamma \int_t^\infty  \langle {\boldsymbol \psi}, e^{sG} S e^{sG^\dagger}{\boldsymbol \psi}\rangle{\rm d}s \right\}\
\end{eqnarray*}
Then since $Q\leq \one$, $\langle {\boldsymbol \psi},e^{t G} Q e^{t G^\dagger}{\boldsymbol \psi}\rangle \leq \|e^{t G^\dagger}{\boldsymbol \psi}\|^2 \leq \|e^{tG^\dagger}\|^2$. Likewise, since 
$2\gamma S \leq -(G + G^\dagger)$, 
$$
2\gamma \int_t^\infty  \langle {\boldsymbol \psi}, e^{sG} S e^{sG^\dagger}{\boldsymbol \psi}\rangle{\rm d}s  \leq -\int_t^\infty  \langle {\boldsymbol \psi}, e^{sG} (G + G^\dagger) e^{sG^\dagger}{\boldsymbol \psi}\rangle{\rm d}s  =  \|e^{t G^\dagger}{\boldsymbol \psi}\|^2. 
$$
Since $\|e^{t G}\| = \|e^{t G^\dagger}\|$, this proves that $\|\Gamma_{\cL_\gamma,t}(Q) - \bar Q_\gamma\| \leq \|e^{t G}\|$.  Since $Q\in \cQ$ is arbitrary,  this proves  the upper bound in \eqref{SYMBCONV1}.  For the lower bound, suppose that $\left\Vert 2\gamma \int_t^\infty e^{sG} S e^{sG^\dagger}{\rm d}s\right\Vert \geq \frac12 \|e^{t G}\|^2$. Then 
$$
\|\Gamma_{\cL_\gamma,t}(0) - \bar Q_\gamma\|  \geq \frac12 \|e^{t G}\|^2\ .
$$
Otherwise, let ${\boldsymbol \varphi}$ and ${\boldsymbol \psi}$ be unit vectors such that $\langle {\boldsymbol \varphi}, e^{t G^\dagger}{\boldsymbol \psi}\rangle = \|e^{t G^\dagger}\|^2$.
Let $Q = |{\boldsymbol \varphi}\rangle\langle {\boldsymbol \varphi}|$.  Then
\begin{eqnarray*}
\langle {\boldsymbol \psi}(\Gamma_{\cL_\gamma,t}(Q) - \bar Q_\gamma){\boldsymbol \psi}\rangle   &=& 
\|e^{tG^\dagger}\|^2   -  \left\langle  {\boldsymbol \psi}, \left(2\gamma \int_t^\infty   e^{sG} S e^{sG^\dagger}{\rm d}s\right){\boldsymbol \psi}\right \rangle\\
&\geq&  \|e^{tG^\dagger}\|^2  - \frac12 \|e^{tG^\dagger}\|^2  = \frac12\|e^{tG^\dagger}\|^2 \ .
\end{eqnarray*}
This proves the lower bound in \eqref{SYMBCONV1}.
\end{proof}

\begin{rem}\label{SSSYMSC} If we replace $\cD$ by  $\cD_{\cU,\mu_1,\mu_2,\lambda}$ as in \eqref{GENDISSDEFN} for any 
$0 < \lambda < 1$ and any $0 < \mu_1,\mu_2 < 1$, parts {\it (2)} and {\it (3)} of Theorem~\ref{UNIQGIGSS} simplify considerably. In this case, for all values of $N\geq 3$, and all $\gamma>0$, $0 < \bar Q_\gamma  <1$, and consequently, $\bar\rho_\gamma> 0 $.  
In this case, with $S_{\mu_1,\mu_2}$ and $P_\lambda$ given by 
\begin{equation}\label{EXTREM1}
S_{\mu_1,\mu_2} \geq \frac12 \min\{\mu_1,\mu_2\}P_\lambda\ .
\end{equation}
 The contraction semigroup genarator becomes $G_\gamma = -\gamma P_\lambda + i H$. 
Then from 
$$
\langle {\boldsymbol \psi}, \bar Q_\gamma {\boldsymbol \psi}\rangle = 2\gamma \int_0^\infty \langle {\boldsymbol \psi}, e^{s G_\gamma}  
S_{\mu_1,\mu_2} e^{ s G_\gamma^\dagger}  {\boldsymbol \psi}\rangle {\rm d}s 
$$
it follows that $\langle {\boldsymbol \psi}, \bar Q_\gamma {\boldsymbol \psi}\rangle$ if and only if $\langle {\boldsymbol \psi}, e^{s G_\gamma}  
S_{\mu_1,\mu_2} e^{ s G_\gamma^\dagger}  {\boldsymbol \psi}\rangle= 0$ for all $s$. In particular, taking $s=0$, $\langle {\boldsymbol \psi}, S_{\mu_1,\mu_2} {\boldsymbol \psi}\rangle =0$.
Then by \eqref{EXTREM1}, $P_\lambda {\boldsymbol \psi} =0$. 
But in this case, $e^{sG_\gamma}{\boldsymbol \psi} = e^{-isH}{\boldsymbol \psi}$.  Since the null space of $P_\lambda$ is the same as the null space of $P$,  $\bar Q_\gamma {\boldsymbol \psi} =0$ if and only if $P H^n {\boldsymbol \psi} = 0$ for all $n$. Then ${\rm span}(\{H^n{\boldsymbol \psi}\ :\ n\geq 0\}$ is a subspace that is invariant under $H$ and contained in the null space of $P$. 
By Lemma~\ref{HAMSYMDIAG}, there is no eigenvector of $H$ in the null space of $P$, and hence ${\boldsymbol \psi} =0$.    

This proves that $\bar Q_\gamma >0$, and now as in the proof of Theorem~\ref{UNIQGIGSS}, one applies the same sort of reasoning to show that $\one -\bar Q_\gamma > 0$. 
\end{rem}

While the qualitative information provided by Lemma~\ref{GSPEC} is what is needed to prove Theorem~\ref{UNIQGIGSS}, it is naturally desirable to have quantitative information about the 
spectral gap $a_{G_\gamma}$.  For small values of $\gamma$, $G_\gamma$ is a small perturbation of $-iH$, while for large values of $\gamma$, $\frac{1}{\gamma}G_\gamma$ is a 
small perturbation of $-P$. An analysis using perturbation theory (for non-self-adjoint operators) is carried out in Appendix~\ref{PERT}. There it is shown that for all sufficiently large and small $\gamma$, $G_\lambda$ has non degenerate 
spectrum, and all of the eigenvalues are computed to find the leading order real corrections. In particular, Theorem~\ref{SMALLGAMTHM} says that for small values of $\gamma$
$$
a_{G_\gamma} = \gamma \frac{2}{N+1}\left(\sin^2\left(\frac{\pi }{N+1}\right) + \sin^2\left(\frac{2\pi }{N+1}\right)\right) + \mathcal{O}(\gamma^2)\ ,
$$
while Theorem~\ref{BIGGAMTHM} says that for large values of $\gamma$, 
$$
a_{G_\gamma} = \frac{1}{\gamma} \frac{2}{N+1} \sin^2\left(\frac{\pi }{N+1}\right) +  \mathcal{O}(\gamma^{-2})\ .
$$
This is exactly $\frac{1}{\gamma}$ times $a_{\cD_P^\sharp}$, the spectral gap of the Zeno limit dissipator given in Theorem~\ref{ZLSGINT}.

The rest of this section concerns lower bounds on $\|e^{tG_\gamma}\|$.  

\begin{thm}\label{LONGTIME} For all $t \leq \frac{N-1}{2e(2+\gamma)}$,
\begin{equation}\label{LONGTIME1} 
\|e^{t G_\gamma}\| \geq 1 - \sqrt{\frac{32}{\pi(N-1)}}2^{-N}\ .
\end{equation}
\end{thm}

\begin{proof}
Let ${\boldsymbol \varphi}_j$ be the $j^{{\rm th}}$ standard basis vector in $\C^N$; i.e.,  
the unit vector in $\C^N$ whose $j^{{\rm th}}$ entry is $1$. Since 
$\langle {\boldsymbol \varphi}_j, H {\boldsymbol \varphi}_k\rangle = H_{j,k}$, it follows from the definition of $H$ that 
$\langle {\boldsymbol \varphi}_j, H {\boldsymbol \varphi}_k\rangle = 0$ for $j < k-1$. In other words, $H {\boldsymbol \varphi}_k$ lies in the span of $\{{\boldsymbol \varphi}_{k-1},\dots, {\boldsymbol \varphi}_N\}$. A simple induction then shows that 
\begin{equation}\label{INDEXBOUND}
P H^m {\boldsymbol \varphi}_N =0 \quad{\rm for \ all}\quad m < N-2  \ .
\end{equation}
Then since $\langle {\boldsymbol \varphi}_{k+1}, H {\boldsymbol \varphi}_k\rangle| =1$ for all $k$, 
\begin{equation}\label{INDEXBOUND2}
\|P H^{N-2} {\boldsymbol \varphi}_N\| =1   \ .
\end{equation}

Now note that $G_\gamma {\boldsymbol \varphi}_N = (-\gamma P + i H){\boldsymbol \varphi}_N  = iH{\boldsymbol \varphi}_N$, and then for 
Then since for all $m\geq 2$, 
$$G_\gamma^m {\boldsymbol \varphi}_N =  G_\gamma^{m-1} iH {\boldsymbol \varphi}_N  =  G_\gamma^{m-2}(-\gamma P + i H) iH {\boldsymbol \varphi}_N  = 
G_\gamma^{m-2}(iH)^2{\boldsymbol \varphi}_N\ . $$
A simple induction yields
$G_\gamma^m {\boldsymbol \varphi}_N  = (iH)^m {\boldsymbol \varphi}_N$
for all $m \leq N-2$.  Therefore,
$$
\left\Vert (e^{tG_\gamma} - e^{itH}){\boldsymbol \varphi}_N \right\Vert  \leq  \sum_{k = N-1}^\infty \frac{t^k}{k!}(\|G_\gamma\|^k + \|H^k\|^k)\ .
$$
by Lemma~\ref{HAMSYMDIAG}, $\|H\|\leq 2$ for all $N$, and hence $\|G_\gamma\| \leq 2+\gamma$ for all $N$.  Therefore,
$$
\left\Vert e^{tG_\gamma} - e^{itH} \right\Vert  \leq 2 \sum_{k = N-1}^\infty \frac{((2+\gamma)t)^k}{k!}
$$
By Robbins' bound \cite{R55} on Stirling's approximation, $k! \geq \sqrt{2\pi k}\left(\frac{k}{e}\right)^k e^{\frac{1}{12k+1}}$, and thus
$$
\left\Vert e^{tG_\gamma} - e^{itH} \right\Vert  \leq \sqrt{\frac{2}{\pi (N-1)} } \sum_{k = N-1}^\infty \left( \frac{(2+\gamma)et}{ N-1}\right)^k
$$ 
For $t \leq \frac{N-1}{2e(2+\gamma)}$, this yields
${\displaystyle \left\Vert e^{tG_\gamma} - e^{itH} \right\Vert  \leq \sqrt{\frac{2}{\pi (N-1)} } 2^{2-N}}$. Finally, by the  triangle inequality, $\|e^{t G_\gamma}\| \geq \|e^{itH}\| - 
\left\Vert e^{tG_\gamma} - e^{itH} \right\Vert$, and since $e^{it H}$ is unitary, $\|e^{itH}\|= 1$. 
\end{proof}

It has been noted in the introduction that the long plateau before $\|e^{tG_\gamma}\|$ drops appreciably below $1$ is a reflection of the high hypocorecivity index of $G_\gamma$. By the 
definition in \cite{AAC2}, this is the minimal value of $m$ such that 
${\displaystyle 
\sum_{k=0}^m H^k (\gamma P) H^k}$. Evidently this is independent of $\gamma>0$. 
is positive definite. It follows from \eqref{INDEXBOUND} that the index is at least $N-2$, and then by \eqref{INDEXBOUND2}, this bound is sharp. 
We are now ready to prove Theorem~\ref{GSPECINT}. 

\begin{proof}[Proof of Theorem~\ref{GSPECINT}]  The first part is proved by Lemma~\ref{GSPEC}, and now that we know that the index of hypocoercivity of $G_\gamma$ is $N-2$, the second part follows directly from Theorem 2.7 of \cite{AAC2}. 
\end{proof}

\section{Structure of the NESS}

We have seen in Theorem~\ref{UNIQGIGSS} that there is a unique GIG density matrix $\bar\rho_\gamma$ that satisfies the steady state equation $\cL_\gamma \rho =0$, and we have even derived an integral formula \eqref{UNIQGIGSS1} for $\bar\rho_\gamma$. In this section, additional information is obtained by solving the equation
\begin{equation}\label{NESSEQ}
i[H, Q]  = \gamma D(Q)\quad{\rm where}\quad  D(Q) = 2S - PQ-QP
\end{equation}
with  $S$ and $P$ given by \eqref{TDEFN}.
By Lemma~\ref{KEYEQLEM}, this equation 
must be satisfied by the symbol $Q$ of any GIG steady state.

We will study the equation \eqref{NESSEQ} in the space of positive semi-definite $N\times N$ matrices $Q$.  We shall see that even in this larger space, there is exactly one solution of 
\eqref{NESSEQ}. This leads to the proof of Theorem~\ref{STRTHM}, and in fact a complete explicit description if the symbol $\bar Q_\gamma$ of the unique GIG steady state $\rho_\gamma$.

For a positive semi-definite $N\times N$ matrix $Q$, 
define $m_j$ to be the $j^{{\rm th}}$ diagonal  entry of $Q$, and for $k> j$, define $z_{j,k}$ to be the $(j,k)^{{\rm th}}$ entry of  $Q$, with
\begin{equation}\label{parthole12c}
z_{j,k} = x_{j,k} + i y_{j,k}
\end{equation}
being the decomposition of $z_{j,k}$ into its real and imaginary parts. Therefore,
\begin{equation}\label{parthole12cc}
Q = \left[\begin{array}{ccccc} 
m_1 & z_{1,2} & z_{1,3} & z_{1.4} & \dots\\
* & m_2  & z_{2,3} & z_{2,4} &\dots\\
* & * & m_3 & z_{3,4} & \dots\\
* & * & * & m_4 & \dots\\
\vdots & \vdots &  \vdots &  \vdots & \ddots
\end{array}\right]\ .
\end{equation} 
where as before, when
 displaying self-adjoint matrices, we only explicitly display the entries on or above the diagonal. It is useful to define $z_{j,k} =0$ unless both $j,k\in \{1,\dots,N\}$, and we do so. In particular, for all $j,k= 1,\dots,N$,
\begin{equation}\label{zeros}
z_{j,N+1} = z_{j,0} = z_{N+1,k} = z_{0,k} = 0\ .
\end{equation}

By \eqref{NESSEQ} and  \eqref{TDEFN},
the upper left $2\times 2$ block of $D(Q)$ is given by
\begin{equation}\label{UL22DQ}
\left[\begin{array}{cc} \frac12 -2m_1  & \frac12-2z_{1,2}\\ \frac 12-2\overline{z_{1,2}} &\frac12-2m_2 \end{array}\right]\ ,
\end{equation}
while the lower-right $(N-2)\times (N-2)$ block is zero. If we replace $\cD$ by $\cD_{\lambda,\mu_1,\mu_2}$ for some $(\lambda,\mu_1,\mu_2)$ other than $(\frac12, 1,0)$, then the upper-left $2\times 2$ block will change, but the lower-right $(N-2)\times (N-2)$ block will still be zero.

\begin{lem}\label{ComLem} Let $H$ be given by 
$H_{j,k} := \sum_{j=1}^{N-1} (h_{j-1}\delta_{j-1,k} + h_k\delta_{j+1,k})$ as in \eqref{SYMH}. 
The commutator $[H,Q]$ has the following form
\begin{equation}\label{ComLem1A} 
[H,Q]_{i,j} = h_{i+1}z_{i+1,j} + h_{i-1}z_{i-1,j} -h_{j+1}z_{i,j+1} - h_{j-1}z_{i,j-1} \ .
\end{equation}
\end{lem}

\begin{proof}
By the definition of $H$, \eqref{SYMH}, for $ 1 < i <N$, there are exactly two non-zero entries in the $i^{{\rm th}}$ row of $H$, $h_{i-1}$ in place $i-1$ and $h_{i+1}$ in place  $i+1$. Therefore,
\begin{equation}\label{HQCOMP}
\sum_{k=1}^N H_{i,k}Q_{k,j} = h_{i-1} z_{i-1,j} + h_{i+1} z_{i+1,j}\ .
\end{equation}
If $i=1$ or $i=N$, there is only one non-zero entry in the $i^{{\rm th}}$ row of $H$, again $-1$, but with an arbitrary definition of $h_0$ and $h_N$,  \eqref{HQCOMP} is still valid because  by  \eqref{zeros} , $z_{0,1} = z_{N,N+1} = 0$. 
In the same way, one has that for all $1 \leq j \leq N$, 
\begin{equation}\label{QHCOMP}
\sum_{k=1}^N Q_{i,k}H_{k,j} = h_{j-1}z_{i,j-1} + h_{j+1} z_{i,j+1}\ .
\end{equation}
Combining \eqref{HQCOMP} and \eqref{QHCOMP} yields \eqref{ComLem1}. 
\end{proof}

This result simplifies significantly if we further suppose that the $h_j$ are all equal. In particular, for $h_j =-1$ for all  $j=1,\dots,N-1$, \eqref{ComLem1A} simplifies to
\begin{equation}\label{ComLem1} 
[H,Q]_{i,j} = z_{i,j+1} +  z_{i,j-1} - z_{i+1,j} - z_{i-1,j}\ .
\end{equation}

Then there are two ways to write \eqref{ComLem1} in terms of double differences that will be useful in what follows.  For $1 \leq i,j\leq N$, define 
\begin{equation}\label{NSEW}
N_{i,j} := z_{i-1,j}\ ,\quad S_{i,j} := z_{i+1,j} \ ,\quad E_{i,j} := z_{i,j+1}\ ,\quad W_{i,j} := z_{i,j-1}\ .
\end{equation}
These are the entries north, south, east and west of the entry in place $i,j$.  (Since $i$ and $j$ are row and column  indices, and not Cartesian coordinates, going north means reducing $i$, and going east means increasing $j$.) Then we can write \eqref{ComLem1} as
\begin{equation}\label{ComLem2} 
[H,Q]_{i,j} = (E_{i,j} - N_{i,j}) - (S_{i,j}-   W_{i,j})\ 
\end{equation}
or else as
\begin{equation}\label{ComLem3} 
[H,Q]_{i,j} = (W_{i,j} - N_{i,j}) - (S_{i,j}-   E_{i,j}) \ .
\end{equation}
since $D(Q)_{i,j} =0$ for $i,j >2$, for all $i,j >2$,  for any solution $Q$ of \eqref{NESSEQ},
\begin{equation}\label{ComLem3B} 
 (N_{i,j} - E_{i,j}) = (W_{i,j}-   S_{i,j}) \quad{\rm and}\quad   (N_{i,j} - W_{i,j}) = (E_{i,j}-   S_{i,j})\ .
\end{equation}
These identities  force equality of  differences between successive entries along the super-diagonal  of $Q$, and are very useful for solving \eqref{NESSEQ} as we shall see in the next lemmas.

\begin{lem}\label{REALLEM} Let $H = -\sum_{j=1}^{N-1}(\delta_{j+1,j} + \delta_{j,j+1})$. Let $Q\geq 0$ solve $i[H,Q] = D(Q)$. Every entry of $Q$ below the first row and to the right of the first column is real; i.e.,
\begin{equation}\label{REALLEM1}
 y_{j,k} = 0 \quad{\rm for\ all} \ j,k \geq 2\ .
\end{equation}
Moreover, for all $k \geq j \geq 2$, 
\begin{equation}\label{RECLEM2}
x_{j-1,k} - x_{j,k+1}  = x_{j,k-1}  - x_{j+1,k}  \ .
\end{equation}
\end{lem}

\begin{proof} Because $Q$ is self-adjoint, the diagonal is real, and it suffices to show that every entry below the first row  on every super-diagonal is real. We start with the first super-diagonal.

Using  Lemma~\ref{ComLem}, and the fact that  $z_{j+1,j} = \overline{z_{j,j+1}}$ and $z_{j-1,j} = \overline{z_{j,j-1}}$ because $Q$ is self-adjoint, 
\begin{equation}\label{parthole21R}
[H,Q]_{j,j} =  (z_{j,j+1} - z_{j+1,j}) - (z_{j-1,j} - z_{j,j-1})  = -2i (y_{j,j+1} - y_{j-1,j})\ .
\end{equation}
Note that we have written $[H,Q]_{j,j}$ as a double difference as in \eqref{ComLem3}, and that the right side of \eqref{parthole21R} is the difference of  the imaginary parts of two successive terms along the first super-diagonal of $Q$. 
 
Since $D(Q)_{j,j} =0$ for all $j\geq 3$, for $N\geq 3$, $j=N$, we have from \eqref{parthole21R} and
$i [H,M_{\bar\rho}]_{N,N} = \gamma D(Q)_{N,N}$ that $y_{N+1,N} - y_{N,N-1} =0$, and then by \eqref{zeros} that $y_{N,N-1} =0$. Then since   $[H,Q]_{j,j}= 0$ for $j\geq 3$, a simple induction using \eqref{parthole21R} proves  
\begin{equation}\label{parthole22R}
y_{j-1,j} =0 \quad{\rm for}\quad j = 3,\dots, N\ .
\end{equation}
This shows that every entry below the first row  on the first super-diagonal is real.   We deal with the remaining super-diagonals by induction. There are $N-1$ super-diagonals, 
but the last of these has only a single entry in the first row. Thus we are concerned with the super-diagonals numbered $1, \dots, N-2$.  What we have just proved covers the 
only relevant super-diagonal for $N=3$, and going forward we assume $N\geq 4$.

We suppose that  every entry below the first row  on each super-diagonal up through the $n^{{\rm th}}$  is real.  That is, $y_{j,k} =0$ for all $j\geq 2$ and $k-j\leq n$. 
Consider $1 \leq n < N-2$. The right end of the $n^{{\rm th}}$ super-diagonal  in place  $N-n,N$.  The equation
$i [H,Q]_{N-n,N} = \gamma D(Q)_{N-n,N}$ reduces to $[H,Q]_{N-n,N} =0$ since $N-n,N\geq 3$. Writing $[H,Q]_{N-n,N}$ as a double difference in the form \eqref{ComLem2}, using $z_{N-n,N+1} =0$,
$$
z_{N-n-1,N} =  z_{N-n,N-1} - z_{N-n+1,N} = x_{N-n,N-1} - x_{N-n+1,N} \ ,
$$
because $z_{N-n+1,N-1}$ and $z_{N-n+2,N}$ both lie on the $(n-1)^{{\rm th}}$ super-diagonal (or the diagonal if $n=1$), and below the first row. Therefore, $y_{N-n-1,N} =0$.  That is, the final entry on the 
$(n+1)^{{\rm th}}$ super-diagonal is real. 

To complete the analysis, consider  $i [H,Q]_{j-n,j} = \gamma D(Q)_{j-n,j}$ for $n+3 \leq j \leq N-1$. Since $j-n,j \geq 3$, $D(Q)_{j-n,j}= 0$. Therefore $[H,Q]_{j-n,j} = 0$,
and writing this as a double difference in the form \eqref{ComLem2}, 
$$
z_{j-n-1,j} - z_{j-n,j+1} = z_{j-n,j-1} - z_{j-n+1,j} = x_{j-n,j-1} - x_{j-n+1,j} 
$$
because $z_{j-n,j-1}$ and $z_{j-n+1,j}$ both lie on the $(n-1)^{{\rm th}}$ super-diagonal (or the diagonal if $n=1$), and below the first row. This proves that 
$$
y_{j-n-1,j} - y_{j-n,j+1} =0 \quad{\rm for}\quad  n+3 \leq j \leq N-1\ .
$$
Taking $j=N-1$ yields $y_{N- n -2,N-1} = y_{N-n-1,N} =0$ by what we proved above. Now a simple induction shows that  $y_{j-n-1,j} =0$ for all $n+3 \leq j \leq N$, so that every entry below the first row in the $(n+1)^{{\rm th}}$ super-diagonal is real.  This completes the inductive step in the proof of the first part.

Next, since $D(Q)_{2,k} = -z_{2,k}$ for $k \geq 3$, which is real by what was just proved, and since $D(Q)_{2,2}$ real because $Q$ is self-adjoint, $\Im(D(Q)_{2,k}) = 0$ for all $k\geq 2$, Therefore, taking the imaginary part of
$i[H,Q]_{2,k} = D(Q)_{2,k}$ yields $\Re([H,Q]_{2,k}) = 0$ for all $k \geq 2$. By Lemma~\ref{ComLem}, $\Re([H,Q]_{2,k})  =  x_{1,k}  - x_{2,k+1}  = x_{2,k-1} - x_{3,k}$. Therefore,
$$
x_{1,k}  - x_{2,k+1}  = x_{2,k-1} - x_{3,k} = 0\ ,
$$
and this is simply \eqref{RECLEM2} for $j=2$.  For $k \geq j\geq 3$, and therefore $D(Q)_{j,k} =0$, and then $[H,Q]_{j,k} = 0$. Applying Lemma~\ref{ComLem} and taking the real part
yields the remaining cases of  \eqref{RECLEM2}.
\end{proof}

\begin{rem}\label{STATEIND} The proof of Lemma~\ref{REALLEM} did not refer at any point to the entires of $D(Q)$ in its upper-left $2\times 2$ block. Hence the 
results of this lemma apply also if we substitute $\cD$ by any other fermionic Mehler dissipator acting on the first two fermionic degrees of freedom. 
\end{rem}

\begin{rem}\label{ROWRED} Note that for $k\geq j \geq 2$, \eqref{RECLEM2} can be written as
\begin{equation}\label{ROWRED1} 
x_{j+1,k}  = x_{j,k+1} + x_{j,k-1} - x_{j-1,k} \ .
\end{equation}
This expresses every entry in the $(j+1)^{{\rm th}}$ row  on or to the right of the diagonal in terms of entries of the two rows above it. Hence once one has 
determined the first two rows  of any solution of $i[H,Q] = D(Q)$, one has fully determined the entire solution. 
\end{rem}

\begin{lem}\label{RECLEM}  Let $Q \geq 0$ solve $i[H,Q] = D(Q)$. Then:
 for all $n\geq 2$, 
 \begin{equation}\label{RECLEM4}
y_{1,n+1}  = -\gamma x_{2,n+1}\ .
\end{equation}
\begin{equation}\label{RECLEM5}
x_{1,n} + x_{1,n+2}  = -  \tfrac{1+\gamma^2}{\gamma} y_{1,n+1}\ .
\end{equation}
\begin{equation}\label{RECLEM6}
y_{1,n} + y_{1,n+2} = \gamma x_{1,n+1}\ .
\end{equation}

Furthermore:
\begin{equation}\label{parthole61}
m_1 = m_2   \quad{\rm and}\quad  y_{1,2} = \tfrac{\gamma}{2} (1 - 2m_1)\ .
\end{equation}
\begin{equation}\label{parthole63Y1}
2\gamma y_{1,2}  =  - x_{1,3} 
\end{equation}
\begin{equation}\label{parthole63Y2}
2\gamma x_{1,2}  -y_{1,3} = \gamma\ .
\end{equation}
\end{lem}

\begin{proof}  By Lemma~\ref{ComLem} together with  $y_{2,n+2} = y_{2,n+1} =0$, 
$i[H,Q ]_{2,n+1} = \gamma D(Q)_{2,n+1} = -\gamma z_{2,n+1}$  can be written as
$i(x_{2,n+2} + x_{2,n} - x_{3,n+1} - x_{1,n+1} - iy_{1,n+1} ) = - \gamma x_{2,n+1}$.
Equating real and imaginary parts yields
\begin{equation}\label{RECLEMPR37}
x_{2,n+2} + x_{2,n} - x_{3,n+1} - x_{1,n+1}  = 0 \quad{\rm and}\quad  y_{1,n+1}  = - \gamma x_{2,n+1 }\ .
\end{equation}
The first equation in \eqref{RECLEMPR37} is  a special case of \eqref{RECLEM2}, but the 
second equation is \eqref{RECLEM4}. 

In the same way for $n\geq 2$,  $i([H,Q_{\bar\rho}])_{1,n+1} = \gamma D(Q)_{1,n+1} - \gamma z_{1,n+1}$ can be written as
$$
i(x_{1,n+2} + x_{1,n} - x_{2,n+1}  + iy_{1,n+2} + iy_{1,n} ) = - \gamma (x_{1,n+1} + i y_{1,n+1} )\ .
$$
Equating real and imaginary parts yields
\begin{equation}\label{RECLEMPR38}
x_{1,n+2} + x_{1,n} - x_{2,n+1}    = - \gamma y_{1,n+1}  \quad{\rm and}\quad  y_{1,n+2} + y_{1,n} =  \gamma x_{1,n+1}\ .
\end{equation}
 The second  equation  is  \eqref{RECLEM6}.  By \eqref{RECLEM4},
   $x_{2,n+1} = -\tfrac{1}{\gamma}y_{1,n+1} $, and using this in the first equation in \eqref{RECLEMPR38} yields  \eqref{RECLEM5}.
   
   We next examine $i[H,Q]_{j,k} = D(Q)_{j,k}$ for $(j,k) = (1,1)$, $(2,2)$ and $(1,2)$. These cases are different because of the form of the upper-left $2\times 2$ block of $D(Q)$. 
   Next, by \eqref{UL22DQ}, $D(Q)_{1,1} = 1 - 2m_1$, while by Lemma~\ref{ComLem}, $[H,Q]_{1,1} = z_{2,1} - z_{1,2} = -2iy_{1,2}$. Then by \eqref{UL22DQ},  the second equation in \eqref{parthole61} is satisfied.

Likewise, by \eqref{UL22DQ}, $D(Q)_{2,2} = 1 - 2m_2$, while by Lemma~\ref{ComLem}, $[H,Q]_{2,2} = (z_{2,1} - z_{1,2})- (z_{3,2} - z_{2,3} = -2i(y_{1,2} - y_{2,3})$.  By what we proved in the first part, $y_{2,3} =0$, and hence $2y_{1,2} = 1 - 2\gamma m_2$. 
Combining this with the second equation in \eqref{parthole61} yields $m_1 = m_2$.

Finally, by \eqref{UL22DQ}, $D(Q)_{1,2} = 1-2z_{1,2}$.  By  Lemma~\ref{ComLem}, $[H,Q_{\bar\rho}] = m_1 - m_2 +z_{1,3}$. 
Therefore, $i[H,Q]_{1,2} = \gamma D(Q)_{1,2}$ becomes
$i(m_1-m_2 + x_{1,3} + iy_{1,3}) = \gamma (1 -2x_{1,2} - i2y_{1,2})$.
Equating real and imaginary parts, 
\begin{equation}\label{parthole63}
 2\gamma y_{1,2}  = m_{2} - m_{1}  - x_{1,3}   \quad{\rm and}\quad  -y_{1,3} =  \gamma (1 - 2 x_{1,2})\ .
\end{equation}
By \eqref{parthole61}, $m_1 = m_2$, and then the first equation reduces to 
\eqref{parthole63Y1},   while the second equation in \eqref{parthole63}  is equivalent to \eqref{parthole63Y2}.
\end{proof}

The identities provided by Lemma~\ref{RECLEM} suffice to determine the first two rows of any solution of $i[H,Q] = D(Q)$, and then as explained in Remark~\ref{ROWRED}, this determines all of $Q$.  We now carry this out for $N=3$,  which will motivate  our approach to the solution for general $N$. 

Taking $n=2$ in \eqref{RECLEM5} and \eqref{RECLEM6}, and using the fact that
for $N=3$,  $y_{1,4} = x_{1,4} =0$, we obtain 
\begin{equation}\label{N3SOLN1}
x_{1,2}  = - \tfrac{1+\gamma^2}{\gamma}  y_{1,3} \quad{\rm and}\quad  y_{1,2}  =  \gamma x_{1,3}\ .
\end{equation}
Combining the second equation with \eqref{parthole63Y1} which says
$2\gamma y_{1,2} = - x_{1,3}$, yields
$y_{1,2} = x_{1,3} =0$.
Because $y_{1,2} =0$,  \eqref{parthole61} reduces to $m_1=  m_2=  \frac12$.  By \eqref{RECLEM4} for $n=2$, 
 $y_{1,3} = -\gamma  x_{2,3}$, and since $y_{2,3} =0$ by Lemma~\ref{REALLEM}, $z_{2,3} = -\frac{1}{\gamma} y_{1.3}$.  At this point, all we need to do to determine every entry in the first two rows is to determine $y_{1,3}$ and $x_{1,2}$. 
 Combining  the second equation in \eqref{parthole63}  with the first equation in \eqref{N3SOLN1} yields the system
\begin{eqnarray*}
2\gamma x_{1,2} - y_{1,3}  &=& \gamma \\
\gamma x_{1,2} + (1+\gamma^2)y_{1,3} &=& 0\ .
\end{eqnarray*}
which has the unique solution
\begin{equation}\label{NE3SOLN}
x_{1,2} = \frac{\gamma^2 + 1}{2\gamma^2 + 3} \quad{\rm and} \quad y_{1,3} = -\frac{\gamma}{2\gamma^2 + 3}\ .
\end{equation}
This completes the determination of the first two rows. We proceed as in Remark~\ref{ROWRED}, using \eqref{ROWRED} which for $j=2$ and $k=3$ becomes 
$m_3  =x_{2,4} + m_2 - x_{1,3}$.
Since  $x_{2,4} = x_{1,3}= 0$, $m_3 = m_2 = \frac12$.  Altogether, we obtain a unique solution which is therefore $\bar Q_\gamma$, and it is
$$
\bar Q_\gamma = \left[\begin{array}{ccc} \frac12   & x_{1,2} & i y_{1,3} \\
* &  \frac12  & -\frac{1}{\gamma}y_{1,3}\\ 
* & * & \frac12
\end{array}\right] \ .
$$
where $x_{1,2}$ and $y_{1,3}$ are given by \eqref{NE3SOLN}. Note that 
$$
\lim_{\gamma\to\infty} \bar Q_\gamma =  \left[\begin{array}{ccc} \frac12   & \frac12 & 0 \\
* &  \frac12  & 0\\ 
* & * & \frac12
\end{array}\right] \quad{\rm and}\quad \lim_{\gamma\to0} \bar Q_\gamma =  \left[\begin{array}{ccc} \frac12   & \frac13 & 0 \\
* &  \frac12  & \frac13\\ 
* & * & \frac12
\end{array}\right]  = \tfrac12\one  - \tfrac13 H\ .
$$

We now  show how the identities collected in Lemma~\ref{RECLEM} determine the first and second rows of any solution of $i[H,Q] = \gamma D(Q)$.  The starting point is the pair of identities 
\eqref{RECLEM5} and \eqref{RECLEM6}.  These each  involve three terms in the first  row, but  since $x_{1,N+1} = y_{N+1} 0$, for $n= N-1$, these reduce to
$$
\gamma x_{1,N-1} = -(1+\gamma^2) y_{1,N} \quad{\rm and}\quad y_{1,N-1} = \gamma x_{1,N} .
$$
The next lemma builds on this to  determine the first row of any solution, and this turns out to be the key to everything.   The results for $N$ odd and $N$ even are slightly different, but the method of derivation is exactly the same.  We report only the results for  $N$ odd.

\begin{lem}\label{FRRECREL}  Let $N\geq 3$ be odd. Define   $a_0 = 1+\gamma^2$. For
$0 \leq k \leq \frac{N-3}{2}$, define
\begin{equation}\label{INDS2}
a_{k+1}  :=    \left(\tfrac{1}{a_k}+  1\right)^{-1}+ 1+\gamma^2   \ .
\end{equation}

Then for integers $0 \leq k \leq \tfrac{N-3}{2}$, 
\begin{equation}\label{INDS1}
x_{1,N-2k-1} = -\frac{a_k}{\gamma} y_{1,N-2k} 
\end{equation}

Likewise, define $b_0 := \frac{\gamma}{1+\gamma^2}$. For $0 \leq k \leq \frac{N-3}{2}$, define
\begin{equation}\label{INDS2B}
b_{k+1}  :=    \left(\tfrac{1}{b_k}+  \tfrac{\gamma}{1+\gamma^2}  \right)^{-1}+ \gamma  \ .
\end{equation}
Then for all integers $0 \leq k \leq \tfrac{N-3}{2}$, 
\begin{equation}\label{INDS1B}
y_{1,N-2k-1} = -b_k x_{1,N-2k} \ .
\end{equation}
\end{lem}

\begin{proof} 
To prove \eqref{INDS1}, note that since  $x_{1,N+1}=0$,  \eqref{RECLEM5} for $n= N-1 \geq 2$ gives $x_{1,N-1}=  -\frac{1+\gamma^2}{\gamma}y_{1,N}$ which is 
\eqref{INDS1}  for $k=0$ and $a_0 := 1+\gamma^2$ .  For $N=3$, the only allowed value of $k$ is $0$, and the work is done.

For $N>3$,  proceed by induction on $k$.
 Suppose that for some $k <  \tfrac{N-3}{2}$, \eqref{INDS1} is satisfied
for all integers $0 \leq k'\leq k$. For such $k$,  $N-2k -2 \geq 2$, so we may apply \eqref{RECLEM6} with $n=N -2k -2$, with the result that
$y_{1,N-2k-2} = - y_{1,N-2k}  + \gamma x_{1,N-2k-1}$.
By the inductive hypothesis, this is the same as
\begin{equation}\label{REUSE}
y_{1,N-2k-2} =   \gamma\left(\tfrac{1}{a_k}+ 1 \right) x_{1,N-2k-1}\ .
\end{equation}
Next, 
since $k < \frac{N-3}{2}$, $n=N -2k -2 \geq 2$, and we may again apply  \eqref{RECLEM5} with this value of $n$ to conclude that 
$x_{1,N+2k-3} + x_{1,N+2k-1} = - \frac{1+\gamma^2}{\gamma}y_{1,N-2k-2}$ and therefore,
\begin{equation}\label{REUSE2}
x_{1,N+2k-3} =  -x_{1,N+2k-1}  -\frac{1+\gamma^2}{\gamma} y_{1,N-2k-2} = -\left(\frac{1}{\gamma} \left(\tfrac{1}{a_k}+  1 \right)^{-1}+ \tfrac{1+\gamma^2}{\gamma}  \right) y_{1,N-2k-2}
\end{equation}
This completes the proof of the inductive step for proving \eqref{INDS1} and  \eqref{INDS2}.

To prove \eqref{INDS1B}, note that since  $y_{1,N+1}=0$,  \eqref{RECLEM6} for $n= N-1 \geq 2$ gives $y_{1,N-1}=  \gamma x_{1,N}$ which is 
\eqref{INDS1B}  for $k=0$ and $b_0 := \frac{\gamma}{1+\gamma^2}$.  For $N=3$, the only allowed value of $k$ is $0$, and the work is done.
For $N>3$,  proceed by induction on $k$.
 Suppose that  for some $k < \frac{N-3}{2}$,  \eqref{INDS1B} and \eqref{INDS2B} are satisfied
for all integers $0 \leq k' < k$. Then 
by \eqref{RECLEM5} with $n=N -2k -2$,
$$
x_{1,N-2k-2} + x_{1,N-2k}  =- \tfrac{1+\gamma^2}{\gamma}y_{1,N-2k-1}\ .
$$
By the inductive hypothesis, this is the same as
\begin{equation}\label{REUSEB}
x_{1,N-2k-2} =  -\left(\tfrac{1}{b_k}+   \tfrac{1+\gamma^2}{\gamma} \right) y_{1,N-2k-1}\ .
\end{equation}
Next, by \eqref{RECLEM6} with $n=N -2k -3$, $y_{1,N+2k-3} + y_{1,N+2k-1} = \gamma x_{1,N-2k-2}$ and therefore,
$$
y_{1,N+2k-3} =  -y_{1,N+2k-1} + \gamma x_{1,N-2k-2} = \left( \left(\tfrac{1}{b_k}+ \tfrac{1+\gamma^2}{\gamma}  \right)^{-1}+ \gamma  \right) x_{1,N-2k-2}
$$
This completes the proof of the inductive step for proving \eqref{INDS1B}. 
\end{proof}
%

Our first application of Lemma~\ref{FRRECREL} is the following:

\begin{lem}\label{X13Y12Z} For all $N\geq 3$,  $N$ odd, 
$x_{1,3} = y_{1,2} = 0$.
Moreover, for $k_* := \frac{N-3}{2}$, and $\{a_0,\dots a_{k_*}\}$ defined as in Lemma~\ref{FRRECREL},
\begin{equation}\label{firstrow1}
x_{1,2} = \frac{ a_{k_*}}{1+2 a_{k_*}} \qquad{\rm and}\qquad y_{1,3} = -\frac{\gamma}{1+2 a_{k_*}} 
\end{equation}
For $n>1$, $y_{1,n}$ is non-zero only if and only if  $n$ is odd and $x_{1,n}$ is non-zero if and only if  $n$ is even. The sequences of non-zero  terms $\{y_{2k+1}\}$ and 
$\{x_{2k}\}$ are given by
\begin{equation}\label{FINFORM}
\left(\begin{array}{c}   x_{1,2k} \\ \gamma^{-1}y_{1,2k+1} \end{array}\right) = (-1)^{k-1}\frac{1}{1+2 a_{k_*}}\left[\begin{array}{cc}  1 & 1+\gamma^2\\ 1 & 2+ \gamma^2\end{array}\right]^{k-1}
\left(\begin{array}{c}   a_{k_*} \\ -1 \end{array}\right)\ .
\end{equation}

Finally, the second row of $Q$ is completely specified by 
\begin{equation}\label{SECROW1}
z_{2,n} = x_{2,n} = -\gamma^{-1}y_{1,n}\ ,
\end{equation} 
and hence $x_{2,n} =0$ unless $n$ is odd, and otherwise is nonzero with values specified by that of $y_{1,n}$ and \eqref{SECROW1}. 
\end{lem}

\begin{proof}
For $k =  k _* = \tfrac{N-3}{2}$, \eqref{INDS1} and \eqref{INDS1B} become
\begin{equation}\label{INITPAE}
x_{1,2} = -\frac{a_{k_*}}{\gamma}y_{1,3} \quad{\rm and}\quad y_{1,2} = b_{k_*}x_{1,3}\ .
\end{equation}

By \eqref{parthole63Y1}
$2\gamma y_{1,2} = - x_{1,3}$. Combining this with the second equation in \eqref{INITPAE} yields the system
\begin{equation*}
2\gamma y_{1,2} = - x_{1,3} \quad{\rm and}\quad 
y_{1,2} = b_{k_*}x_{1,3}\ .
\end{equation*}
Since $\gamma>0$ and $ b_{k_*} >0$, the only solution  is $y_{1,2} = x_{1,3} =0$. 

Next, combining the first equation in \eqref{INITPAE} with \eqref{parthole63Y2}, which say that 
$2\gamma x_{1,2}  -y_{1,3} = \gamma$,
yields the system
$$
\left[\begin{array}{cc} 2\gamma & -1\\ 1 & \phantom{-}\frac{a_{k_*}}{\gamma}\end{array}\right] 
\left(\begin{array}{c} x_{1,2}\\ y_{1,3}\end{array}\right) = \left(\begin{array}{c} \gamma \\ 0\end{array}\right) \ .
$$
Since $a_{k_*}>0$, this has a unique solution which is given by \eqref{firstrow1}.

Next, look at the even values of $n$ in \eqref{RECLEM6}, and the odd values of $n$ in  \eqref{RECLEM5}. For all $k\geq 1$, $2k\geq2$ and hence from \eqref{RECLEM6}
\begin{equation}\label{RECLEM6V}
y_{1,2k+2} = \gamma x_{1,2k+1} - y_{1,2k}
\end{equation}
Likewise, for $k\geq 1$, $2k+1\geq2$ and hence from \eqref{RECLEM5}
\begin{equation}\label{RECLEM7V}
x_{1,2k+3} = -\frac{1+\gamma^2}{\gamma} y_{1,2k+2} -  x_{1,2k+1}\ . 
\end{equation}

Suppose that for some $1 < k'< \frac{N-1}{2}$, $y_{2k} = 0$ and $x_{2k+1} =0$  for all $k \leq k'$,  noting that this has just been proved for $k=1$.
 Then by \eqref{RECLEM6V}, $y_{2k+2} =0$, and then by \eqref{RECLEM7V}, $x_{1,2k+3} =0$. By induction, for all  $1 \leq  k \leq \frac{N-1}{2}$, 
 $y_{2k} = 0$ and $x_{2k+1} =0$.
 
 Next, look at the odd values of $n$ in \eqref{RECLEM6}, and the even values of $n$ in  \eqref{RECLEM5}. For all $k\geq 1$, $2k+1\geq2$ and hence from \eqref{RECLEM6}
\begin{equation}\label{RECLEM8V}
y_{1,2k+3} = \gamma x_{1,2k+2} - y_{1,2k+1}
\end{equation}
Likewise, for $k\geq 1$, $2k\geq2$ and hence from \eqref{RECLEM5}
\begin{equation}\label{RECLEM9V}
x_{1,2k+2} = -\frac{1+\gamma^2}{\gamma} y_{1,2k+1} -  x_{1,2k}\ . 
\end{equation}
Substituting \eqref{RECLEM9V} into \eqref{RECLEM8V} yields
$y_{1,2k+3}  =-(2+\gamma^2)y_{1,2k+1}  -\gamma x_{1,2k}$. Altogether, 
$$
\left(\begin{array}{c}  \gamma x_{1,2k+2} \\ y_{1,2k+3} \end{array}\right) =  -\left[\begin{array}{cc}  1 & 1+\gamma^2\\ 1 & 2+ \gamma^2\end{array}\right]
\left(\begin{array}{c}  \gamma x_{1,2k} \\ y_{1,2k+1} \end{array}\right)\ .
$$
Now a simple induction  together with \eqref{firstrow1} proves \eqref{FINFORM}.

The first equality in \eqref{SECROW1} comes from Lemma~\ref{REALLEM} while the second comes from  \eqref{RECLEM4}.
\end{proof}

Since Lemma~\ref{X13Y12Z} uniquely specifies the first two rows of any solution positive semi-definite solution $Q$ of $i[H,Q] = D(Q)$, it follows from Remark~\ref{ROWRED} that there is exactly one such solution.  The next lemma gives an efficient approach to computing the remaining entries, once the first row is computed.

\begin{lem}\label{JONLSUP}
The $j^{{\rm th}}$ entry along the $\ell^{{\rm th}}$ super-diagonal, $j\geq 3$,  is given by 
\begin{equation}\label{JONLSUP1}
x_{j,j+\ell} = x_{1,\ell+2j-1} - \sum_{k=2}^{j-1} (\gamma^{-1}y_{1,\ell+ 2j} - x_{1,\ell+2j -1})\ .
\end{equation}
\end{lem} 

\begin{proof}
 For $j\geq 2$ and $\ell \geq 1$, define
\begin{equation}\label{SUPDIAGDIF1}
d_{j,\ell} := x_{j,j+\ell} - x_{j-1,j-1+\ell}\ .
\end{equation}
Note that $d_{j,\ell}$ is the difference between the $j^{{\rm th}}$ term along the $\ell^{{\rm th}}$ super-diagonal and it predecessor.  Then by \eqref{ComLem3},
$ x_{j,j+\ell} - x_{j-1,j-1+\ell} = x_{j-1,j_1+(\ell+2)} - x_{j-2, j-2+ (\ell+2)}$ for all $j\geq 2$ and $\ell\geq 1$, which we can write as
\begin{equation}\label{SUPDIAGDIF2}
 d_{j,\ell} = d_{j-1,\ell+2}\ .
\end{equation}
A simple iteration together with  \eqref{RECLEM4} yields
\begin{equation}\label{SUPDIAGDIF3}
 d_{j,\ell} = d_{2,\ell+2(j-1)} = x_{2,\ell+2j} - x_{1,\ell+2j-1} = -\frac{1}{\gamma} y_{1,\ell+2j}  - x_{1,\ell+2j-1}\ .
\end{equation}
By the telescoping sum formula, for all $j\geq 2$, 
${\displaystyle
x_{j,j+\ell} = x_{1,\ell+2j-1} +  \sum_{k=2}^{j-1} d_{k,\ell}}$, which proves \eqref{JONLSUP1}.
\end{proof}

The next lemma addresses the large $N$ limit. 

\begin{lem}\label{LARGENLOM} Let $g$ denote $1+\gamma^2$, and let $\{a_k\}_{k\geq0}$ be the sequence defined recursively by \eqref{INDS2} and $a_0 := g$. Then 
\begin{equation}\label{LARGENLOM1}
\lim_{k\to\infty} a_k =    \frac{g}{2}\left(1 + \sqrt{1 + \frac{4}{g}}\right)  \ .
\end{equation}
\end{lem}

\begin{proof} We can rewrite \eqref{INDS2}  as $a_{k+1} = f(a_k)$ where
\begin{equation*}
f(x) = \left(\frac{1}{x} + 1\right)^{-1} +g  = 1+g = \frac{1}{1+x} \quad{\rm with}\quad g := 1 + \gamma^2\ .
\end{equation*}
The  equation $f(x) =x$ is a quadratic equation whose unique non-negative solution is $\frac{g}{2}\left(1 + \sqrt{1 + \frac{4}{g}}\right)$. 
Since $0 < f'(x) < 1$ for all $x>0$, this fixed point is attractive, and this proves \eqref{LARGENLOM1}.
\end{proof}

Again using the notation $g = 1+\gamma^2$, we can write the matrix appearing in \eqref{FINFORM} as $\left[\begin{smallmatrix} 1 & g\\ 1 & 1+g\end{smallmatrix}\right]$. 
Since $\det\left(\left[\begin{smallmatrix} 1 & g\\ 1 & 1+g\end{smallmatrix}\right]\right) =1$, the two eigenvalues are inverses of on another. Simple calculation show that the eigenvalues are 
$$
\lambda_1 :=  1 + \frac{g}{2}\left( 1 - \sqrt{1+ \frac{4}{g}}\right)\quad{\rm and}\quad \lambda_2 := 1 + \frac{g}{2}\left( 1 + \sqrt{1+ \frac{4}{g}}\right)\ .
$$

with corresponding  eigenvectors 
$$
\left(\begin{array}{c} \frac{g}{2}\left(1 + \sqrt{1+\frac{4}{g}}\right)\\ -1\end{array}\right) \quad{\rm and} \quad  \left(\begin{array}{c} \frac{g}{2}\left(1 - \sqrt{1+\frac{4}{g}}\right)\\ -1\end{array}\right) \ .
$$
Then by Lemma~\ref{LARGENLOM},
$$
\lim_{N\to\infty} \left(\begin{array}{c}  a_{\frac{N-3}{2}} \\ -1\end{array}\right)  = \left(\begin{array}{c} \frac{g}{2}\left(1 + \sqrt{1+\frac{4}{g}}\right)\\ -1\end{array}\right)\ ,
$$
and this is the eigenvector with eigenvalue $0 < \lambda_1 < 1$.  Then from \eqref{FINFORM}
\begin{equation}\label{FINFORMF}
\lim_{N\to\infty}  \left(\begin{array}{c}   x_{1,2k} \\ \gamma^{-1}y_{1,2k+1} \end{array}\right) = \frac{(-1)^{k-1}}{1+g\left(1+\sqrt{1+\frac{4}{g}}\right)}\left(1 + \frac{g}{2}\left( 1 - \sqrt{1+ \frac{4}{g}}\right)\right)^{k-1}
\left(\begin{array}{c} \frac{g}{2}\left(1 + \sqrt{1+\frac{4}{g}}\right)\\ -1\end{array}\right)\ .
\end{equation}

Then taking the limit $\gamma\to 0$, 
$$
\lim_{\gamma\to 0}\lim_{N\to\infty}   \left(\begin{array}{c}   x_{1,2k} \\ \gamma^{-1}y_{1,2k+1} \end{array}\right)  = \frac{1}{2+\sqrt{5}}\left(\frac{\sqrt{5}-3}{2}\right)^{k-1} 
\left(\begin{array}{c} \frac{1+\sqrt{5}}{2} \\ -1\end{array}\right)
\ .
$$
In particular, $\lim_{\gamma\to 0}\lim_{N\to\infty} y_{1,2k+1}  = 0$.  From here we readily deduce a formula for limiting value of the difference $d_{j,\ell}$ as given  in 
\eqref{SUPDIAGDIF3}:
$$
\lim_{\gamma\to 0}\lim_{N\to\infty}  d_{j,\ell} = -\frac12\frac{\sqrt{5}-1}{\sqrt{5}+2} \left(\frac{\sqrt{5}-3}{2}\right)^{(\ell-1)/2 + j-1}\ .
$$

Then by Lemma~\ref{JONLSUP}, the $j^{{\rm th}}$ element along the $\ell^{{\rm th}}$ super-diagonal is given by, for $\ell$ odd,  
\begin{eqnarray*}
\lim_{\gamma\to 0}\lim_{N\to\infty}    x_{j,j+\ell} &=& \frac12 \frac{1+\sqrt{5}}{2+\sqrt{5}}\left(\frac{\sqrt{5}-3}{2}\right)^{(\ell-1)/2 + j-1}\\ &-&  \frac12\frac{\sqrt{5}-1}{\sqrt{5}+2} \left(\frac{\sqrt{5}-3}{2}\right)^{(\ell-1)/2}
\sum_{k=2}^{j-1} \left(\frac{\sqrt{5}-3}{2}\right)^{ k-1}\\
&=& \frac12 \frac{3+\sqrt{5}}{2+\sqrt{5}}\left(\frac{\sqrt{5}-3}{2}\right)^{(\ell-1)/2 + j-1} +  \frac{1}{5 + 2\sqrt{5}} \left(\frac{\sqrt{5}-3}{2}\right)^{(\ell+1)/2}\ .
\end{eqnarray*}

Finally, taking the limit along the $\ell^{{\rm th}}$ super-diagonal,
$$
\lim_{j\to\infty}\lim_{\gamma\to 0}\lim_{N\to\infty} = \frac{1}{5 + 2\sqrt{5}} \left(\frac{\sqrt{5}-3}{2}\right)^{(\ell+1)/2}\ .
$$
To take the limit $\gamma\to \infty$,  note that $\lambda_1 = \frac{1}{g} + \mathcal{O}(\frac{1}{g^2})$ for large $\gamma$, and hence for large $g$. 
Therefore, 
$$
\lim_{\gamma\to \infty}\lim_{N\to\infty}  x_{1,2} =\frac12 \quad{\rm while \ for \ all }\ k >1\ ,\quad  \lim_{\gamma\to \infty}\lim_{N\to\infty} x_{1,2k} = 0\ .
$$
and even more simply, for all $k\geq 1$, 
${\displaystyle \lim_{\gamma\to \infty}\lim_{N\to\infty}  y_{1,2k+1} = 0}$.

\section{Currents in the NESS}\label{CURRNESS}

The physical significance of the imaginary entries in the first row and column of $\bar Q_\gamma$ is that they correspond to non-equilibrium currents and correlations involving currents in the NESS $\bar\rho_\gamma$, as we explain in this section.

To any observable $K$; that is, any self-adjoint operator on $\cH$, the associated {\em current} is the self-adjoint operator $C_K$ given by
\begin{equation}\label{CKDEF}
C_K := -i[\widehat{H},K]
\end{equation}
A {\em generalized Gibbs state} for the Hamiltonian
$\widehat{H}$ corresponds to a density matrix  $\rho$ of the form 
$$
\rho = \frac{1}{Z} e^{-\beta \widehat{H} + \sum_{j=1}^m \alpha_j K_j}
$$
where for each $j$, $[\widehat{H}, K_j] =0$.  For our choice of $\widehat{H}$, $[\widehat{H},\widehat{N}] =0$, and  the generalized Gibbs state could, for example,  include a chemical potential term. 
 Such states are {\em equilibrium states} subject to certain constraints on the expected values of the conserved quantities corresponding to 
$K_1,\dots, K_m$. For present purposes, the fundamental property of generalized Gibbs states $\rho$ is that $[\widehat{H},\rho] =0$.

\begin{lem}\label{CURLEM} For any self-adjoint operator $K_1$ on $\cH$, let $C_{K_1}$ be given by \eqref{CKDEF}. Then for any generalized Gibbs state $\rho$, 
\begin{equation}\label{CURLEM1} 
\rho(C_{K_1}) =0\ .
\end{equation}
\end{lem}

\begin{proof} Let $\rho$ be a state whose density matrix $\rho$ commutes with $\widehat{H}$.  Then by cyclicity of the trace, 
$$
\rho(C_K) = -i \tau(\rho (\widehat{H} K - K\widehat{H})) =  -i \tau((\rho \widehat{H} -\widehat{H}\rho )K)  =0\ .
$$
\end{proof}

Even for a GIG state that does not commute with $\widehat{H}$, such as $\bar\rho_\gamma$, most currents will still vanish. Consider the 
{\em Particle number currents}  associated  to  $N_j := a_j^\dagger a_j$, $j=1,\dots,N$. For $1 < j < N$, 
\begin{equation}\label{CURRENTS21}
C_{N_j} = -i[\widehat{H},N_j] = i \left(a_j^\dagger (a_{j+1} + a_{j-1}) -   (a_{j+1}^\dagger  + a_{j-1}^\dagger)a_j \right)\ .
\end{equation}
The formula \eqref{CURRENTS21} is valid also $j=1$ and $j=N$ if we interpret $a_0$ and $a_{N+1}$ as $0$.
As in Theorem~\ref{STRTHM}, let  $z_{j,k} = x_{j,k}+i y_{j,k}$ denote $(\bar Q_\gamma)_{j,k}$.
Then
$$
\bar\rho_\gamma(C_{N_j}) = i(z_{j+1,j} +z_{j-1,j} - z_{j,j+1} -z_{j,j-1})  = -2y_{j,j+1} - 2y_{j,j-1}\ .
$$
By Theorem~\ref{STRTHM}, $y_{j,k} =0$ unless $j=1$ or $k=1$ and $|j-k| = 2\ell$, $\ell=1,2,3,\dots$. Therefore $\bar\rho_\gamma(C_{N_j}) =0$ for all $j$. 

The non-zero imaginary parts of entries in $\bar Q_\gamma$ do correspond to non-zero currents in the steady state $\bar\rho_\gamma$, and these arise as follows. 
Let $K_1$ and $K_2$ be two commuting observables. Then $K_1K_2$ is self-adjoint, and hence there is a current $C_{K_1K_2}$ associated to it, namely
$$
C_{K_1K_2} = -i\left([\widehat{H},K_1]K_2  + K_1[\widehat{H},K_2]\right) = C_{K_1}K_2 + K_1 C_{K_2}\ .
$$
If we further suppose that $[K_1,C_{K_2} ] =[K_2,C_{K_1} ] = 0$, then $C_{K_1K_2}  = K_1 C_{K_2} + K_2 C_{K_1}$, and then by Lemma~\ref{CURLEM}, when $\rho$ is any generalized Gibbs state, 
\begin{equation}\label{CURLEM1B} 
\rho(K_1 C_{K_2}) + \rho(K_2 C_{K_1} )= 0\ .
\end{equation}

Violations of this relation for $\bar\rho_\gamma$ are thus a witness to its non-equilibrium nature. Examples of such violations can be constructed using pairs of particle number observables. 
Evidently, for $|k-j| \geq 2$,  $[N_k, C_{N_j}] =0$.  In particular, for $j\geq 3$,  $[N_1, C_{N_j}] = [N_j, C_{N_1}]=0$. 

Normal-ordering,  for $|k-j|\geq 2$,
\begin{equation}\label{CURRENTS22}
N_k C_{N_j} = i( a_k^\dagger a_{j+1}^\dagger  a_k a_j - a_k^\dagger a_j^\dagger a_k a_{j+1}) + i(a_k^\dagger a_{j-1}^\dagger a_k a_j - a_k^\dagger a_j^\dagger a_k a_{j-1})\ .
\end{equation}
Then $\bar\rho_\gamma(N_k C_{N_j})$ can be evaluated using Wick's formula \eqref{GIGST}.  
Then by  \eqref{GIGST},
$$
\bar\rho_\gamma(a_k^\dagger a_{j+1}^\dagger  a_k a_j ) = \det\left(\left[\begin{smallmatrix} z_{k,k} & z_{k,j}\\ z_{j+1,k} & z_{j+1,j}\end{smallmatrix}\right]\right) \quad{\rm and}\quad
\bar\rho_\gamma(a_k^\dagger a_j^\dagger a_k a_{j+1}) = \det\left(\left[\begin{smallmatrix} z_{k,k} & z_{k,j+1}\\ z_{j,k} & z_{j,j+1}\end{smallmatrix}\right]\right)
$$
Since $\bar Q_\gamma$ is self-adjoint, $\left[\begin{smallmatrix} z_{k,k} & z_{k,j+1}\\ z_{j,k} & z_{j,j+1}\end{smallmatrix}\right]$ is the transpose of the complex conjugate of 
$\left[\begin{smallmatrix} z_{k,k} & z_{k,j}\\ z_{j+1,k} & z_{j+1,j}\end{smallmatrix}\right]$, and thus
$i(\bar\rho_\gamma(a_k^\dagger a_{j+1}^\dagger  a_k a_j ) - \bar\rho_\gamma(a_k^\dagger a_j^\dagger a_k a_{j+1})) = -2\Im 
\det\left(\left[\begin{smallmatrix} z_{k,k} & z_{k,j}\\ z_{j+1,k} & z_{j+1,j}\end{smallmatrix}\right]\right)$. 
Likewise, 
$i(\bar\rho_\gamma(a_k^\dagger a_{j-1}^\dagger a_k a_j) - \bar\rho_\gamma(a_k^\dagger a_j^\dagger a_k a_{j-1}) = -2\Im
\det\left(\left[\begin{smallmatrix} z_{k,k} & z_{k,j}\\ z_{j-1,k} & z_{j-1,j}\end{smallmatrix}\right]\right)$. Altogether, from \eqref{CURRENTS22}, we have
\begin{equation}\label{CURRENTS23}
\bar\rho_\gamma(N_k C_{N_j})  = -2\Im 
\det\left(\left[\begin{smallmatrix} z_{k,k} & z_{k,j}\\ z_{j+1,k} & z_{j+1,j}\end{smallmatrix}\right]\right) -2\Im 
\det\left(\left[\begin{smallmatrix} z_{k,k} & z_{k,j}\\ z_{j-1,k} & z_{j-1,j}\end{smallmatrix}\right]\right)\ .
\end{equation}
Of course if every entry of $\left[\begin{smallmatrix} z_{k,k} & z_{k,j}\\ z_{j+1,k} & z_{j+1,j}\end{smallmatrix}\right]$ and 
$\left[\begin{smallmatrix} z_{k,k} & z_{k,j}\\ z_{j-1,k} & z_{j-1,j}\end{smallmatrix}\right]$ is real, $\bar\rho_\gamma(N_k C_{N_j})  = 0$. For $\bar\rho_\gamma(N_k C_{N_j})$ not to vanish,
at least one of the entries in one of these matrices must be form position $2\ell+1$, $\ell = 1,2,3,\dots$  in the first row or column of $\bar Q_\gamma$.  This occurs in case $k=1$ and $j = 2\ell+1$ or in case $j=1$ and $k= 2\ell+1$.  For $k=1$ and $j = 2\ell+1$,
\begin{eqnarray*}
\bar\rho_\gamma(N_1 C_{N_{2\ell+1}})  &=& 
-2\Im \det\left(\left[\begin{smallmatrix} z_{1,1} & z_{1,2\ell+1}\\ z_{2\ell+2,1} & z_{2\ell+2,2\ell+1}\end{smallmatrix}\right]\right) -2\Im 
\det\left(\left[\begin{smallmatrix} z_{1,1} & z_{1,2\ell+1}\\ z_{2\ell,1} & z_{2\ell,2\ell+1}\end{smallmatrix}\right]\right)\\
&=&-2\Im \det\left(\left[\begin{smallmatrix} x_{1,1} & iy_{1,2\ell+1}\\ x_{2\ell+2,1} & x_{2\ell+2,2\ell+1}\end{smallmatrix}\right]\right) -2\Im 
\det\left(\left[\begin{smallmatrix} x_{1,1} & iy_{1,2\ell+1}\\ x_{2\ell,1} & x_{2\ell,2\ell+1}\end{smallmatrix}\right]\right)\\
&=& -2 y_{1,2\ell+1}(x_{1,2\ell+2}+ x_{1,2\ell})\ .
\end{eqnarray*}
Since $y_{1,2\ell+1}$ and $x_{1,2\ell+2}+ x_{1,2\ell}$ have the opposite sign $N_1$ and $C_{N_{2\ell+1}}$ are positively correlated. 
Next, for $j=1$ and $k=2\ell+1$,  there is only one determinant since $j-1 =0$, and 
\begin{eqnarray*}
\bar\rho_\gamma(N_{2\ell+1} C_{N_1})  &=& 
-2\Im \det\left(\left[\begin{smallmatrix} z_{2\ell+1,2\ell+1} & z_{2\ell+1,1}\\ z_{2,2\ell+1} & z_{2,1}\end{smallmatrix}\right]\right) \\
&=&
-2\Im \det\left(\left[\begin{smallmatrix} x_{2\ell+1,2\ell+1} & iy_{2\ell+1,1}\\ x_{2,2\ell+1} & x_{2,1}\end{smallmatrix}\right]\right) \\
&=& 2y_{1,2\ell+1}x_{2,2\ell+2} = -\frac{2}{\gamma}y_{1,2\ell+1}^2\ ,
\end{eqnarray*}
where the final equality comes from \eqref{SECROW1}.   Thus $N_{2\ell+1}$ and $C_{N_1}$ are negatively correlated.

The fact that  $\bar\rho_\gamma(N_1 C_{N_{2\ell+1}}) >0 $ and $\bar\rho_\gamma(N_{2\ell+1} C_{N_1})<0 $ expresses the non-equilibrium character of  $\bar\rho_\gamma$. 
While we have focused here on particle number currents, a similar analysis can be carried out for energy currents $C_{E_j}$  where $E_j = a_j^\dagger a_{j+1} + a_{j+1}^\dagger a_j$, 
$j=1,\dots,N-1$ is the energy at the $j^{{\rm th}}$ bond.

\section{The weak coupling limit}\label{WEAKCOUPLIM}

In this section we study $\lim_{\gamma\to 0}\bar\rho_\gamma$. Supposing that this limit exists, define $\bar\rho_0 := \lim_{\gamma\to 0}\bar\rho_\gamma$.  Since 
$i[\widehat{H},\bar\rho_\gamma ]  = \gamma D(\bar\rho_\gamma)$, and since $\|\cD(\rho)\| \leq 2^{N+3}$ for all density matrices $\rho$,  $\lim_{\gamma\to 0}\gamma D(\bar\rho_\gamma) =0$, and hence $[\widehat{H},\bar\rho_0] =0$.  If $\widehat{H}$ had non-degenerate spectrum,  as does $H$,  this would imply that 
$\bar\rho_0  = f(\widehat{H})$ for some function $f$ mapping the spectrum of $\widehat{H}$ into $[0,1]$.   However, by Lemma~\ref{HPSPECDECN}, the spectrum of $\widehat{H}$ is highly degenerate.

Because of the one-to-one correspondence between GIG states and their symbols, $\lim_{\gamma\to 0}\bar\rho_\gamma$ exists if and only if 
\begin{equation}\label{BARQZERO1}
 \bar Q_0 := \lim_{\gamma\to 0}\bar Q_\gamma 
\end{equation} exists, and then  since 
$\mathfrak{S}_{GIG}$ is closed, $\bar\rho_0\in \mathfrak{S}_{GIG}$ and $\bar Q_0$ is the symbol of $\bar\rho_0$.
As we prove next, this is the case,  and $i[H,\bar Q_0]= 0$.
Since by Lemma~\ref{HAMSYMDIAG} the spectrum of $H$ is non-degenerate, $[H,\bar Q_0]= 0$ does  imply that $\bar Q_0 = r_0(H)$ for some function $r_0$ mapping the spectrum of $H$ into $[0,1]$.

\begin{thm}\label{WEAKCOUPLIMTHM} The limit in \eqref{BARQZERO1} exists and is given by  $\bar Q_0 = r_0(H)$ where
\begin{equation}\label{WEAKCOUPLIM1}
r_0(\lambda_k) :=  \frac12 + \frac{\sin\left(\frac{\pi k }{N+1}\right) \sin\left(\frac{2\pi k }{N+1}\right)}{\sin^2\left(\frac{\pi k }{N+1}\right) +\sin^2\left(\frac{2\pi k }{N+1}\right)}\ .
\end{equation}
For all $1 \leq k \leq N$, 
\begin{equation}\label{WEAKCOUPLIM1B}
r_0(\lambda_k) = 1 - r_0(\lambda_{N+1-k})\ .
\end{equation}

If $3$ does not divide $N+1$ than $0 < r_0(\lambda_k) < 1$ for all $k$, while if $3$ does divide $N+1$, $r_0(\lambda_k) =0$ only for $k= \frac{N+1}{3}$ and 
$r_0(\lambda_k) =1$ only for $k= \frac{N+1}{3}$. 
\end{thm}

\begin{proof}Recall that the super-operator $\cK$ acting on the space of $N\times N$ matrices is given by $\cK(X) = -i[H,X]$. Since $H$ is self-adjoint on $\C^N$, $\cK$ is skew-adjoint on the 
space $\cM_N$  of $N\times N$ matrices equipped with the Hilbert-Schmidt inner product.   Therefore $\cM_N$ is the direct sum of the range of $\cK$ and the null-space of $\cK$, so that 
every $X\in \cM_N$ has a unique decomposition $X = Y+R$ where $\cK(Y)= 0$ and $R= \cK(Z)$ for some $Z\in \cM_N$.  Again since $H$ is self-adjoint with non-degenerate spectrum 
by Lemma~\ref{HAMSYMDIAG}, an operator $Y\in \cM_N$ satisfies $\cK(Y) =0$ if and only if $Y = r(H)$ for some complex valued function $r$ on  the spectrum of $H$.  For $\gamma > 0$, 
define $r_\gamma$ and $R_\gamma$ by
\begin{equation}\label{BARQZERO2}
\bar Q_\gamma = r_\gamma(H) + R_\gamma\ .
\end{equation}
Because each $\bar Q_\gamma$ satisfies $i[H,\bar Q_\gamma] = \gamma D(\bar Q_\gamma)$, where $D$ is given by Lemma~\ref{KEYEQLEM}
\begin{equation}\label{BARQZERO3}
i[H, R_\gamma] = \gamma D(r_\gamma(H) + R_\gamma)\ .
\end{equation}
By \eqref{TDEFN}, $D(r_\gamma(H) + R_\gamma) = S - P\bar Q_\gamma -\bar Q_\gamma P$, $\|D(r_\gamma(H) + R_\gamma)\| \leq \|S\| + 2 \|P \bar Q_\gamma\| \leq 4$. Since $\cK$ is invertible on its range,
it follows that for some finite constant $C$, $\|R_\gamma\| \leq \gamma C$.  Therefore, \eqref{BARQZERO3} simplifies to 
\begin{equation}\label{BARQZERO4}
i[H, R_\gamma] = \gamma D(r_\gamma(H)) + \mathcal{O}(\gamma^2)\ .
\end{equation}
Let $\{{\boldsymbol \varphi}_1,\dots {\boldsymbol \varphi}_N\}$ be the orthonormal basis of $\C^N$ such that $H {\boldsymbol \varphi}_j = \lambda_j {\boldsymbol \varphi}_j$ 
specified in Lemma~\ref{HAMSYMDIAG}.
Then we can write
$$
r_\gamma(H) = \sum_{j=1}^N r_\gamma(\lambda_j)|{\boldsymbol \varphi}_j\rangle\langle {\boldsymbol \varphi}_j|\ .
$$
Evidently, for all $k=1,\dots,N$, $\tr(|{\boldsymbol \varphi}_k\rangle\langle {\boldsymbol \varphi}_k| [H, R_\gamma]) =0$. Therefore, $ \tr( |{\boldsymbol \varphi}_k\rangle\langle {\boldsymbol \varphi}_k|  D(r_\gamma(H)) = \mathcal{O}(\gamma)$, and by the definition of $D$, this reduces to 
\begin{eqnarray}\label{BARQZERO5}
 \langle {\boldsymbol \varphi}_k, S {\boldsymbol \varphi}_k\rangle 
 &=& 2\Re (\langle {\boldsymbol \varphi}_k, P r_\gamma(H) {\boldsymbol \varphi}_k\rangle )+ \mathcal{O}(\gamma)\nonumber\\
 &=& 2 \sum_{j=1}^N r_\gamma(\lambda_j) \Re \left(\langle {\boldsymbol \varphi}_k, P |{\boldsymbol \varphi}_j\rangle\langle {\boldsymbol \varphi}_j| {\boldsymbol \varphi}_k\rangle \right)
 +\mathcal{O}(\gamma)\nonumber\\
  &=& 2 r_\gamma(\lambda_k) \langle {\boldsymbol \varphi}_k, P {\boldsymbol \varphi}_k\rangle  + \mathcal{O}(\gamma)\ .
\end{eqnarray}

As in the proof of Theorem~\ref{UNIQGIGSS}, let ${\boldsymbol \eta} = \frac{1}{\sqrt{2}}(1,1,0,\dots,0)$ and ${\boldsymbol \xi} = \frac{1}{\sqrt{2}}(1,-1,0,\dots,0)$ so that 
$$
S = 2|{\boldsymbol \eta}\rangle \langle {\boldsymbol \eta}| \quad{\rm and}\quad P =  |{\boldsymbol \eta}\rangle \langle {\boldsymbol \eta}|  + |{\boldsymbol \xi} \rangle \langle {\boldsymbol \xi} |\ .
$$
Then by \eqref{FAITHf52} and \eqref{FAITHf53}, 
\begin{equation}\label{WEAKCOUPLIM20}
\langle {\boldsymbol \varphi}_k, P {\boldsymbol \varphi}_k\rangle = \frac{2}{N+1}\left(\sin^2\left(\frac{\pi k }{N+1}\right) +\sin^2\left(\frac{2\pi k  }{N+1}\right)\right)
\end{equation}
and 
\begin{equation}\label{WEAKCOUPLIM21}
\langle {\boldsymbol \varphi}_k, S {\boldsymbol \varphi}_k\rangle = \frac{2}{N+1}\left(\sin^2\left(\frac{\pi k }{N+1}\right) +\sin^2\left(\frac{2\pi k  }{N+1}\right) +
2 \sin\left(\frac{\pi k }{N+1}\right) \sin\left(\frac{2\pi k }{N+1}\right) \right)
\end{equation}
Since 
$ \langle {\boldsymbol \varphi}_k, P {\boldsymbol \varphi}_k\rangle > 0$ for all $k$, it follows from \eqref{BARQZERO5} that
$$
r_0(\lambda_k) := \lim_{\gamma\to 0}r_\gamma(\lambda_k) = \frac{ \langle {\boldsymbol \varphi}_k, S {\boldsymbol \varphi}_k\rangle }{2 \langle {\boldsymbol \varphi}_k, P {\boldsymbol \varphi}_k\rangle}  = \frac12 + \frac{\sin\left(\frac{\pi k }{N+1}\right) \sin\left(\frac{2\pi k }{N+1}\right)}{\sin^2\left(\frac{\pi k }{N+1}\right) +\sin^2\left(\frac{2\pi k }{N+1}\right)}\ ,
$$
and this proves \eqref{WEAKCOUPLIM1}, and  \eqref{WEAKCOUPLIM1B} follows directly from \eqref{WEAKCOUPLIM1}.

Moreover, $r_0(\lambda_k)= 0$ if and only if $\langle {\boldsymbol \xi},{\boldsymbol \varphi}_k\rangle =0$, and as we have seen in the proof of 
Theorem~\ref{UNIQGIGSS}, this occurs only when $3$ divides $N+1$ and $k= \frac{N+1}{3}$. Likewise, 
$r_0(\lambda_k)= 1$ if and only if $\langle {\boldsymbol \eta},{\boldsymbol \varphi}_k\rangle =0$, and as we have seen in the proof of 
Theorem~\ref{UNIQGIGSS}, this occurs only when $3$ divides $N+1$ and $k= 2\frac{N+1}{3}$.
\end{proof}

Since we have the diagonal form of $\bar Q_0$, we can give the explicit form of $\bar\rho_0$. 
Let $\{\widehat{{\boldsymbol \varphi}}_1, \dots, \widehat{{\boldsymbol \varphi}}_N\}$ be the set of fermionic annihilators corresponding to the orthonormal basis 
$\{{\boldsymbol \varphi}_1,\dots,{\boldsymbol \varphi}_N\}$ as in the proof of Theorem~\ref{UNIQGIGSS}. Because $\bar Q_0 = \sum_{k=1}^N r_0(\lambda_k) |{\boldsymbol \varphi}_k\rangle\langle {\boldsymbol \varphi}_k|$, it follows from \eqref{RHOQ} that 
$$
\bar\rho_0 = \prod_{k=1}^N \left((1-r_0(\lambda_k)) 2\widehat{{\boldsymbol \varphi}}_k \widehat{{\boldsymbol \varphi}}_k^\dagger  + r_0(\lambda_k)
2\widehat{{\boldsymbol \varphi}}_k^\dagger  \widehat{{\boldsymbol \varphi}}_k\right)\ .
$$
Since ${\displaystyle 
\widehat{H} = \sum_{k=1}^N \lambda_k \widehat{{\boldsymbol \varphi}}_k^\dagger  \widehat{{\boldsymbol \varphi}}_k}$, it is evident that $\bar\rho_0$ and $\widehat{H}$ commute. 
Let $\{{\boldsymbol \varPhi}_K\ :\ K \subseteq\{1,\dots,N\}$ be the orthonormal basis of  $\cH$ given by \eqref{PHIKDEF} except using 
$\{\widehat{{\boldsymbol \varphi}}_1, \dots, \widehat{{\boldsymbol \varphi}}_N\}$  in place of $\{a_1,\dots,a_N\}$.  Then by 
\eqref{RHOQVAR},
$$
\bar\rho_0 {\boldsymbol \varPhi}_K = 2^N  \left(\prod_{k\in K}r_0(\lambda_k)\right)\left(\prod_{k\notin K}(1-r_0(\lambda_k))\right){\boldsymbol \varPhi}_K\ ,
$$
and 
$$
\widehat{H}{\boldsymbol \varPhi}_K = \left(\sum_{k\in K} \lambda_k\right) {\boldsymbol \varPhi}_K\ .
$$
Because $\lambda_k = -\lambda_{N+1-k}$, if $K$ does not contain either $k$ of $N+1-k$, and $K' := K\cup\{k,N+1-k\}$, then ${\boldsymbol \varPhi}_{K}$ and ${\boldsymbol \varPhi}_{K'}$ belong to the same eigenspace of  $\widehat{H}$.  But then by \eqref{WEAKCOUPLIM1B},  ${\boldsymbol \varPhi}_{K}$ and ${\boldsymbol \varPhi}_{K'}$ belong to the same eigenspace of  $\bar\rho_0$.
If the only degeneracies in the spectrum of $\widehat{H}$ arise through a sequence of such additions deletions of pairs, then $\widehat{H}$ is no more degenerate than $\bar\rho_0$, and for some function $f$ on the spectrum of $\widehat{H}$,  $\bar\rho_0 = f(\widehat{H})$.

\section{The projected Lindbladian}

In this section we compute the projected Lindblad generator $\cL_{P,\gamma}$, as defined in \cite{PEPS}. Indeed, the case we consider fall within the scope of the treatment in \cite{PEPS}, but for reasons of notational convenience, we refer to formulas from our somewhat more general treatment \cite{CHL26}. 

Recall that our Hamiltonian is 
$$
\widehat{H} = -\sum_{j=1}^{N-1} (a_{j+1}^\dagger a_j +  a_j^\dagger a_{j+1})
$$
where $\{a_1,\dots,a_N\}$ is the set of left Jordan-Wigner annihilators.  As in Section~\ref{Dissipator}, let $\{c_1,\dots,c_N\}$ and $\{b_1,b_2\}$ be given by \eqref{parthole7} and \eqref{LOCFORM} respectively. 

Note that 
$$
- (a_1^\dagger   a_2+ a_2^\dagger  a_1)\ = \  -c_1^\dagger c_1 + c_2^\dagger c_2\  =\  -\tilde c_1^\dagger \tilde c_1 + \tilde c_2^\dagger \tilde c_2 =
 (\tilde b_2^\dagger \tilde b_2 - \tilde b_1^\dagger \tilde b_1)\otimes \one_B =  ( b_2^\dagger b_2 -  b_1^\dagger  b_1)\otimes \one_B \ .
$$
Define
 the operator $\widehat{H}_A$ on $\cH_A$ by
\begin{equation}\label{HAHAT}
\widehat{H}_A := b_2^\dagger  b_2 -  b_1^\dagger  b_1 \ ,
\end{equation}
so that $a_{j+1}^\dagger a_j -  a_j^\dagger a_{j+1} = \widehat{H}_A\otimes \one_B$.

Define $\{z_1,\dots,z_{N-2}\}$ to be the set of left Jordan-Wigner  annihilators acting on $\cH_B = (\C^2)^{\otimes(N-2)}$, as in \eqref{ZJDEF}. Define $\widehat{H}_B$ acting on $\cH_B$ by 
$$
\widehat{H}_B = -\sum_{j=1}^{N-3} (z_{j+1}^\dagger z_j +  z_j^\dagger z_{j+1})\ .
$$
Then it is readily checked that 
${\displaystyle 
-\sum_{j=3}^{N-1} (a_{j+1}^\dagger a_j +  a_j^\dagger a_{j+1}) = \one_A \otimes \widehat{H}_B}$. 
Finally, define 
$$
\widehat{H}_{AB} = -a_{3}^\dagger a_2 +  a_2^\dagger a_{3}\ .
$$

Altogether, $\widehat{H} = \widehat{H}_A\otimes \one_B + \widehat{H}_{AB} + \one_A \otimes \widehat{H}_B$\ .

By \eqref{HFORMS}, 
$\widehat{H}_{AB} = -(\sigma_+)_2 (\sigma_-)_3 - (\sigma_-)_2(\sigma_+)_{3}$.
By \eqref{B1B2}, $\one \otimes \sigma_- = \frac{1}{\sqrt{2}}(\tilde b_1-\tilde b_2)$, and hence 
$$
(\sigma_-)_2(\sigma_+)_{3} = \frac{1}{\sqrt{2}}(\tilde b_1-\tilde b_2)\otimes (\sigma_+-\otimes \one \otimes \cdots \otimes \one)\ .
$$
However,  the operator $\sigma_+\otimes \one \otimes \cdots \otimes \one$ on $\cH_B$ is nothing other than $z_1^\dagger$, from the left set of Jordan-Wigner annihilators on $\cH_B$. 
Therefore,
\begin{equation}\label{HABDEF}
\widehat{H}_{AB} = -\frac{1}{\sqrt{2}}(\tilde b_1^\dagger-\tilde b_2^\dagger)\otimes  z_1  - \frac{1}{\sqrt{2}}(\tilde b_1-\tilde b_2) \otimes  z_1^\dagger\ ,
\end{equation}
where $\{\tilde z_1,\dots,\tilde z_{N-2}\}$ denotes the set of left Jordan-Wigner annihilators on $(\C^2)^{\otimes (N-2)} = \cH_B$,

\begin{thm}\label{PROJLINDTHM} Let $\{z_1,\dots,z_{N-2}\}$ be the set of left Jordan-Wigner  annihilators, as in \eqref{ZJDEF},  acting on 
$\cH_B = (\C^2)^{(N-2)}$. Then the projected Lindbladian $\cL_{P,\gamma} = \cK_P + \frac{1}{\gamma}\cD_P$ is given by
\begin{equation}\label{PROJLINDTHM1}
H_P = -\sum_{j=1}^{N-2}(z_{j+1} z_j + z_{j} z_{j+1})
\end{equation}
and for all $X\in \cL(\cH_B)$,
\begin{equation}\label{PROJLINDTHM1B}
\cD_P(X) = \left(z_1 X z_1^\dagger - \frac12(z_1^\dagger z_1 X + X z_1^\dagger z_1)\right) + 
\left(z_1^\dagger Xz_1 - \frac12( z_1 z_1^\dagger X + X z_1 z_1^\dagger )\right) \ .
\end{equation}
\end{thm}

We apply Lemma 4.2 of \cite{CHL26} (or corresponding formulas in \cite{PEPS}), and for this 
we need to expand the Hamiltonian $\widehat{H}$ in the form
\begin{equation}\label{HEXPAN}
\widehat{H} = \sum_{(j,k)\in \{-1,0,1,2\}^2}^{15} X_{(j,k)}\otimes G_{(j,k)}
\end{equation}
where $\{X_{(j,k)} \ :\  (j,k)\in \{-1,0,1,2\}^2\}$ is the dual basis from Lemma~\ref{DUALBASIS}.

\begin{lem}\label{HAMEXP} For the dual basis $\{X_{(j,k)} \ :\  (j,k)\in \{-1,0,1,2\}^2\}$, \eqref{HEXPAN} is satisfied for 
$$
G_{(0,0)} = \one_B + \widehat{H}_B\ ,\quad 
$$
$$
G_{(0,-1)} = -\frac{1}{4\sqrt{2}}Z^\dagger\ , \quad G_{(0,1)} = -\frac{1}{4\sqrt{2}}Z\ , \quad G_{(-1,0)} = \frac{1}{4\sqrt{2}}Z^\dagger\ , \quad G_{(1,0)} = \frac{1}{4\sqrt{2}}Z\ ,
$$
$$
G_{(0,2)} = \frac14 \one\ ,\quad G_{(2,0)} =- \frac14 \one\ ,
$$
while $G_{(j,k)}= 0$ for all other values of $(j,k)$. 
\end{lem}

\begin{proof} Since $X_{(0,0)} = \one_A$, $\widehat{H}_A\otimes \one_B = X_{(0,0)}\otimes \one_B$. 
By \eqref{HAHAT} and the CAR, $\widehat{H}_A = \tilde b_2^\dagger  \tilde  b_2 -  \tilde b_1^\dagger  \tilde b_1  = 
 \tilde b_2^\dagger  \tilde b_2 -(\one_A - \tilde b_1\tilde b_1^\dagger) $. Then by \eqref{DUALBASIS1}  and 
\eqref{DUALBASIS3}, $\widehat{H}_A = \frac14 X_{(0,2)} -\frac14 X_{(2,0)} - X_{(0,0)}$, so that 
$$
\widehat{H}_A\otimes \one_B   = \left(\frac14 X_{(0,2)} -\frac14 X_{(2,0)} - X_{(0,0)}\right)\otimes \one_B\ .
$$
Then using \eqref{HABDEF} and \eqref{DUALBASIS2},
$$
\widehat{H}_{AB} = \frac{1}{4\sqrt{2}}(X_{(1,0)} - X_{(0,1)})\otimes z_1 + \frac{1}{4\sqrt{2}}(X_{(-1,0)} - X_{(0,-1)})\otimes z_1^\dagger\ .
$$
Combining these identities with $\widehat{H} = \widehat{H}_A\otimes \one_B + \widehat{H}_{AB} + \one_A \otimes \widehat{H}_B$ identifies the operators $G_{(j,k)}$ in \eqref{HEXPAN}. 
\end{proof}

\begin{proof}[Proof of Theorem~\ref{PROJLINDTHM}]
By Lemma 4.2 of \cite{CHL26}, 
the projected  Hamiltonian $\widehat{H}_P$, is simply $G_0 = \one_B + \widehat{H}_B$.

Let $M$ be the $15\times 15$ matrix whose entries are
$$
M_{(j,k),(\ell,m)} = -\frac{1}{|\ell|+|m|}\tau(X_{(\ell,m)}^\dagger X_{(j,k)}\pi_A)\ 
$$
for $|\ell|+|m| > 0$. 
Simple calculations yield the result that $M$ is diagonal and its only non-zero entries are 
$$
M_{(0,1),(0,1)} = 16\ ,\quad M_{(-1,0),(-1,0)} = 16 \ ,\quad M_{(-1,-1),(-1,-1)} = 16\ . 
$$

Define 
$$
V_1 := 4G_{(0,1)} = \frac{1}{\sqrt{2}}z_1\ ,\quad V_2 := 4G_{(-1,0)} = \frac{1}{\sqrt{2}}z_1^\dagger\ ,\quad V_3 := 2\sqrt{2} G_{(-1,1)} = 0\ .
$$

Then by Lemma 4.2 of \cite{CHL26}, the projected Lindbladian $\cD_P$ is given by 
\begin{equation}\label{PROJDIS}
\cD_P(X) = \left(z_1 Xz_1^\dagger - \frac12(z_1^\dagger z_1 X + X z_1^\dagger z_1)\right) + 
\left(z_1^\dagger Xz_1 - \frac12( z_1 z_1^\dagger X + X z_1 z_1^\dagger )\right) \ .
\end{equation}
\end{proof}

\section{The Zeno limit dissipator}

\begin{thm}\label{ZLDISSFORM} The Zeno limit dissipator $\cD_P^\sharp$ corresponding to $H_P$ and $\cD_P$ as  given in Theorem~\ref{PROJLINDTHM} is
\begin{equation}\label{ZLDISSFORM1}
\cD_P^\sharp(X) =  \cD_P^\sharp(X) = -\frac12\sum_{\ell=1}^{N-1} \left([V_\ell^\dagger,[V_\ell,X]]+ [V_\ell,[V_\ell^\dagger,X]]\right)\ 
\end{equation}
where 
\begin{equation}\label{ZJOMEG2}
V_\ell := s_\ell \sum_{K \niton \ell}(-1)^{n(K,\ell)}|{\boldsymbol \varPhi}_K\rangle\langle {\boldsymbol \varPhi}_{K\cup \{\ell\}}| \ ,
\end{equation} 
and 
\begin{equation}\label{SL1DEF}
s_\ell := ({\boldsymbol \varphi}_\ell)_1 = \sqrt{\frac{2}{N-1}}\sin\left(\frac{\pi\ell}{N-1}\right) \ .
\end{equation}
\end{thm} 

The proof is based on  Theorem 6.3 of \cite{CHL26} which gives a formula for the Zeno limit dissipator in terms of the jump operators of the projected dissipator and the spectral projections of the projected Hamiltonian.  The next lemma is the same as Lemma~\ref{HAMSYMDIAG}, except now $H_P$ is the $(N-2)\times (N-2)$ version of $H$. 

\begin{lem}\label{HAMSYMDIAGVAR} For $\ell=1,\dots,N$, define ${\boldsymbol \varphi}_\ell\in \C^{N-2}$ by
\begin{equation}\label{HPDIAGN1P}
({\boldsymbol \varphi}_\ell)_j  := \sqrt{\frac{2}{N-1}}\sin\left(\frac{\pi \ell j}{N-1}\right)
\end{equation}
and define $\lambda_\ell\in \R$ by
\begin{equation}\label{HPDIAGN2P}
\lambda_\ell  := -2\cos\left(\frac{\pi\ell}{N-1}\right)\ .
\end{equation}
Then $\{{\boldsymbol \varphi}_1,\dots,{\boldsymbol \varphi}_{N-2}\}$ is an orthonormal basis of $\C^{N-2}$ and 
\begin{equation}\label{HPEIGVECN2P}
H_P = \sum_{\ell=1}^{N-2}  \lambda_\ell |{\boldsymbol \varphi}_\ell\rangle\langle {\boldsymbol \varphi}_\ell|\ .
\end{equation}
\end{lem}

\begin{proof} This lemma is a reformulation of Lemma~\ref{HAMSYMDIAG}, which itself was simply the solution of the discrete ``particle in a box'' problem. 
\end{proof}

This gives us the set of fermion modes that diagonalize $\widehat{H}_P$. 
For $\ell = 1,\dots,N$, define the operator $w_\ell$ on $\cH_B$ by
\begin{equation}\label{HPEIGVEC3}
w_\ell = \sum_{j=1}^{N-2} ({\boldsymbol \varphi}_\ell)_j \tilde z_j\ .
\end{equation}
Then $\{w_1,\dots,w_{N-2}\}$ is a set of $N-2$ fermionic annihilation operators on $\cH_B$ and 
it follows that
\begin{equation}\label{HPEXP}
\widehat{H}_P = \sum_{\ell=1}^N  \lambda_\ell  w_\ell^\dagger w_\ell^{\phantom{\dagger}}\ .
\end{equation}

Let $\{\ {\boldsymbol \varPhi}_K\ :\ K\subset \{1,\dots,N\ \}\}$ be the orthonormal basis of $\cH_B$ defined as in \eqref{PHIKDEF}
using  $\{w_1,\dots, w_{N-2}\}$ in place of $\{\tilde a_1,\dots,\tilde a_N\}$. 

Then since $w_\ell^\dagger w_\ell^{\phantom{\dagger}} |{\boldsymbol \varPhi}_K\rangle\langle {\boldsymbol \varPhi}_K| = |{\boldsymbol \varPhi}_K\rangle\langle {\boldsymbol \varPhi}_K|$ for 
$\ell\in K$ and $w_\ell^\dagger w_\ell^{\phantom{\dagger}} |{\boldsymbol \varPhi}_K\rangle\langle {\boldsymbol \varPhi}_K| =0$ for $\ell\notin K$, 
$$
\widehat{H}_P  =  \sum_{\ell=1}^N \lambda_\ell \left(\sum_{K\ni \ell} |{\boldsymbol \varPhi}_K\rangle\langle {\boldsymbol \varPhi}_K|\right) = 
\sum_{K\subset\{1,\dots,N-2\} }\left(\sum_{\ell\in K}\lambda_\ell\right) |{\boldsymbol \varPhi}_K\rangle\langle {\boldsymbol \varPhi}_K| \ .
$$

In summary, 
\begin{equation}\label{HPSPECDECN1P} 
\widehat{H} = \sum_{K\subset\{1,\dots,N\} }\lambda_K |{\boldsymbol \varPhi}\rangle\langle {\boldsymbol \varPhi}|
\end{equation}
where for $\ell\in \{1,\dots,N\}$ and $K \subseteq \{1,\dots,N\}$
\begin{equation}\label{HPDIAGN2PK} 
 \lambda_K := -2\sum_{\ell\in K}\cos\left(\frac{\pi\ell}{N+1}\right)\ 
\end{equation} 
with the understanding that $\lambda_\emptyset = 0$.

\begin{proof}[Proof of Theroem~\ref{ZLDISSFORM}] Recal that  $\cK_P$ denotes the super-operator $\cK_P(X) = -i[\widehat{H}_P,X]$. Evidently $i\cK_P$ is self-adjoint with respect to the Hilbert-Schmidt inner product. Let $\sigma(i\cK_P)$ denote its spectrum.
For $\omega\in \sigma(i\cK_P)$, define 
\begin{equation}\label{DAVIES1}
(\tilde z_1)_\omega = \sum_{K,K'\ :\ \lambda_{K'} - \lambda_{K} = \omega} P_K \tilde z_1 P_{K'}\ .
\end{equation}
By Theorem 6.3 of \cite{CHL26}, since the jump operators of $\cD_P$ are $\frac{1}{\sqrt{2}}\tilde z_1$ and $\frac{1}{\sqrt{2}}\tilde z_1^\dagger$,
the jump operators of $\cD_P^\#$ are the operators
$\frac{1}{\sqrt{2}}(\tilde z_1)_\omega$ and $\frac{1}{\sqrt{2}}(\tilde z_1)^\dagger_\omega$ for $\omega\in \sigma(i\cK_P)$. 

Note that 
$$
P_K \tilde z_1  P_{K'} = \langle {\boldsymbol \varPhi}_K,\tilde z_1{\boldsymbol \varPhi}_{K'}\rangle |{\boldsymbol \varPhi}_K\rangle\langle {\boldsymbol \varPhi}_{K'}|\ .
$$
Then by \eqref{SL1DEF},  $s_\ell = \langle (1,0,\dots,0) ,{\boldsymbol \varphi}_\ell\rangle_{\C^{N-2}}$. Therefore, 
$(1,0,\dots,0) = \sum_{\ell=1}^{N-2}s _\ell {\boldsymbol \varphi}_\ell$, and 
 inverting the unitary transform \eqref{HPEIGVEC3}  that was used to define $\{w_1,\dots,w_{N-2}\}$, 
${\displaystyle
\tilde z_1 := \sum_{\ell =1}^{N-2} s_\ell w_\ell }$.
Then by \eqref{RLACT},
$$
 \langle {\boldsymbol \varPhi}_K,w_\ell {\boldsymbol \varPhi}_{K'}\rangle = \begin{cases} (-1)^{n(K',\ell)} & K = K'\backslash  \{\ell\}  \\ 0 & \phantom{x}{\rm otherwise}\end{cases}\ ,
$$
and therefore,
$$
P_K \tilde z_1 P_{K'}  =  \begin{cases} (-1)^{n(K',\ell)} s_\ell |{\boldsymbol \varPhi}_K\rangle\langle {\boldsymbol \varPhi}_{K'}|  & K = K'\backslash  \{\ell\}  \\
 \phantom{XXX} 0 & \phantom{x}{\rm otherwise}\end{cases}\ .
$$

When $K'$ is the disjoint union of $K$ and $\{\ell\}$, so that  $P_K \tilde z_1 P_{K'} \neq 0$,  $\lambda_{K'} - \lambda_{K} = \lambda_\ell$.  Therefore, $(\tilde z_1)_\omega$ is non-zero if and only if
$\omega = \lambda_\ell$ for some $\ell = 1,\dots,N-2$, and then using \eqref{PHASENM},
\begin{equation}\label{ZJOMEG}
(\tilde z_1)_{\lambda_\ell} = s_\ell \sum_{K \niton \ell}(-1)^{n(K,\ell)}|{\boldsymbol \varPhi}_K\rangle\langle {\boldsymbol \varPhi}_{K\cup \{\ell\}}| 
\end{equation} 

Likewise
\begin{equation}\label{DAVIES1D}
(\tilde z_1^\dagger)_\omega = \sum_{K,K'\ :\ \lambda_{K'} - \lambda_{K} = \omega} P_K \tilde z_1^\dagger  P_{K'}\ ,
\end{equation}
and 
$$
P_K \tilde z_1^\dagger P_{K'}  =  \begin{cases} s_\ell (-1)^{n(K',\ell)} |{\boldsymbol \varPhi}_K\rangle\langle {\boldsymbol \varPhi}_{K'}|  & K' = K\backslash  \{\ell\} \\
 \phantom{XXX} 0 & \phantom{x}{\rm otherwise}\end{cases}\ ,
$$
Therefore, $(\tilde z_1^\dagger)_\omega$ is non-zero if and only if
$\omega = -\lambda_\ell$ for some $\ell = 1,\dots,N-2$, and using \eqref{PHASENM}, 
\begin{equation}\label{ZJOMEGD}
(\tilde z_1^\dagger)_{-\lambda_\ell} = s_\ell \sum_{K \niton \ell}(-1)^{n(K,\ell)}|{\boldsymbol \varPhi}_{K\cup \{\ell\}}\rangle\langle {\boldsymbol \varPhi}_{K}| 
\end{equation} 
The set $\{ (\tilde z_1^\dagger)_{-\lambda_\ell}\ :\ 1 \leq \ell \leq N-2\}$ consists of the adjoints of the operators  
$\{ (\tilde z_1)_{\lambda_\ell}\ :\ 1 \leq \ell \leq N-2\} $.
Define $V_\ell$ as in \eqref{ZJOMEG2}. 
Then since the set of jump operators of $\cD_P$ is $\left\{\frac{1}{\sqrt{2}}\tilde z_1\ ,\ \frac{1}{\sqrt{2}}\tilde z_1^\dagger\right\}$,
the set of jump operators of $2\cD_P^\sharp$ is
\begin{equation}\label{ZJOMEG3}
\{V_\ell\ :\ 1 \leq \ell \leq N-2\} \cup \{V_\ell^\dagger \ :\ 1 \leq \ell \leq N-2\} \ .
\end{equation} 

For any operators $V$ and $X$ on $\cH_B$, 
$$
(2VXV^\dagger - (V^\dagger V X + X V^\dagger V)) + (2V^\dagger XV - (VV^\dagger X + X VV^\dagger )) = -[V^\dagger,[V,X]]- [V,[V^\dagger,X]]\ .
$$
Therefore,
${\displaystyle
\cD_P^\sharp(X) = -\frac12\sum_{\ell=1}^{N-1} \left([V_\ell^\dagger,[V_\ell,X]]+ [V_\ell,[V_\ell^\dagger,X]]\right)}$. 
\end{proof}

\section{Spectral analysis of the Zeno limit dissipator}\label{SAZLD}

In this section we are concerned with the spectrum of $\cD_P^\sharp$, and in particular its spectral gap, and throughout  this section, we use the notation
$$
\Gamma := \{1,\dots,N-2\}\}\ .
$$

 First note that 
$\cD_P^\sharp$ is self-adjoint with respect to the normalized Hilbert-Schmidt inner product. Indeed, 
For any operators $V$, $X$ and $Y$ on $\cH_B$, 
$\tau(Y^\dagger[V,X]) = \tau([V^\dagger,Y]^\dagger X)$, and hence 
$$
\tau(Y^\dagger, \cD_P^\sharp(X)) = - \sum_{\ell=1}^{N-1}(\tau([V_\ell,Y]^*[V_\ell,X]) + \tau([V^\dagger_\ell,Y]^*[V^\dagger_\ell,X]) ) = \tau((\cD_P^\sharp(Y))^\dagger X)\ .
$$
Therefore, all of the eigenvalues of $\cD_P^\sharp$ are real. Since the eigenvalues of any Lindblad dissipator have non-positive real parts, the non-zero eigenvalues of $\cD_P^\sharp$ are negative numbers.  The spectral gap of $\cD_P^\sharp$, $a_{\cD_P^\sharp}$, is defined to be the least negative of these. That is,
\begin{equation}\label{SPECGAPDEF}
a_{\cD_P^\sharp} = \min\{ -\lambda \ :\ \lambda\in \sigma(\cD_P^\sharp)\ , \lambda \neq 0\ \}\ .
\end{equation}

\begin{thm} \label{ZLSG}
The null space of the  Zeno limit dissipator $\cD_P^\sharp$  is spanned by $\one$ and its spectral gap is given by
\begin{equation}\label{ZLSG1}
a_{\cD_P^\sharp} = \frac{2}{N-1}\sin^2\left(\frac{\pi}{N-1}\right)\ .
\end{equation}
The spectral gap of the restriction of $\cD_P^\sharp$ to the Araki-Wyss algebra $\cA_{AW}$ is  $2a_{\cD_P^\sharp}$.
\end{thm}

Evidently
$\{|{\boldsymbol \varPhi}_{L}\rangle \langle {\boldsymbol \varPhi}_M| \ :\  L,M \subseteq \Gamma\}$ is a basis of  $\cL(\cH_B)$. 
The next lemma gives the action of $\cD_P^\sharp$ on these basis elements.   
\begin{lem}\label{ZLBASACT}
\begin{multline}
\cD_P^\sharp(|{\boldsymbol \varPhi}_{L}\rangle \langle {\boldsymbol \varPhi}_M|) =  -|{\boldsymbol \varPhi}_{L}\rangle \langle {\boldsymbol \varPhi}_M|  +  
\sum_{\ell\in L\cap M} s_\ell^2(-1)^{n(L,\ell)+n(M,\ell)} 
|{\boldsymbol \varPhi}_{L\backslash\{\ell\}}\rangle \langle {\boldsymbol \varPhi}_{M\backslash\{\ell\}}|   \\
+  \sum_{\ell\in L^c\cap M^c } s_\ell^2(-1)^{n(L,\ell)+n(M,\ell)} 
|{\boldsymbol \varPhi}_{L\cup\{\ell\}}\rangle \langle {\boldsymbol \varPhi}_{M\cup\{\ell\}}| \ .\label{DAVIESACT}
\end{multline}
\end{lem}

\begin{proof}
For any set $A\subseteq \Gamma$, define the function $1_A$ on $\{1,\dots,N-2\}$ given by $1_A(j) = 1$ for $j\in A$ and $1_A(j) =0$ otherwise. Let $A^c$ denote the complement of $A$.
Using the definition \eqref{ZJOMEG2} of $V_\ell$, we compute
$$
[V_\ell, |{\boldsymbol \varPhi}_{L}\rangle \langle {\boldsymbol \varPhi}_M|] = s_\ell  1_{L}(\ell)(-1)^{n(L,\ell)} |{\boldsymbol \varPhi}_{L\backslash \{\ell\}}\rangle\langle {\boldsymbol \varPhi}_M| - s_\ell1_{M^c}(\ell)(-1)^{n(M,\ell)} |{\boldsymbol \varPhi}_L\rangle\langle {\boldsymbol \varPhi}_{M\cup\{\ell\}}| \ ,
$$
and
$$
[V^\dagger _\ell, |{\boldsymbol \varPhi}_{L}\rangle \langle {\boldsymbol \varPhi}_M|] = s_\ell  1_{L^c}(\ell) (-1)^{n(L,\ell)} |{\boldsymbol \varPhi}_{L\cup \{\ell\}}\rangle\langle {\boldsymbol \varPhi}_M| - 1_{M}(\ell) (-1)^{n(M,\ell)}|{\boldsymbol \varPhi}_L\rangle\langle {\boldsymbol \varPhi}_{M\backslash\{\ell\}}| \ .
$$

Then 
\begin{multline*}
[V_\ell, [V_\ell^\dagger, |{\boldsymbol \varPhi}_{L}\rangle \langle {\boldsymbol \varPhi}_M|] ] = s_\ell^2(1_{L^c}(\ell) + 1_{M}(\ell)) |{\boldsymbol \varPhi}_{L}\rangle \langle {\boldsymbol \varPhi}_M| \\
- s_\ell^2(-1)^{n(L,\ell)+n(M,\ell)}\left(1_{L\cap M}(\ell)  |{\boldsymbol \varPhi}_{L\backslash\{\ell\}}\rangle \langle {\boldsymbol \varPhi}_{M\backslash\{\ell\}}| 
+ 1_{L^c\cap M^c}(\ell) s_\ell^2|{\boldsymbol \varPhi}_{L\cup\{\ell\}}\rangle \langle {\boldsymbol \varPhi}_{M\cup\{\ell\}}| \right)\ .
\end{multline*}
and
\begin{multline*}
[V^\dagger _\ell, [V_\ell, |{\boldsymbol \varPhi}_{L}\rangle \langle {\boldsymbol \varPhi}_M|] ] = s_\ell^2(1_{L}(\ell) + 1_{M^c}(\ell))s_\ell^2 |{\boldsymbol \varPhi}_{L}\rangle \langle {\boldsymbol \varPhi}_M| \\
-  s_\ell^2(-1)^{n(L,\ell)+n(M,\ell)}\left(1_{L\cap M}(\ell) |{\boldsymbol \varPhi}_{L\backslash\{\ell\}}\rangle \langle {\boldsymbol \varPhi}_{M\backslash\{\ell\}}| 
+ 1_{L^c\cap M^c}(\ell) |{\boldsymbol \varPhi}_{L\cup\{\ell\}}\rangle \langle {\boldsymbol \varPhi}_{M\cup\{\ell\}}| \right)\ .
\end{multline*}

Then since $\sum_{\ell=1}^{N-2} s_\ell^2 = 1$, and $1_{L^c}(\ell) + 1_{M}(\ell) + 1_{L}(\ell) + 1_{M^c}(\ell) =2$, this proves \eqref{DAVIESACT}
\end{proof}

As we now show, it follows from Lemma~\ref{ZLBASACT} that $\cD_P^\sharp$ acts on $\cL(\cH_B)$ in a highly reducible way, and this facilitates the study of its spectrum.  
Define $[\cD_P^\sharp]_{L,M}$ to be the matrix representing $\cD_P^\sharp$ for the basis $\{|{\boldsymbol \varPhi}_{L}\rangle \langle {\boldsymbol \varPhi}_M| \ :\  L,M \subseteq \Gamma\}$,
given some ordering, to be specified, of $\Gamma$ and hence of the basis vectors. 

We now define an equivalence class on pairs of sets $(L,M)$ in $\{1,\dots,N-2\}$ that will be used in the specification of minimal invariant subspaces $\cL(\cH_B)$ under the actions of $\cD_P^\sharp$. 

\begin{defn}\label{EQUIVDEF} Let $L$, $M$, $L'$ and $M'$ be subsets of $\{1,\dots,N-2\}$. then
$$
(L,M) \sim (L',M')
$$
if and only if $L\cap M^c = L'\cap (M')^c$ and $L^c\cap M = (L')^c \cap M'$. 
\end{defn} 

\begin{lem}\label{EQUIVPROPS} The equivalence relation specified in Definition~\ref{EQUIVDEF}  has the following properties:

\smallskip
\noindent{\it (1)}
For any pair $(L,M)$, and any $\ell\in L\cap M$, 
$$(L,M)\sim (L\backslash \{\ell\}, M\backslash \{\ell\})\ .$$

\smallskip
\noindent{\it (2)}
For any pair $(L,M)$, and any $\ell\in L^c\cap M^c$, 
$$(L,M)\sim (L\cup \{\ell\}, M\cup \{\ell\})\ .$$

\smallskip
\noindent{\it (3)}
For any pair $(L,M)$, $\cD_P^\sharp(|{\boldsymbol \varPhi}_{L}\rangle \langle {\boldsymbol \varPhi}_M|)$ is a linear combination of basis vectors $|{\boldsymbol \varPhi}_{L'}\rangle \langle {\boldsymbol \varPhi}_{M'}|$ such that $(L',M')\sim (L,M)$. 

\smallskip
\noindent{\it (4)}  For any finite set $A$, let $|A|$ denote the cardinality of $A$. 
In each equivalence class, there is a unique pair $(L,M)$ such that  $|L|+|M| \leq |L'| + |M'|$ for all $(L',M') \sim (L,M)$. Moreover, $L\cap M =\emptyset$, and no other pair equivalent to $(L,M)$ is disjoint.  In other words, there is a one-to-one correspondence between   equivalence classes and pairs $(L,M)$ in which $L\cap M = \emptyset$. 

\smallskip
\noindent{\it (5)}  For each pair $(L,M)$ with $L\cap M =\emptyset$, if $(L',M')\sim (L,M)$, then
$$(-1)^{n(L',\ell) + n(M',\ell)} = (-1)^{n(L,\ell) + n(M,\ell)} \ .$$

\smallskip
\noindent{\it (6)}  In every equivalence class, $(L\cap M) \cup (L^c\cap M^c)$ is the same subset of $\{1,\dots,N-2\}$. 
\end{lem}

\begin{proof} Suppose $\ell \in L\cap M$ and define $L' = L\backslash \{\ell\}$ and $M' = M\backslash \{\ell\}$.  Then $(L')^c = L^c\cup\{\ell\}$ and 
$(M')^c = M^c\cup\{\ell\}$. Since $\ell\notin M^c$, 
$L\cap M^c = L'\cap M^c$, and since $\ell\notin L'$, $L'\cap M^c = L'\cap (M^c\cup\{\ell\}) = L'\cap (M')^c$. This proves {\it (1)}. 
One can reason the same way to prove {\it (2)}, or note that for any two pairs $(L,M)\sim (L',M')$ if and only if $(L^c,M^c)\sim ((L')^c,(M')^c)$.  Then {\it (2)} is equivalent to {\it(1)} by passing to complements. Next, {\it (1)} and {\it (2)} together with \eqref{DAVIESACT} immediately yield {\it (3)}. 

To prove {\it (4)}, note that for any pair $(L',M')$ one can delete the members $\ell$ of $L'\cap M'$ from both sets, one by one. By {\it (2)}, every operation preserves the equivalence class, 
and yields a disjoint pair $(L,M)$ in the same equivalence class as $(L',M')$. Evidently $|L| + |M| \leq |L'|+ |M'|$ if and only if $L'\cap M' =\emptyset$. It remains to show that each equivalence class contain at most one disjoint pair. 

Let $L\cap M = L'\cap M' = \emptyset$. Then $L \subseteq M^c$ and $L' \subseteq (M')^c$. Therefore $L\cap M^c = L$ and $L'\cap (M')^c = L'$. If $(L,M) \sim (L',M')$ then $L\cal M^c = L'\cap (M')^c$ so that $L = L'$. In the same way one shows that if $(L,M) \sim (L',M')$, then $M= M'$. Hence there is a unique disjoint pair  in each equivalence class. This concludes the proof of {\it (4)}.

To prove {\it (5)}, again use the fact that if $(L',N')\sim (L,M)$ with $L\cap M = \emptyset$, then $(L',N')$ is obtained from $(L,M)$ be repeatedly adjoining singletons $\{k\}$ with $k\in L^c\cap M^c$.
But 
$$
n(L\cap \{k\},\ell) + n(M\cap \{k\},\ell) = \begin{cases}2 & k < \ell \\ 0 & k \geq \ell \end{cases}
$$
so that adjoining $\{k\}$ has no effect on $(-1)^{n(L,\ell)+ n(M,\ell)}$. Now proceed by induction. 

Finally,  for any pair $(L,M)$, $\{1,\dots,N-2\} = (L\cap M) \cup (L^c\cap M^c) \cup  (L\cap M^c) \cup (L^c\cap M)$. It follows that when $(L,M) \sim (L',M')$, then 
$(L\cap M) \cup (L^c\cap M^c) = (L'\cap M') \cup ((L')^c\cap (M')^c)$.  this proves {\it (6)}. 
\end{proof}

\begin{defn}\label{EQUIVDEF2} Let $L,M\subseteq \{1,\dots,N-2\}$ be such that $L\cap M = \emptyset$. Define the subspace $\cV_{L,M}$ of $\cL(\cH_B)$ by
$$
\cV_{L,M} = {\rm span}(\{ \ |{\boldsymbol \varPhi}_{L'}\rangle \langle {\boldsymbol \varPhi}_{M'}|\ :\ (L,M) \sim (L,M)\ \}\ .
$$
\end{defn} 
By Lemma~\ref{EQUIVPROPS}, each $\cV_{L,M}$ is invariant under $\cD_P^\sharp$.  Every basis vector belonging to $\cV_{L,M}$ is of the form
$|{\boldsymbol \varPhi}_{L\cup K}\rangle\langle {\boldsymbol \varPhi}_{M\cup K}|$ where $K \subseteq L^c\cap M^c$. We refer to $L^c\cap M^c$ as the set of {\em active indices}  for $\cV_{L,M}$, and thus
$$
{\rm dim}(\cV_{L,M}) = 2^{|L^c\cap M^c|}\ .
$$
If $L$ and $M$ are complements of one another, then $L^c\cap M^c = L\cap M = \emptyset$, and hence there are no active indices. In this case $\cV_{LM}$ is one dimensional and 
$\cD_P^\sharp(|{\boldsymbol \varPhi}_L\rangle\langle {\boldsymbol \varPhi}_M|) = -|{\boldsymbol \varPhi}_L\rangle\langle {\boldsymbol \varPhi}_M|$.  

\begin{lem}\label{QUANSECLEM} For any disjoint pair $(L,M)$ such that $L\neq \emptyset$ and $M\neq\emptyset$, the restriction of $\cD_P^\sharp$ to $\cV_{L,M}$ is strictly negative and in fact, every eigenvalue $\lambda$ of $\cD_P^\sharp$ corresponding to an eigenvector in $\cV_{L,M}$ satisfies
\begin{equation}\label{QUANSECLEM1} 
\lambda \leq -\sum_{\ell\in L\cup M} s_\ell^2\ .
\end{equation}
\end{lem}

\begin{proof} Suppose first that $M= L^c$ so that the set of active indices is empty. Then as noted above $\cV_{L,M}$ is spanned by $|{\boldsymbol \varPhi}_L\rangle\langle {\boldsymbol \varPhi}_M|$ and 
$\cD_P^\sharp |{\boldsymbol \varPhi}_L\rangle\langle {\boldsymbol \varPhi}_M| = - |{\boldsymbol \varPhi}_L\rangle\langle {\boldsymbol \varPhi}_M|$ which is equivalent to \eqref{QUANSECLEM1} in this case since since for $M = L^c$, 
$\sum_{\ell\in L\cup M} s_\ell^2 =1$.

In the rest of the proof we assume $M\neq L^c$.  Order the set of basis vectors $\{|{\boldsymbol \varPhi}_{L\cup K}\rangle\langle {\boldsymbol \varPhi}_{M\cup K}|\ :\  \subseteq L^c\cap M^c\}$ in some manner, to obtian an ordered basis, and then let $\left[D_{L,M}\right]$
denote the matrix representing $\cD_P^\sharp$ restricted to $\cV_{L,M}$ for this basis. Note that $\left[D_{L,M}\right]$ is a real symmetric matrix.  By \eqref{DAVIESACT}, the diagonal part of 
$\left[D_{L,M}\right]$ is simply minus the $2^{|L^c\cap M^c|}\times 2^{|L^c\cap M^c|}$ identity matrix, $-\one$.  Let  $\left[E_{L,M}\right] = \left[D_{L,M}\right]+\one$. Then for any vector
$\bv\in \C^{2^{|L^c\cap M^c|}}$, 
\begin{equation}\label{SGPR1}
\langle \bv, \left[D_{L,M}\right] \bv\rangle = -|\bv|^2 + \langle \bv, \left[E_{L,M}\right] \bv\rangle\ .
\end{equation}
Let $\widetilde \bv$ and $\left[\widetilde{E}_{L,M}\right]$ be obtained from $\bv$ and $\left[E_{L,M}\right]$ be replacing each entry with its absolute value. Then 
\begin{equation}\label{SGPR2}
\langle \bv, \left[E_{L,M}\right] \bv\rangle \leq \langle \widetilde \bv, \left[\widetilde{E}_{L,M}\right] \widetilde \bv\rangle
\end{equation}

By \eqref{DAVIESACT}, the sum of the entries in each column of $\left[\widetilde{E}_{L,M}\right]$ is $\sum_{\ell\in L^c\cap M^c}s_\ell^2$.   If $L\neq \emptyset$ and 
$M\neq \emptyset$, then $L^c\cap M^c \neq \{1,\dots,N-2\}$ and hence $0 < \sum_{\ell\in L^c\cap M^c}s_\ell^2 < 1$, where the first inequality is valid because we have excluded the 
trivial cases in which $M = L^c$.  Therefore, the column sums of ${\displaystyle \frac{1}{\sum_{\ell\in L^c\cap M^c}s_\ell^2} \left[\widetilde{E}_{L,M}\right]}$ are all one, 
and since this matrix is symmetric, the same is true of the row sums. Therefore it is doubly stochastic, and by Birkhoff's Theorem \cite{B46} it  is a convex combination of 
permutations matrices, and in particular, is a contraction. Therefore
\begin{equation}\label{SGPR3}
\langle\widetilde \bv, \left[\widetilde{E}_{L,M}\right] \widetilde \bv\rangle  \leq \left(\sum_{\ell\in L^c\cap M^c}s_\ell^2\right)|\widetilde \bv|^2 = 
\left(\sum_{\ell\in L^c\cap M^c}s_\ell^2\right)| \bv|^2\ .
\end{equation}
Combining \eqref{SGPR1},  \eqref{SGPR2} and \eqref{SGPR3} yields 
$$
\langle \bv, \left[D_{L,M}\right] \bv\rangle \leq -\left(1 - \sum_{\ell\in L^c\cap M^c}s_\ell^2\right)|\bv|^2
$$
\end{proof}

\begin{rem}\label{SHARPREM} The inequality in \eqref{SGPR3} is an equality for the constant vector $\bv = (1,\dots,1)$.  Next, consider the case in which $L=\emptyset$ and $M = \{N-2\}$. 
Then for all $\ell$, $n(L,\ell) + n(M,\ell) = 0$ and therefore by part {\it (5)} of Lemma~\ref{EQUIVPROPS},
 $(-1)^{n(L',\ell)+(M',\ell)} =1$ for all $(L',M')\sim (L,M)$. Thus, in this sector the phases in \eqref{DAVIESACT} are all trivial, so that that $\left[E_{L,M}\right] $ = 
 $\left[\widetilde{E}_{L,M}\right] $.  Therefore there is also equality in \eqref{SGPR3} for $\bv = (1,\dots,1)$.   Therefore, in this sector the largest (least negative) eigenvalue of 
 $\cD_P^\sharp$ is exactly 
 $$
 \lambda  = -s_{N-2}^2 = -\frac{2}{N-1}\sin^2\left(\frac{\pi}{N-1}\right)\ .
 $$
 Then since $\sum_{\ell\in L\cup M} s_\ell^2 \geq s_{N-2}^2$ whenever $L\cup M \neq \emptyset$,  the exact spectral gap of $\cD_P^\sharp$ is the minimum of 
 ${\displaystyle \frac{2}{N-1}\sin^2\left(\frac{\pi}{N-1}\right)}$ and the exact spectral gap of $\cD_P^\sharp$ restricted to $\cV_{\emptyset,\emptyset}$. to which we now turn. 
\end{rem}

\begin{lem}\label{CLSUBSPLEM} The eigenvalues of the restriction of $\cD_P^\sharp$ to $\cV_{\emptyset,\emptyset}$ are precisely the mumbers
$$
-2 \left(\sum_{\ell \in K} s^2_\ell \right) 
$$
for $K \subseteq 2^\Gamma$.  Hence the spectral gap in this sector is precisely
$$
\frac{4}{N-1}\sin^2\left(\frac{\pi}{N-1}\right)\ .
$$
\end{lem}

The space $\cV_{\emptyset,\emptyset}$ is spanned by 
$$
\{ \  |{\boldsymbol \varPhi}_K\rangle\langle {\boldsymbol \varPhi}_K|\ :\  K \subseteq \{1,\dots,N-2\}\ \}\ .
$$
These operators all commute with one another, and thus $\cV_{\emptyset,\emptyset}$ is not only a subspace of $\cL(\cH_B)$; it is a commutative  von Neumann subalgebra of $\cL(\cH_B)$. 

Let $2^\Gamma$ denote the set of all subsets of $\Gamma$. Every $F \in V_{\emptyset,\emptyset}$ can be written as 
$$
F = \sum_{K\in 2^\gamma} f(K) |{\boldsymbol \varPhi}_K\rangle\langle {\boldsymbol \varPhi}_K|
$$
for some  complex valued function  $f$ on $2^\Gamma$.  Since for every $K$ and $\ell$, $(-1)^{n(K,\ell) + n(K,\ell)} =1$, we have that 
\begin{eqnarray*}
\cD_P^\sharp F &=& \sum_{K\in 2^\gamma} f(K)\left(  -|{\boldsymbol \varPhi}_K\rangle\langle {\boldsymbol \varPhi}_K|  + \sum_{\ell\in K} s_\ell^2 |{\boldsymbol \varPhi}_{K\backslash\{\ell\}} \rangle\langle {\boldsymbol \varPhi}_{K\backslash\{\ell\}} |+  
\sum_{\ell\in K^c} s_\ell^2 |{\boldsymbol \varPhi}_{K\cup\{\ell\}} \rangle\langle {\boldsymbol \varPhi}_{K\cup\{\ell\}} | \right)\\
&=& \sum_{M\in 2^\gamma} \left( -f(M) + \sum_{\ell\notin M}s_\ell^2 f(M\cup \{\ell\}) + \sum_{\ell\in M}s_\ell^2 f(M\backslash \{\ell\})\right) |{\boldsymbol \varPhi}_M\rangle\langle {\boldsymbol \varPhi}_M)\ .
\end{eqnarray*}

Define the operator $\scD$ acting on $\cC(2^\gamma)$, the space of complex valued functions $f$  on $2^\gamma$ by
\begin{equation}\label{KCGEN1}
\scD f(K) :=  -f(K) + \sum_{\ell\notin K}s_\ell^2 f(K\cup \{\ell\}) + \sum_{\ell\in K}s_\ell^2 f(K\backslash \{\ell\})\ .
\end{equation}
Then $\scD$ is the generator of a reversible continuous time Markov chain on $2^\gamma$. In fact, it is simply an edge-weighted random walk on the Boolean cube $\{0,1\}^{N-2}$. Indeed, we may identify $2^\gamma$ with $\{0,1\}^{N-2}$ by identifying ${\boldsymbol \alpha} \in \{0,1\|^{N-2}$ with $K_{\boldsymbol \alpha}\in 2^\gamma$ where 
$K_{\boldsymbol \alpha}\in 2^\gamma = \{ j\ :\ \alpha_j = 1\}$. 

For $\ell\in \{1,\dots,N-2\}$ and $K\in 2^\gamma$ define 
\begin{equation}\label{NEIGHBORDEF}
K^{(\ell)} = \begin{cases} K \backslash\{\ell\} & \ell\in K \\ K \cup \{\ell\} & \ell \notin K\end{cases}\ . 
\end{equation}

For $\ell\in \{1,\dots,N-2\}$, define the operator $\cC^{(\ell)}$ on $\cC(2^\gamma)$ by
$$
\cC^{(\ell)} f(K) = f(K^{(\ell)} )\ .
$$
Thinking in terms of the Boolean cube, $cC^{(\ell)}$ changes the $\ell^{{\rm th}}$ coordinate to its opposite. 

Then another way to express the action of $\scD$ is: 
\begin{equation}\label{KCGEN1S}
\scD f  =  \sum_{\ell =1}^{N-2} s^2_\ell ( \cC^{(\ell)} f - f) =   \sum_{\ell =1}^{N-2} s^2_\ell  \cC^{(\ell)} f  - f\ .
\end{equation}
Since $(K^{(\ell)})^{(\ell)} = K$,  $(\cC^{(\ell)})^2 = 1$, and $\cC^{(\ell)}$ is self-adjoint on $L^2(2^\gamma,\mu)$ where $\mu$ is the uniform probability  measure on $2^\gamma$.

The continuous time Markov chain generated by $\cD$ then has a Poisson jump clock running at rate $1$. When the jump time arrives, $\ell$ is selected from $\{1,\dots,N-2\}$ with probability $s_\ell^2$, and then the state $K$ prior to the jump is updated to $K^{(\ell)}$. Then the process starts afresh. 

Evidently, the operators $\cC^{(\ell)}$ all commute with one another, and hence they may be simultaneously diagonalized. The product structure of the Boolean cube makes this simple to do explicitly. For each $m\in \{1,\dots,N-2\}$ define the function $f_m$ on $2^\gamma$ by
$$
f_m(K) = \begin{cases} \phantom{-}1 & m \in K\\ -1 & m \notin K\end{cases}\ .
$$
Evidently, $\cC^{(\ell)}f_m = f_m$ is $\ell\neq$ and $\cC^{(\ell)}f_\ell  = -f_\ell$.  For any $K\in 2^\gamma$, define 
$$
f_{K} := \prod_{k\in K} f_k\ , 
$$
where the empty product is interpreted as $1$. That is, $f_\emptyset = 1$. 
It is easy to see that $\left\{f_K\ : K\in 2^\gamma\right \}$ is an orthonormal basis of $L^2(2^\gamma,\mu)$ and that 
$$
 \sum_{\ell =1}^{N-2} s^2_\ell  \cC^{(\ell)} f_K  =  \left(\sum_{\ell \notin K} s^2_\ell \right) f_K -\left(\sum_{\ell \in K} s^2_\ell \right) f_K
$$
Therefore,
$$
\scD f_K = -2\left(\sum_{\ell \in K} s^2_\ell \right) f_K\ .
$$

\begin{proof}[Proof of Theorem~\ref{ZLSG}] This is an immediate consequence of Lemma~\ref{QUANSECLEM}, Remark~\ref{SHARPREM} and Lemma~\ref{CLSUBSPLEM}.
\end{proof}

\section{Positivity and the spectral gap of $\cL_\gamma$}

In this section we present an alternate approach to proving that $\cL_\gamma$ has a spectral gap and a unique steady state. This approach requires the existence of a strictly positive steady state, and it therefore applies to the model considered here only when 3 does not divide $N+1$.  However, these consideration may be useful in other models to which the second quantization methods used to prove Theorem~\ref{SPCREDUCTHMINT}  do not apply.   The results in this section provide the means to leverage computations in the Zeno limit to draw conclusions about the generator for all values of the coupling constant $\gamma$. 

As is well known, every completely positive trace preserving map acting is a contraction in the trace norm; see e.g. \cite{C25}. In particular, $\{e^{t\cL_\gamma}\}_{t\geq 0}$ is a 
contraction semigroup with respect to the trace norm.  Just as for contraction semigroups in $\C^N$ with respect to the Euclidean norm, this implies that all of the eigenvalues of 
$\cL_\gamma$ have a non-positive real part.  If there are no non-zero purely imaginary eigenvalues, then every non-zero $\lambda\in \sigma(\cL_\gamma)$, the set of all 
eigenvalues of $\cL_\gamma$, has a strictly negative real part.  We define the spectral gap of $\cL_\gamma$, $a_{\cL_\gamma}$, by 
\begin{equation}\label{LGAMSPECGAP}
a_{\cL_\gamma} := \min\{ -\Re(\lambda)\ , \lambda \neq 0\ , \lambda\in \sigma(\cL_\gamma)\ \}\ .
\end{equation}

By what we have explained just above, $a_{\cL_\gamma}$ is strictly positive if $\cL_\gamma$ has no non-zero purely imaginary eigenvalues, and the converse is obvious. We now prove a general 
result concerning the non-existence of such eigenvalues, and then apply it to $\cL_\gamma$. 

\begin{thm}\label{IMEIGNO} Let $\cL$ be a Lindblad generator acting on operators on some finite dimensional Hilbert space given by
$$
\cL(\rho) = -i[K,\rho] + \sum_{j=1}^n (2 L_j^\dagger \rho L_j - L_jL_j^\dagger \rho - \rho L_jL_j^\dagger )\ 
$$
for some self-adjoint $K$ and some set $\{L_1,\dots,L_n\}$ of jump operators. Suppose that there is some faithful invariant state $\rho$. That is, the density matrix of 
$\rho$ is strictly positive and $\cL\rho =0$.  Then $\cL$ has a non-zero purely imaginary eigenvalue $\lambda$ if and only if there is a non-zero operator $X$ satisfying 
$i[K,X] = \lambda X$ and $[L_j,X] = [L^\dagger_j,X] = 0$ for $j=1,\dots,n$. 
\end{thm}

\begin{proof} The spectrum of $\cL^\dagger$ is the complex conjugate of the spectrum of $\cL$, so that $\cL$ has a  non-zero purely imaginary eigenvalue if and only if $\cL^\dagger$ does. 
Note that for any operator $X$. 
\begin{equation}\label{DUGENA}
\cL^\dagger(X) = i[K,X] + \sum_{j=1}^n (2 L_j X L_j^\dagger  - L_jL_j^\dagger X - X L_jL_j^\dagger )\ .
\end{equation}
If for some non-zero purely imaginary $\lambda$ there is a non-zero operator $X$ such that
$i[K,X] = \lambda X$ and   $[L_j,X] = [L_j^\dagger,X] = 0$ for $j=1,\dots,n$, then $\cL^\dagger(X) = \lambda X$, so that $\lambda$ is an eigenvalue of $\cL$. 

On the other hand, suppose that $\lambda$ is a  purely imaginary eigenvalue of $\cL$. Let $X$ be non-zero and such that $\cL(X) = \lambda X$. Then by a direct calculation using \eqref{DUGENA},
\begin{equation}\label{DUGENA1}
\cL^\dagger(X^\dagger X) - X^\dagger\cL^\dagger(X) - \cL^\dagger(X^\dagger)X  = 2\sum_{j=1}^n\left([L_j,X]^\dagger [L_j,X]\right)\ .
\end{equation}
Then since for all $Z$, $\cL^\dagger(Z^\dagger) = (\cL^\dagger(Z))^\dagger$, $\cL^\dagger(X^\dagger) = \overline{\lambda}X^\dagger = -\lambda X^\dagger$, and therefore,
\begin{equation*}
\cL^\dagger(X^\dagger X) - X^\dagger\cL^\dagger(X) - \cL^\dagger(X^\dagger)X = \cL^\dagger(X^\dagger X) - (\lambda + \overline{\lambda})X^\dagger X =  \cL(X^\dagger X) \ .
\end{equation*}
Altogether, 
\begin{equation*}
\cL^\dagger(X^\dagger X) =  2\sum_{j=1}^n\left([L_j,X]^\dagger [L_j,X]\right)\ .
\end{equation*}
Applying $\rho$ to both sides, since $\cL(\rho) =0$, $\rho(\cL^\dagger(X^\dagger X)) =0$, and hence
$$
0 = 2\sum_{j=1}^n \rho\left([L_j,X]^\dagger [L_j,X]\right)\ .
$$
Since $\rho$ is faithful, it follows that $[L_j,X] =0$ for all $j=1,\dots,n$. We have already observed the $i[K,X^\dagger] = \bar \lambda X^\dagger$, and hence applying the same argument with $X^\dagger$ in place of $X$, yields $[L_j,X^\dagger] =0$ for all $j=1,\dots,n$. Then taking adjoints, since $K$ is self-adjoint, $[L_j^\dagger,X] =0$ for all $j=1,\dots,n$. Now that we know that both
$[L_j,X] =0$ and $[L_j^\dagger,X] =0$ for all $j=1,\dots,n$, $\cL^\dagger(X) = i[K,X]$. By hypothesis, $\cL^\dagger(X) = \lambda X$, and hence $ i[K,X] = \lambda X$. 
\end{proof}

\begin{thm}\label{GAMDNM} Suppose $N+1$ is not divisible by $3$. Then if $\cL_\gamma$ has a strictly positive spectral gap for some $\gamma>0$, then it has a strictly positive spectral gap for all $\gamma>0$. 
\end{thm}

\begin{proof} By Theorem~\ref{UNIQGIGSS}, since $N+1$ is not divisible by $3$, $\bar\rho_\gamma$ is strictly positive for all $\gamma>0$. If for some $\gamma>0$, $\cL_\gamma$ has a strictly positive spectral gap, 
then by Theorem~\ref{IMEIGNO} there does not exist any non-zero operator $X$ on $\cH$ such that $i[\widehat{H},X] = \lambda$ for some non-zero purely imaginary $\lambda$ and such that
$[c_j,X] = [c_j^\dagger,X] =0$ for $j=1,2$.  However, this condition is independent of $\gamma$, and then by  Theorem~\ref{IMEIGNO}, $\cL_{\gamma'}$ cannot have any 
non-zero purely imaginary eigenvalues for any other $\gamma'$. 
\end{proof} 

By Theorem~\ref{ZLSG} the Zeno limit dissipator $\cD_P^\sharp$ has a strictly positive spectral gap. By the results of \cite{CHL26}, as explained in the introduction, $\cL_\gamma$ has a 
strictly positive spectral gap for all sufficiently large $\gamma$. By Theorem~\ref{SSSPOS}, $\cL_\gamma$ has a strictly positive steady sate for all $\gamma$ provided 3 does not divide $N+1$. 
Then  by Theorem~\ref{GAMDNM}, $\cL_\gamma$ has a strictly positive spectral gap for all $\gamma>0$ provide $N+1$ is not 
divisible by 3.  This argument show that at least qualitative information about the generators of boundary driven systems valid for all strengths of the coupling constant can be deduced from calculation made in the Zeno limit, at least when, as in this case, one can display a strictly positive steady state for all strengths of the coupling constant.

\appendix

\section{Gauge invariant gaussian states and their evolution}\label{GIGSTATESAPP}

Let $\cH$ be a Hilbert space of dimension $2^N$ on which a set of operators $\{a_1,\dots,a_N\}$ act and satisfy the CAR. 
It is well-known that the space $\cL(\cH)$ of all linear operators on $\cH$ is generated by these operators and their  adjoints \cite{D06}. 
More concretely, for $\ba := (\alpha_1,\dots,\alpha_N)\in \{0,1\}^N$ define $|\ba| = \sum_{j=1}^N \alpha_j$, and  for $\ba,\bb\in \{0,1\}^N$, define
\begin{equation}\label{BASISPOL}
A_{\ba,\bb} := (a_N^\dagger)^{\alpha_N} \cdots (a_1^\dagger) ^{\alpha_1} (a_1)^{\beta_1} \cdots (a_N)^{\beta_N}\ .
\end{equation}
 The $2^{2N}$ operators $A_{\ba,\bb}$, $\ba,\bb\in \{0,1\}^N$, are a basis of $\cL(\cH)$. 
It is also  easy to see directly from the CAR  that $A_{\ba,\bb}$ commutes with the number operator $\widehat{N}$ if and only if $|\ba| = |\bb|$.  Therefore, the set of such polynomials is a basis for the Araki-Wyss algebra $\cA_{AW}$, and hence 
  its dimension is 
\begin{equation}\label{DIMAW}
{\rm dim}(\cA_{AW}) = \sum_{n=0}^N \binom{N}{n}^2 = \binom{2N}{N} \sim \frac{1}{\sqrt{\pi N}}2^{2N}\ .
\end{equation}
For large $N$ this is a rather small fraction of the dimension of $\cL(\cH)$.  

 A state $\rho$ is a positive linear functional on $\cL(\cH)$ such that $\rho(\one) =1$.   
 Because the $A_{\ba,\bb}$ constitute  a basis, any state $\rho$ on $\cL(\cH)$ is completely specified by the moments
\begin{equation}\label{MOMENTS}
\rho(A_{\ba,\bb})\ , \quad \ba,\bb\in \{0,1\}^N\ .
\end{equation}

One basic example of a state is the {\em normalized trace} $\tau$ given by $\tau(X) = 2^{-N}\tr(X)$. To every state $\rho$ there corresponds a density matrix, also denoted $\rho$, such that $\rho(X) = \tau(\rho X)$ for all $X\in \cL(\cH)$.  This normalization of density matrices, in which $\tr(\rho)=2^N$,  is convenient in the fermionic setting.  The additional structure on $\cL(\cH)$ provided by the fermionic generators $\{a_1,\dots,a_N\}$ singles out a particular class of states:

\begin{defn}\label{GIGS} Let $\rho$ be a state, and let $Q(\rho)\in \cQ$ be its symbol, as in \eqref{COVRHODEF}. For ${\boldsymbol \alpha}, {\boldsymbol \beta}\in \{0,1\}^N$ with $|\ba| = |\bb| = m$ define $Q(\rho)^{(\ba,\bb)}$ to be the $m\times m$ minor of $Q(\rho)$ obtained by deleting all rows $j$ for which $\beta_j =0$ and all columns $k$ for which $\alpha_k =0$. 

Then $\rho$ is a  {\em gauge invariant gaussian} (GIG) state if and only if  for all $\ba,\bb$,
\begin{equation}\label{GIGST}
\rho(A_{\ba,\bb}) = \begin{cases} \det(Q(\rho)^{(\ba,\bb)}) & |\ba| = |\bb| \\ 0 & |\ba| \neq |\bb|\end{cases}\ .
\end{equation}
The set of all $GIG$ states is denoted by ${\mathfrak S}_{GIG}$. 
\end{defn}

Because a state $\rho$ is completely determined by its moments, there can be at most one GIG state with symbol $Q\in \cQ$. By definition, GIG states are even. 
As noted in the introduction, the gauge invariance referenced in the name is that  the density matrix of any GIG state commutes with the number operator 
$\widehat{N} := \sum_{j=1}^N a_j^\dagger a_j$ which generates the gauge group.

There are many characteristic properties of GIG states that can be taken as alternate but equivalent definitions, and in the introduction we have defined GIG states using another. 
GIG states are precisely the closure of states with density matrices of the form 
\begin{equation}\label{KGAUS}
\rho := \frac{1}{Z} e^{-\widehat{K}} \,
\end{equation}
where $Z$ is the normalization constant and $\widehat{K}$ is a quadratic Hamiltonian as in \eqref{QUADHAM}.  Simple computations using the CAR show that \eqref{KGAUS}
 defines a GIG state $\rho$  with symbol 
\begin{equation}\label{KGAUS2}
Q(\rho) = \frac{e^{-K}}{1 + e^{-K}}\ .
\end{equation}
The fact that with $\rho$ defined in terms of $K$ by \eqref{KGAUS} has moments specified by \eqref{GIGST} with $Q = Q(\rho)$ given by \eqref{KGAUS2} follows from Wick's Theorem for 
fermionic systems; it is not difficult to deduce this directly from the CAR; see for example \cite{D06}.

As noted in the introduction, the symbol matrix  $Q(\rho)$ defined in \eqref{COVRHODEF} has the property that $Q(\rho) \in \cQ$, with $\cQ$ defined in \eqref{QDEFN}.
There is a one-to-one correspondence between symbol matrices $Q\in \cQ$ and GIG states $\rho$ on $\cL(\cH)$.  We have already noted that there can be at most one state $\rho$ such that $\rho$ satisfies  \eqref{GIGST}  for this matrix $Q$. Conversely, given $Q\in \cQ$, let
\begin{equation}\label{SPECDEC}
Q = \sum_{j=1}^N \mu_j| {\boldsymbol \varphi}_j\rangle \langle {\boldsymbol \varphi}_j|
\end{equation}
be a spectral decomposition of $Q$. For any ${\boldsymbol \varphi} = (\varphi_1,\dots,\varphi_N)\in \C^N$, define the operator $\widehat{{\boldsymbol \varphi}}$ on $\cH$ by
\begin{equation}\label{SQ1}
\widehat{{\boldsymbol \varphi} } = \left(\sum_{k=1}^N \varphi_k a_k^\dagger\right)^\dagger\ .
\end{equation}

It is easy to check using the CAR that for any orthonormal basis $\{{\boldsymbol \psi}_1 , \dots, {\boldsymbol \psi}_N\}$ of $\C^N$,  the operators 
$\{\widehat{{\boldsymbol \psi}}_1 , \dots, \widehat{{\boldsymbol \psi}}_N\}$ of $\C^N$ satisfy the CAR.  With this definition, the map ${\boldsymbol \varphi} \mapsto \widehat{{\boldsymbol \varphi} }$ is conjugate linear, while the map 
${\boldsymbol \varphi} \mapsto \widehat{{\boldsymbol \varphi} }^\dagger$ is linear. One of the two must be conjugate linear. This choice is standard, but not universal. We follow \cite{AW64}. 
Then for any self-adjoint $N\times N$ matrix $K$, and any ${\boldsymbol \varphi}\in \C^N$,  and all real $t$,
\begin{equation}\label{SQ2}
e^{-i t\widehat{K} }\widehat{{\boldsymbol \varphi}} e^{i t\widehat{K} } = \widehat{e^{-t iK}{\boldsymbol \varphi}}\ ,
\end{equation}
where $\widehat{K}$ is given by \eqref{QUADHAM}, as is well-known and readily verified  with a simple differentiation argument and the CAR.  As a special case, for each $j$,
$e^{-it\widehat{N}}a_j e^{it\widehat{N}} =e^{-it}a_j$ which is why $\widehat{N}$ is referred to as the generator of the gauge group. 

Starting from \eqref{SPECDEC}, define
\begin{equation}\label{RHOQ}
\rho_Q := \prod_{j=1}^N  2\left((1-\mu_j)\widehat{{\boldsymbol \varphi}}_j \widehat{{\boldsymbol \varphi}}_j^\dagger + \mu_j \widehat{{\boldsymbol \varphi}}_j^\dagger
\widehat{{\boldsymbol \varphi}}_j \right)\ .
\end{equation}
Note that all of the factors in \eqref{RHOQ} commute and hence the product can be taken in any order. Simple computations show that $\rho_Q$ satisfies \eqref{GIGST} and hence is the unique GIG state with symbol $Q$.   It can be written in the form \eqref{KGAUS} if and only if $0 < Q < \one$, but evidently every state in ${\mathfrak S}_{GIG}$ is a limit of such states.

Thus, diagonalization \eqref{SPECDEC} of $Q$ yields a diagonalization of $\rho_Q$, and the orthonormal bases of $\cH$  arising this way will be useful in what follows. The nullspace of $\widehat{N}$ is one dimensional; let ${\boldsymbol \varOmega}$, the {\em vacuum vector}, be any unit vector spanning it.  This is the unique, up to a phase,  unit vector that is annihilated by $a_j$ for all $j$, and hence by $\widehat {\boldsymbol \varphi_j}$ for all $j$. To simplify the notation in the next paragraphs, define
$$
\tilde a_j := \widehat {\boldsymbol \varphi_j}\ ,\quad j=1,\dots,N\ .
$$
For $K\subset \{1,\dots,N-2\}$, define ${\boldsymbol \alpha}_K \in \{0,1\}^{N}$ by 
\begin{equation}\label{ALPHAKDEF}
({\boldsymbol \alpha}_K )_j = \begin{cases} 1& j\in K \\ 0 &j\notin K\end{cases}\ .
\end{equation}
Then define
\begin{equation}\label{PHIKDEF}
{\boldsymbol \varPhi}_K := \prod_{j=1}^{N} (\tilde a_j^\dagger)^{({\boldsymbol \alpha}_K )_j} {\boldsymbol \varOmega}\ ,
\end{equation}
where the terms are arranged so that the indices increase form left to right.  

The vacuum in the Jordan-Wigner construction is given by
$$
{\boldsymbol \varOmega} = 
\left(\begin{smallmatrix}  0\\  1\end{smallmatrix}\right)\otimes \cdots \otimes  \left(\begin{smallmatrix}  0\\  1\end{smallmatrix}\right) \in \cH\ ,
$$
since for all $j$,  $a_j\Omega =0$ and $\tilde a_j \Omega =0$, and hence there is  no need to specify left or right with regard to the vacuum.

Then $\{{\boldsymbol \varPhi}_K \ : K\in \{1,\dots,N\}\}$ is an orthonormal basis of $\cH$. This much is true no matter how the indices are ordered in \eqref{PHIKDEF}, but the specified ordering is convenient for keeping track of sign that arise in the matrix representation of the creation and annihilation operators in this basis. For any $K\subseteq\{1,\dots,N\}$ and any $1 \leq j \leq N$ define
\begin{equation}\label{NJKDEF}
n(K,j) := |\{ k\in K\ :\ k < j\}|
\end{equation}
where for any finite set $A$, $|A|$ denotes the cardinality of $A$.
By the definition, for any $K$ and $\ell$, 
\begin{equation}\label{PHASENM}
n(K,\ell) = n(K\cup\{\ell\},\ell) = n(K\backslash\{\ell\},\ell)\ .
\end{equation}
By the CAR and the choice of the order chosen in \eqref{PHIKDEF}. 
\begin{equation}\label{RLACT}
\tilde a_j {\boldsymbol \varPhi}_K = \begin{cases}  0 & k\notin K\\ (-1)^{n(K,j)} {\boldsymbol \varPhi}_{K\backslash \{\ell\}} & k\in K \end{cases} \qquad{\rm and}\qquad 
\tilde a_j^\dagger {\boldsymbol \varPhi}_K = \begin{cases}  0 & k\in K\\ (-1)^{n(K,j)} {\boldsymbol \varPhi}_{K\cup \{\ell\}} & k\notin K \end{cases} 
\end{equation}
By \eqref{PHASENM} and \eqref{RLACT},
\begin{equation}\label{SQCQUANZ}
\tilde a^\dagger_j \tilde a_j  {\boldsymbol \varPhi}_K = \begin{cases} {\boldsymbol \varPhi}_K & j\in K\\ 0 & j\notin K\end{cases}
\end{equation}

In the present notation, \eqref{RHOQ} can be written as
\begin{equation}\label{RHOQVAR}
\rho_Q = 2^N\sum_{ K\subseteq \{1,\dots,N\}} \Lambda_K  \left( \prod_{j\in K} \tilde a_j^\dagger \tilde a_j \right) \left(\prod_{j\notin K}\tilde a_j \tilde a_j^\dagger \right)\quad{\rm where}\quad 
\Lambda_K := \left( \prod_{j\in K} \mu_j \right) \left(\prod_{j\notin K}(1-\mu_j)\right)\ .
\end{equation}
It follows that  for all $K \subset \{1,\dots,N\}$ 
$$
\rho_Q {\boldsymbol \varPhi}_K  = 2^N \Lambda_K {\boldsymbol \varPhi}_K  \quad{\rm and \ hence}\quad \rho_Q(|{\boldsymbol \varPhi}_K \rangle \langle {\boldsymbol \varPhi}_K |) = \Lambda_K \ . 
$$

We now turn quantum evolution equations that map ${\mathfrak S}_{GIG}$ into itself, starting with coherent evolutions. 
It  follows from \eqref{SPECDEC}, \eqref{SQ2} and \eqref{RHOQ} that $e^{-i t\widehat{K} } \rho_Q e^{-i t\widehat{K} } = \rho_{e^{-itK}Qe^{itK}}$, or equivalently
\begin{equation}\label{RHOQ2}
Q(e^{-i t\widehat{K} } \rho_Q e^{i t\widehat{K} }) = e^{-itK}Qe^{itK}\ . 
\end{equation}
Alternatively, it follows directly from \eqref{QUADHAMCOM} that
 \begin{equation}\label{QUADHAMCOMAPP}
e^{-it \widehat{K_1}}\widehat{K_2} e^{it \widehat{K_1}}= \widehat{e^{-it K_1}K_2 e^{-it K_1}}\ ,
\end{equation}
and then \eqref{RHOQ2} follows from \eqref{KGAUS} and \eqref{KGAUS2}.
Thus, coherent evolutions generated by quadratic Hamiltonians map ${\mathfrak S}_{GIG}$ into itself.


Now let $\cL$ be any Lindblad generator acting on 
$\cL(\cH)$ such that for all $t>0$, $e^{t\cL}$   maps ${\mathfrak S}_{GIG}$ into itself.   
Because, the complex linear span of ${\mathfrak S}_{GIG}$ is all of  $\cA_{AW}$, the action of $e^{t\cL}$ on $\cA_{AW}$ is completely determined by its action 
${\mathfrak S}_{GIG}$, and thus by the symbol semigroup $\{\Gamma_{\cL,t}\}_{t\geq 0}$ defined in \eqref{GAMMTDEF}. 

For such a Lindblad generator $\cL$,  the symbol semigroup $\Gamma_{\cL,t}$ has a particular form involving a {\em contraction semigroup} on $\C^N$.  
An $N\times N$ matrix $C$ is a {\em contraction semigroup generator} in case for all $t\geq 0$,
$\|e^{tC}\| \leq 1$.  Differentiating $\|e^{tC}{\boldsymbol \varphi}\|^2$, it is easy to see that $C$ is a contraction semigroup generator if and only if
\begin{equation}\label{COSGGEN}
C + C^\dagger \leq 0\ .
\end{equation}
Note that there is equality in \eqref{COSGGEN} if and only if $C$ has the form $C = iK$, $K$ self-adjoint. 

It is known \cite[Theorem 4.3]{C26} that when $\cL$ is a Lindblad generator such that for all $t\geq 0$, $e^{t\cL}$  maps ${\mathfrak S}_{GIG}$ into itself, there is a contraction semigroup generator $C$ and an $N\times N$ matrix $A$  satisfying
\begin{equation}\label{COSGGEN2}
0 \leq A \leq -(C + C^\dagger)\ 
\end{equation}
such that for all $Q\in \cQ$, 
\begin{equation}\label{SYMMAPFORMU}
\Gamma_{\cL,t}(Q) = \int_0^t e^{sC} A e^{sC^\dagger} {\rm d}s + e^{tC}Q e^{tC^\dagger}\ .
\end{equation}
Conversely, given any such pair $(A,C)$ there is a unique semigroup of trace preserving completely positive maps on $\cA_{AW}$ that maps  ${\mathfrak S}_{GIG}$ into itself and under 
which the symbols of GIG states evolve according to ${\displaystyle Q \mapsto \int_0^t e^{sC} A e^{sC^\dagger} {\rm d}s + e^{tC}Q e^{tC^\dagger}}$.

It is for this reason that such a Lindblad generaor $\cL$ always has at least one steady state in ${\mathfrak S}_{GIG}$, namely $\lim_{t\to\infty}e^{t\cL}(\omega)$, where $\omega$ is the vacuum state, as in the particular case discussed in the introduction.

Now consider any set $\{c_1,\dots,c_N\}$ of fermion annihilators acting on $\cH$. Let $\widehat{N} = \sum_{j=1}^N c_j^\dagger c_j$ be the number operator, and define
\begin{equation}\label{WUNDEF}
W := e^{i\pi \widehat{N}}\ .
\end{equation}
Then $W$ is a self-adjoint unitary, and as a special case of \eqref{SQ2},   $Wc_jW = - c_j$ for each $j$, or equivalently,
\begin{equation}\label{WUNDEF2}
Wc_j = - c_jW  \quad{\rm for}\quad j=1,\dots, N\ .
\end{equation}
Define $\{\tilde c_1,\dots, \tilde c_N\}$ by
\begin{equation}\label{TWINSET}
\tilde c_j = Wc_j\ ,\quad j= 1,\dots,N\ . 
\end{equation}
One readily checks that  $\{\tilde c_1,\dots, \tilde c_N\}$ is another set of fermion annihilators acting on $\cH$. Moreover, for each $j$, $\tilde c_j^\dagger \tilde c_j = c_j^\dagger c_j$, and hence the number operator for the two sets of annihilators is the same, and hence so is the unitary $W$ that relates them.   In particular, \eqref{WUNDEF2} remains valid when $c_j$ is replaced by 
$\tilde c_j$. 

In the Jordan-Wigner construction, since $a_j^\dagger a_j  = \tilde a_j^\dagger \tilde a_j = (\left[\begin{smallmatrix} 1 & 0\\ 0 & 0\end{smallmatrix}\right])_j$, and hence  $e^{i\pi a_j^\dagger a_j} = 
e^{i\pi \tilde a_j^\dagger \tilde a_j} = ((-\sigma_z))_j$ so that 
\begin{equation}\label{PRINAUT1}
W = \prod_{j=1}^N(-\sigma_z)_j = (-\sigma_z)\otimes \cdots \otimes (-\sigma_z)\ ,
\end{equation}
and then one can see $\tilde a_j = W a_j$ directly from the definitions \eqref{ZJDEF} and \eqref{ZJDEF}. Thus the left and right Jordan-Wigner sets of annihilators are examples of  the conjugal sets we have just introduced. 

Define a super-operator ${\mathcal S}$ on $\cL(\cH)$ by
\begin{equation*}
{\mathcal S}(X) = WXW\ .
\end{equation*}
While ${\mathcal S}$ depends on the set of fermionic annihilators that have ben used to define the number operator, ${\mathcal S}$ is the same for both $\{c_1,\dots,c_N\}$ and 
$\{\tilde c_1,\dots, \tilde c_N\}$ by the remarks made just above. If $A_{\ba,\bb}$ denotes the monomial defined by \eqref{BASISPOL} with either the $c_j$'s or $\tilde c_j$'s in place of the $a_j$'s, 
then since $W$ is a self-adjoint unitary, so that $W^2 =\one$,  \eqref{WUNDEF2} yields
\begin{equation*}
{\mathcal S}(A_{\ba,\bb}) = (-1)^{|\ba|+|\bb|}A_{\ba,bb}\ .
\end{equation*}
The $1$-eigenspace of ${\mathcal S}$ is called the {\em even subspace}, and it is spanned by the $A_{\ba,\bb}$ such that $|\ba|+|\bb|$ is even. 
The $-1$-eigenspace of ${\mathcal S}$ is called the {\em odd subspace}, and it is spanned by the $A_{\ba,\bb}$ such that $|\ba|+|\bb|$ is odd.  Evidently, $\cL(\cH)$ is the direct sum of the even and odd subspaces.

Now let $\cL$ be any Lindblad generator that can be expressed purely in terms a set of jump operators $\{L_1,\dots,L_M\}$,
$$
\cL(\rho) = \sum_{k=1}^M (2 L_k^\dagger \rho L_k  - L_kL_k^\dagger \rho - \rho L_kL_k^\dagger)\ .
$$
Define $\widetilde{L}_k = W L_k$, $k=1,\dots,N$, and define another Lindblad generator $\widetilde{\cL}$ by
$$
\widetilde{\cL}(\rho) = \sum_{k=1}^M (2 \widetilde{L}_k^\dagger \rho \widetilde{L}_k  - \widetilde{L}_k\widetilde{L}_k^\dagger \rho - 
\rho \widetilde{L}_k\widetilde{L}_k^\dagger) = 
\sum_{k=1}^M (2 L_k^\dagger W\rho W L_k  - L_kL_k^\dagger \rho - \rho L_kL_k^\dagger)\ .
$$
If $\rho\in {\mathfrak S}_{GIG}$, then $W\rho W = \rho$, and hence $\widetilde{\cL}(\rho) = \cL(\rho)$.  Therefore, for each $t>0$, $e^{t\widetilde{\cL}}$ and $e^{t\cL}$ have the same action on 
${\mathfrak S}_{GIG}$ and therefore the same symbol semigroups. That is, for all $t$, $\Gamma_{\widetilde{\cL},t} = \Gamma_{\cL,t}$.  However, they 
differ on in their action on all of $\cL(\cH)$. 

The dissipators $\cD$ studied here are all  examples of  fermionic Mehler dissipators, a class of  dissipators  for which there is a complete spectral theory.  The twin sets of fermion annihilators $\{c_1,\dots,c_N\}$ and $\{\tilde c_1,\dots, \tilde c_N\}$ play a fundamental role in this  spectral theory

\begin{defn}\label{FMDISS} A Lindblad dissipator $\cD$ acting on $\cL(\cH)$ is a  {fermionic Mehler dissipator}  in case for some set $\{c_1,\dots,c_N\}$ of fermionic  annihilators acting on $\cH$, and some set $\{r_1,\dots,r_N\}$ of non-negative numbers,
$$\cD = \sum_{j=1}^N r_j \cD_{j,\mu_j}$$
where for each $j$, 
\begin{equation}\label{MEHLERG1}
\cD_{j,\mu_j}(\rho) =  \mu_j\left(2 c_j^\dagger \rho  c_j -( c_j  c_j^\dagger\rho + \rho  c_j c_j^\dagger)\right)  + (1-\mu_j)\left(2 c_j \rho  c_j^\dagger -
( c_j^\dagger  c_j\rho + \rho c_j^\dagger c_j)\right)\ .
\end{equation}
 for some $0 \leq \mu_j \leq 1$. 
\end{defn}

The following lemma is the key to the explicit diagonalization of any fermionic Mehler dissipator. 

\begin{lem}\label{GENTWINCOM}
 For any $j\neq k$,
 \begin{equation}\label{GENTWINCOM1}
 [c_j,\tilde c_k] = [c_j,\tilde c_k^\dagger] =  [c^\dagger _j,\tilde c_k] = [c^\dagger_j,\tilde c_k^\dagger] = 0 \ .
 \end{equation}
\end{lem} 

\begin{proof}  By \eqref{TWINSET},  \eqref{WUNDEF2}, the CAR for $j\neq k$, and then \eqref{TWINSET} again,
$$
c_j\tilde c_k= c_j W c_k =  - W c_j c_k   = Wc_k c_j = \tilde c_k c_j\ .
$$
The other cases are similar.  
\end{proof}
The general $X\in \cL(\cH)$ can be written as a product $X = X_1X_2 \cdots X_N$ where each $X_j$ is in the algebra generated by $\tilde c_j$ and $\tilde c_j^\dagger$. 
That is, $X_j$ is a linear combination of $\one$, $\tilde c_j$, $\tilde c_j^\dagger$ and $\tilde c_j^\dagger \tilde c_j$.  By Lemma \eqref{GENTWINCOM}, for $j\neq k$, 
$[c_j X_k] = [c_j^\dagger,X_k]= 0$,
and hence
\begin{equation}\label{MEHLERG2}
\cD_{1,\mu_1}(X) = \big(\cD_{1,\mu_1}(X_1)\big) X_2 X_3 \cdots X_N
\end{equation}
and
\begin{equation}\label{MEHLERG3}
\cD_{2,\mu_1}(X) = X_1\big(\cD_{2,\mu_2}(X_2)\big)  X_3 \cdots X_N\ ,
\end{equation}
with the analogous formulas for each $\cD_{j,\mu_j}$, $j=3,\dots,N$.  

This gives us a very useful {\em separation of variables formula}. To diagonalize $\sum_{j=1}^N r_j\cD_{j,\mu_j}$ for any $r_1,\dots,r_N \geq 0$, we need only diagonalize each 
$\cD_{j,\mu_j}$ considered as an operator on the $4$ dimensional algebra generated by $\tilde c_j$ and $\tilde c_j^\dagger$, and this problem is  quite easy; a simple symmetry reduces it to a pair of two dimensional diagonalization problems.

\begin{lem}\label{WREDU} Let $\cD$ be a fermionic Mehler dissipator. Let $W$ be given by \eqref{WUNDEF} where the number operator for the set of fermionic annihilators associated to $\cD$.  Then for all $X\in \cL(\cH)$,
\begin{equation}\label{WREDU1}
W \cD(X)W = \cD(WXW)\ .
\end{equation}
\end{lem}

\begin{proof} It suffices to check this for each $\cD_{j,\mu_j}$, and then this is clear from  \eqref{WUNDEF2} and \eqref{MEHLERG1}.
\end{proof}

\begin{thm}\label{FMDIAG} The spectrum of $\cD_{j,\mu_j}$ considered as an operator on the algebra generated by $\tilde c_j$ and $\tilde c_j^\dagger$ is $\{0,-1,-2\}$ independent of $0 \leq \mu_j \leq 1$. 
The $0$-eigenspace is spanned by 
\begin{equation}\label{FMDIAG1}
Y_{j,0}:= 2(\mu_j\tilde c_j^\dagger \tilde c_j + (1-\mu_j)\tilde c_j \tilde c_j^\dagger)\ .
\end{equation}
Define 
\begin{equation}\label{FMDIAG2}
Y_{j,-1}:= c_j \ ,\quad Y_{j,1} := \tilde c_j^\dagger \quad{\rm and}\quad  Y_{j,2}:= \tilde c_j^\dagger \tilde c_j -\tilde c_j\tilde c_j^\dagger  \ .
\end{equation}
The $-1$-eigenspace is spanned by $Y_{j,-1}$ and $Y_{j,1}$ while the $-2$-eigenspace is spanned by  $Y_{j,2}$. 

For ${\boldsymbol \zeta}\in \{-1,0,1,2\}^N$, define 
\begin{equation}\label{FMDIAG4}
Y_{\boldsymbol \zeta}  := Y_{1,\zeta_1}\cdots Y_{N,\zeta_N} \ .
\end{equation}
Then $\{Y_{\boldsymbol \zeta} \ :\ {\boldsymbol \zeta} \in \{-1,0,1,2\}^N\}$ is a basis of $\cL(\cH)$ consisting of eigenvectors of $\cD = \sum_{j=1}^N r_j\cD_{j,\mu_j}$:
\begin{equation}\label{FMDIAG5}
\cD Y_{\boldsymbol \zeta}  := -\left(\sum_{j=1}^N r_j |\zeta_j|\right) \cD Y_{\boldsymbol \zeta} \ .
\end{equation} 
In particular, the nullspace is one dimensional and spanned by $Y_{\boldsymbol 0}$ if and only if $r_j>0$ for each $j=1,\dots,N$. 
\end{thm} 

\begin{proof} By Lemma~\ref{WREDU}, the even and odd subspaces of the algebra generated by $\tilde c_j$ and $\tilde c_j^\dagger$ are invariant under $\cD_{j,\mu_j}$ for all choices of $\mu_j$. 
The odd subspace of this algebra is spanned by $\tilde c_j$ and $\tilde c_j^\dagger$, and using the CAR and \eqref{WUNDEF2}, one readily computes
$$
\cD_{j,\mu_j}(\tilde c_j) = -\tilde c_j \quad{\rm and}\quad  \cD_{j,\mu_j}(\tilde c_j^\dagger) = -\tilde c_j^\dagger 
$$
independent of $\mu_j$. 
The even subspace is spanned by $\tilde c_j^\dagger \tilde c_j$ and $\tilde c_j\tilde c_j^\dagger $, which are the same as $c_j^\dagger c_j$ and $c_j c_j^\dagger$. Again using the CAR one readily computes
$\cD_{j,\mu_j}(\tilde c_j^\dagger \tilde c_j) = 2(1-\mu_j)(\tilde c_j\tilde c_j^\dagger - \tilde c_j^\dagger \tilde c_j) $ and 
$\cD_{j,\mu_j}(\tilde c_j\tilde c_j^\dagger ) = 2\mu_j(\tilde c_j^\dagger \tilde c_j - \tilde c_j\tilde c_j^\dagger )$.  Then since $\left[\begin{smallmatrix} \mu -1 & \phantom{-}\mu\\
1-\mu & -\mu\end{smallmatrix}\right]\left(\begin{smallmatrix} \mu\\ 1-\mu\end{smallmatrix}\right) = \left(\begin{smallmatrix} 0 \\ 0\end{smallmatrix}\right)$
and
$\left[\begin{smallmatrix} \mu -1 & \phantom{-}\mu\\
1-\mu & -\mu\end{smallmatrix}\right]\left(\begin{smallmatrix} \phantom{-}1\\ -1\end{smallmatrix}\right) = \left(\begin{smallmatrix} -1\\ \phantom{-}1\end{smallmatrix}\right)$
$$
\cD_{j,\mu_j}(\mu_j\tilde c_j^\dagger \tilde c_j + (1-\mu_j)\tilde c_j \tilde c_j^\dagger ) =0 \quad{\rm and}\quad  
\cD_{j,\mu_j}(\tilde c_j^\dagger \tilde c_j -\tilde c_j\tilde c_j^\dagger ) = -2(\tilde c_j^\dagger \tilde c_j -\tilde c_j\tilde c_j^\dagger )\ .
$$
This proves the first part of the theorem. By the CAR, $\{Y_{\boldsymbol \zeta} \ :\ {\boldsymbol \zeta} \in \{-1,0,1,2\}^N\}$ spans $\cL(\cH)$, and then since its cardinality is $2^{2N}$, the dimension of $\cL(\cH)$, it must also be linearly independent.  The rest of the second part follows from the separations of variables formulas \eqref{MEHLERG2}, \eqref{MEHLERG2} and their analogs for other $j=3,\dots, N$. 
\end{proof}

Note that $Y_{j,0} = 2(\mu_j\tilde c_j^\dagger \tilde c_j + (1-\mu_j)\tilde c_j \tilde c_j^\dagger)$ is normalized so that it is a GIG density matrix. Its symbol matrix is the diagonal matrix whose 
$j^{{\rm th}}$ diagonal entry is $\mu_j$ and whose other diagonal entries are $\frac12$. Likewise $Y_{\boldsymbol 0} = \prod_{j=1}^N Y_{j,\mu_j}$ is a GIG density matrix whose 
symbol matrix is the diagonal matrix such that for each $j$,  $\mu_j$ is in the  $j^{{\rm th}}$ diagonal place. 

\begin{rem}\label{DUGENSV} It is easy to see that the separation of variables formulas \eqref{MEHLERG2} and \eqref{MEHLERG3}, as well as their analogs for $j=3,\dots,N$, are also valid if 
$\cD$ is replaced by its adjoint $\cD^\dagger$. Likewise Lemma~\ref{WREDU} remains valid if $\cD$ is replaced by its adjoint $\cD^\dagger$. Therefore, one can easily write down a version of 
Theorem~\ref{FMDIAG} that provides the diagonalization of $\cD^\dagger$.  It can be seen that the set of eigenvectors produced in this way  is mutually orthogonal with respect to the inner product 
$\langle X,Z\rangle_{Y_{{\boldsymbol 0}}} := \tau(X^*Z Y_{{\boldsymbol 0}})$, which is the Gelfand-Naimark-Segal inner product with respect to the GIG  density matrix $Y_{{\boldsymbol 0}}$. 
The resulting basis of eigenvectors can be viewed as fermionic Hermite polynomials for this GIG density matrix. See \cite{C26} for more information.
\end{rem}

We close by showing that if the dissipator acts on only one fermionic degree of freedom, then unique steady state is tirvial; it is  simply a function of the number operator, and is in fact an infinite temperate equilibrium state at some chemical potential. 

\begin{thm}\label{ONESITE} For $1 \leq j_0 \leq N$, $0 \leq  \mu \leq 1$ and $\gamma > 0$ define $\cL_{j_0,\mu,\gamma}$ by
\begin{equation}\label{ONESITE1}  
\cL_{j_0,\mu,\gamma}(\rho) =  -i[\widehat{H},\rho] + \gamma \cD(\rho)\ .
\end{equation}
Then $\rho_{\mu\one}$, the GIG state whose symbol is $\mu\one$  is always a steady state of $\cL_{j_0,\mu,\gamma}$. It is the unique steady state if and only if $j_0$ and $N+1$ do not have 
any non-trivial common divisors, which is always the case for $j_0 =1$ and if $N$ is even for $j_0 =2$. 
\end{thm}

\begin{rem}\label{ONESITEREM} Taking the left Jordan-Wigner annihilators $\{a_1,\dots,a_N\}$ as the preferfed set of annihilators, $\rho_{\mu\one}$ is given by 
\begin{equation}\label{EQSS}
\rho_{\mu\one} := 2^N\prod_{j=1}^N (\mu a_j^\dagger a_j^{\phantom{\dagger}} + (1-\mu)a_j^{\phantom{\dagger}} a_j^\dagger)\ .
\end{equation}
(Using the right Jordan-Wigner annihilators $\{\tilde a_1,\dots,\tilde a_N\}$ yields the same density matrix).  For $0 < \mu < 1$, simple computations using the CAR show that
\begin{equation}\label{EQSS2}
\rho_{\mu\one} = 2^N (1-\mu)^N e^{\log(\frac{\mu}{1-\mu}) \widehat{N}}\ .
\end{equation}
Thus, $\rho_{\one \mu}$ is the infinite temperature Gibbs state with chemical potential $- \log(\frac{\mu}{1-\mu})$.  For $\mu= 0$ it is the vacuum state, and for $\mu =1$ it is the anti-vacuum state. 
\end{rem}

\begin{proof}[Proof of Theorem~\ref{ONESITE}] By the separation of variables formulas and Lemma~\ref{WREDU}, $\cD_{j_0,\mu}(\rho_\mu) =0$. 
Since $[\widehat{H},\widehat{N}] =0$, for $0 < \mu < 1$,  it follows from \eqref{EQSS2} $[\widehat{H},\rho_{\mu \one}] =0$, and by a limiting argument, this is true also for $\mu=0,1$. 
Therefore $\cL_{j_0,\mu,\gamma}(\rho_{\mu\one}) = 0$. 

The  steady state $\rho_{\mu\one}$ is  unique if the null-space of $\cL_{j_0,\mu,\gamma}$ is one dimensional.  Conversely, if $0 < \mu < 1$, so that $\rho_{\mu\one}$ is strictly positive, 
$\rho_{\mu\one}$ is the  unique steady state for $\cL_{j_0,\mu,\gamma}$ only in case the null-space of $\cL_{j_0,\mu,\gamma}$ is one dimensional, since if $X$ is any self-adjoint element of the null space that is not a multiple of $\rho_{\mu\one}$, for sufficiently small $t$, $\rho_{\mu\one} + t X >0$ and can be normalized to be a density matrix.  

We now claim that the null space of $\cL_{j_0,\mu,\gamma}$ is one dimensional whenever $N+1$ and $j_0$ have no non-trivial common divisors. 
To see this,  define
$$
C_{j_0,\gamma} := -\gamma |\bu_{j_0}\rangle \langle \bu_{j_0}| + i H\ 
$$
where $\bu_{j}$ denotes the $j^{{\rm th}}$ standard basis vector in $\C^N$.  Exactly as in the proof of Lemma~\ref{GSPEC}, let ${\boldsymbol \varphi}$ be a unit vector such that 
$C_{j_0,\gamma}{\boldsymbol \varphi} = \lambda {\boldsymbol \varphi}$. Then
$\lambda = -\gamma |\langle  \bu_{j_0},{\boldsymbol \varphi}\rangle|^2 + i \langle {\boldsymbol \varphi}, H {\boldsymbol \varphi}\rangle$,
so that $\lambda$ is purely imaginary if and only if ${\boldsymbol \varphi}$ is an eigenvector of $H$ such that $\langle  \bu_{j_0},{\boldsymbol \varphi}\rangle= 0$. 
This is possible if and only if for some $\ell =1,\dots,N$,  $\langle  \bu_{j_0},{\boldsymbol \varphi}_\ell\rangle= 0$ where  ${\boldsymbol \varphi}_\ell$ specified in Lemma~\ref{HAMSYMDIAG} .
Then by \eqref{HPDIAGN1}, the condition $\langle  \bu_{j_0},{\boldsymbol \varphi}_\ell\rangle= 0$ is the same as
${\displaystyle 
\sin\left(\frac{j_0\ell\pi}{N+1}\right) = 0}$, or equivalently, that  ${\displaystyle \frac{j_0\ell}{N+1} \in \N}$.  Since $\ell \leq N$, this occurs exactly when $j_0$ and $N+1$ have a common divisor $k$. 
Then defining $m$ and $n$ by $j_0 = mk$ and $N+1 = nk$,  ${\displaystyle \frac{j_0\ell}{N+1} =  \frac{m\ell}{n}}$. Since $k\geq 2$,  $n\leq N$, and thus for $\ell = n$, $\langle  \bu_{j_0},{\boldsymbol \varphi}_\ell\rangle= 0$,
and consequently
$$
C_{j_0,\gamma} {\boldsymbol \varphi}_\ell = -i 2\cos\left(\frac{n\pi}{N+1}\right)\ .
$$
 By Theorem~\ref{SPCREDUCTHM}, this purely imaginary eigenvalue of  $C_{j_0,\gamma}$ corresponds to a zero eigenvector $X$ of 
$\cL_{j_0,\mu}$ independent of $\rho_\mu$. 
\end{proof}

\section{Non-unitary second quantization}\label{NUSQAPP}

In this appendix, we explain that the semigroup $e^{t\cL_\gamma}$ is  the ``second quantization'' of the contraction semigroup $\{e^{t G_\gamma}\}_{t\geq 0}$ in  a sense
that reduces the computation of the spectrum of $\cL_\gamma$ to the computation of the spectrum of the $N\times N$ matrix $G_\gamma$.   The generalization of  second 
quantization of unitary groups such as 
$\{e^{-itH}\}_{t\in \R}$ to the second quantization of contraction semigroups such as $\{e^{t G_\gamma}\}_{t\geq 0}$ was investigated by Hugenholtz and Kadison \cite{HK75}, and later, in 
greater generality, by Evans \cite{E79}.  These authors considered completely positive unital maps (the duals of quantum operations) induced by a contractive linear transformation from one Hilbert 
space to another, and a state on the CAR algebra on the first Hilbert space.  When the contractive linear tranfromation is unitary, and the state is the vacuum state, 
the completely positive unital maps they construct  reduce to the 
``second quantization'' lifting of unitary operators on the single  particle space to unitary conjugations on the whole CAR algebra.   Otherwise, when the contractive linear transformation has eigenvalues inside the unit circle, their completely positive unital maps have non-trivial Krauss representations. 
The results obtained by Evans (see \cite[Proposition A.1]{E79} are of 
the general type we need, but the commutativity  conditions imposed by Evans are not satisfied for the semigroup that we consider. 

A recent extension of Evan's results in \cite{C26} provides what we need.  We shall consider the dual generator $\cL_\gamma^\dagger = n\cK^\dagger + \gamma \cD^\dagger$ where for all 
$X\in \cL(\cH)$, $\cK^\dagger(X) = i[\widehat{H},X]$.  Of course the spectrum of $\cL_\gamma^\dagger$ is simply the complex conjugate of the spectrum of 
$\cL_\gamma$, but $\cL_\gamma^\dagger$, but as we show, it is more convenient to work directly with $\cL_\gamma^\dagger$ because while $\cK^\dagger$ and $\cD^\dagger$ do not commute, they share a useful common set of invariant subspaces, as we now explain.

The basis $\{A_{\ba,\bb}\ :\ \ba,\bb\in \{0,1\}^N\}$ introduced in \eqref{BASISPOL} may be considered as monomials, with the degree of 
$A_{\ba,\bb}$ being $|\ba| + |\bb|$.   The subspaces of $\cL(\cH)$ spanned by monomials of fixed degree $m$ are invariant under $\cK^\dagger$ as a consequence of \eqref{SQ2}.  For $m$ a non-negative integer, define $\cL_m(\cH)$ to be the span of the monomials $A_{\ba,\bb}$ with $|\ba| + |\bb| \leq m$. Then evidently for each $m$,   $\cL_m(\cH)$ is invariant under $\cK^\dagger$. 

It has been shown in \cite{C26} that $\cL_m(\cH)$ is invariant under  the dual of every fermionic Mehler dissipator. This class of dissipators, introduced in Definition~\ref{FMDISS},
includes our dissipator $\cD$, so that each $\cL_m(\cH)$ is invariant under $\cD^\dagger$.   (Since  $\cD\one = 2(c_1^\dagger c_1 - c_1c_1^\dagger)+2(c_2c_2^\dagger - c_2^\dagger c_2)$,
this is not true of $\cD$).  This fact leads 
to a complete diagonalization of such dual dissipators in terms of ``fermionic Hermite polynomials''.   
See \cite[Definition 3.8]{C26} and the discussion below it for fermionic Hermit polynomials and \cite[Theorems 3.10 and 5.15]{C26} for the diaginalization.  The analysis that we carry out below for
our particular choice of $\widehat{H}$ and $\cD$ could be carried out along the same lines for any (gauge invariant) quadratic Hamiltonian and any fermionic Mehler dissipator. In fact, the case we treat is somewhat more delicate than the generic case because $\cD$ has no strictly positive steady sates. 

While $\cD^\dagger$ and $\cK^\dagger$ do not commute, the common scale of invariant subspaces allows $\cL_\gamma$ to be written in a block upper-triangular form. The spectrum of a block upper-triangular matrix is determined by the diagonal blocks, and as we show, the diagonal blocks coincide with those of a simpler operator provided by second quantization whose spectrum is simple to determine.

 We begin with the part of the analysis that is standard second quantization. 
Let  $\{{\boldsymbol \varphi}_1, \dots, {\boldsymbol \varphi}_N\}$ be an orthonormal basis of $\C^N$.  Later we will make a specific choice, but for now it could be any orthonormal basis. Define
$$
\widehat{{\boldsymbol \varphi}}_j = \sum_{k=1}^N ({\boldsymbol \varphi}_j)_k \tilde a_k
$$
where $\{\tilde a_1,\dots,\tilde a_N\}$ is the right set if Jordan-Wigner annihilators.  For $J,L\subseteq \{1,\dots,N\}$, define 
\begin{equation}\label{BASISPOL2}
A_{J,L} := \widehat{{\boldsymbol \varphi}}_{j_m}^\dagger\cdots \widehat{{\boldsymbol \varphi}}_{j_1}^\dagger \widehat{{\boldsymbol \varphi}}_{\ell_1} \cdots \widehat{{\boldsymbol \varphi}}_{\ell_n}\ ,
\end{equation}
where $j_1 < \cdots j_m$ and $\ell_1 < \cdots \ell_n$ with the obvious convention when either $L$ or $M$ is empty. 
This is another way of writing the  basis $\{A_{\ba,\bb}\ :\ \ba,\bb\in \{0,1\}^N\}$ of $\cL(\cH)$ defined in \eqref{BASISPOL}
that is better suited to our present purposes. 

Then by \eqref{SQ2}
\begin{equation}\label{NUSQSB1}
e^{-it\widehat H}A_{J,L} e^{it\widehat H} = 
\widehat{e^{-it H}{\boldsymbol \varphi}}_{j_m}^\dagger\cdots \widehat{e^{-it H}{\boldsymbol \varphi}}_{j_1}^\dagger \widehat{e^{-it H}{\boldsymbol \varphi}}_{\ell_1} \cdots \widehat{e^{-it H}{\boldsymbol \varphi}}_{\ell_n}\ .
\end{equation}
More generally, for any unitary $U$ on $\C^N$, define the unitary conjugation $\Gamma(U)$ acting on $\cL(\cH)$ by 
$$
\Gamma(U)A_{J,L} = \widehat{U{\boldsymbol \varphi}}_{j_m}^\dagger\cdots \widehat{U{\boldsymbol \varphi}}_{j_1}^\dagger \widehat{U{\boldsymbol \varphi}}_{\ell_1} \cdots \widehat{U{\boldsymbol \varphi}}_{\ell_n}\ ,
$$
so that we can express \eqref{NUSQSB1} as $e^{-it\widehat H}A_{J,L} e^{it\widehat H} = \Gamma(e^{-itH})A_{J,L}$. Thus, $\Gamma$ is nothing but the usual second quantization map 
lifting unitary operators from the single particle space $\C^N$  to unitary operators on $\cH$, except that our focus is on super-operators connected with Lindblad equations, 
and so we have defined $\Gamma(U)$ to a be unitary conjugation acting on $\cL(\cH)$ instead of as a unitary operator on $\cH$. 

We shall work with generators, so it is the deriviative $d\Gamma$ of $\Gamma$ that is most useful to us. 
For any $N\times N$ matrix $X$, define $\overline{X}$ to be the $N\times N$ matrix whose entries are the complex conjugates of the entries of $X$. Then define the operator $d\Gamma(X)$ acting on $\cL(\cH)$ by 
\begin{eqnarray}\label{NUSQSB2V}
d\Gamma(X) A_{J,L} &=& \widehat{X{\boldsymbol \varphi}}_{j_m}^\dagger \widehat{{\boldsymbol \varphi}}_{j_{m-1}}^\dagger \cdots \widehat{{\boldsymbol \varphi}}_{\ell_{n-1}} \widehat{{\boldsymbol \varphi}}_{\ell_n}\nonumber\\
&+& \widehat{{\boldsymbol \varphi}}_{j_m}^\dagger \widehat{X{\boldsymbol \varphi}}_{j_{m-1}}^\dagger \cdots \widehat{{\boldsymbol \varphi}}_{\ell_{n-1}} \widehat{{\boldsymbol \varphi}}_{\ell_n}\nonumber\\
&& \phantom{XXXXX}\vdots \nonumber\\
&+& \widehat{{\boldsymbol \varphi}}_{j_m}^\dagger \widehat{{\boldsymbol \varphi}}_{j_{m-1}}^\dagger \cdots \widehat{\overline{X}{\boldsymbol \varphi}}_{\ell_{n-1}} \widehat{{\boldsymbol \varphi}}_{\ell_n}\nonumber\\
&+& \widehat{{\boldsymbol \varphi}}_{j_m}^\dagger \widehat{{\boldsymbol \varphi}}_{j_{m-1}}^\dagger \cdots \widehat{{\boldsymbol \varphi}}_{\ell_{n-1}} \widehat{\overline{X}{\boldsymbol \varphi}}_{\ell_n}\ .
\end{eqnarray}

It is easy to see that $d\Gamma(X)$ depends only on $X$ and not on the basis $\{{\boldsymbol \varphi}_1, \dots, {\boldsymbol \varphi}_N\}$.
Differentiating \eqref{NUSQSB1} in $t$ at $t=0$ yields
\begin{equation}\label{NUSQSB3}
-i[\widehat{H}, A_{J,L}]  = d\Gamma(-iH) A_{J,L}\ .
\end{equation}

The following theorem says that each $\cL_m(\cH)$ is invariant under $\cD^\dagger$, and moreover, it identifies the block-diagonal part as coming from second quantization. 

\begin{thm}\label{LINDSPECTHM}  For all  and all $J$ and $L$, 
\begin{equation}\label{NUSQSB4}
\cD^\dagger(A_{J,L})  = -d\Gamma(P) A_{J,L} + R\ .
\end{equation}
where 
$R$ is a linear combination of the $A_{J'L'}$ with $|J'|+|L'| \leq |J|+|L| -2$. That is, $R\in \cL_{|J|+|L| -2}(\cH)$.  Consequently, for all $\gamma>0$, 
\begin{equation}\label{NUSQSB6}
\cL_\gamma^\dagger (A_{J,L})  = d\Gamma(G_\gamma^\dagger) A_{J,L} + R\ ,
\end{equation}
where, as before $G_\gamma := -\gamma P + i H$.
\end{thm}

\begin{proof} 
At this point we fix our orthonormal basis to facilitate the computations to follow. 
For $j = 3,\dots,N$, let ${\boldsymbol \varphi}_j$ denote the $j^{{\rm th}}$ standard basis vector in $\C^N$. For $j=1,2$, define
$${\boldsymbol \varphi}_1 = \frac{1}{\sqrt{2}}(1,1,0,\dots,0)\quad{\rm  and}\quad   {\boldsymbol \varphi}_2 = \frac{1}{\sqrt{2}}(1,-1,0,\dots,0)\ .$$
Then $\{{\boldsymbol \varphi}_1, \dots, {\boldsymbol \varphi}_N\}$ is an orthonormal basis of $\C^N$.  
Define
$$
C_{(\alpha_1,\alpha_2),(\beta_1,\beta_2)} := (\widehat{{\boldsymbol \varphi}}_2^\dagger)^{\alpha_2}(\widehat{{\boldsymbol \varphi}}_1^\dagger)^{\alpha_1}
(\widehat{{\boldsymbol \varphi}}_1)^{\beta_1}(\widehat{{\boldsymbol \varphi}}_2)^{\beta_2}\ 
$$
where for $k=1,2$,
$$
\alpha_k := \begin{cases} 1&  k\in J\\ 0 & k\notin J\end{cases} \quad{\rm and}\quad  \beta_k := \begin{cases} 1&  k\in L\\ 0 & k\notin L\end{cases} \ .
$$

Then 
$$
A_{J,L} = X C_{(\alpha_1,\alpha_2),(\beta_1,\beta_2)} Y\ ,
$$
where $X$ and $Y$ belong to the algebra generated by $\{\widehat{{\boldsymbol \varphi}}_3,\dots,\widehat{{\boldsymbol \varphi}}_N,\widehat{{\boldsymbol \varphi}}_3^\dagger,\dots,\widehat{{\boldsymbol \varphi}}_N^\dagger\}$. 
Therefore, by the separation of variables formulas resulting from Lemma~\ref{GENTWINCOM}, 
$$
\cD^\dagger(A_{\ba,\bb}) = X \cD(C_{(\alpha_1,\alpha_2),(\beta_1,\beta_2)} )Y\ .
$$

We now claim that for $(\alpha_1 + \alpha_2+\beta_1 + \beta_2) \leq 1$, 
$$
 \cD^\dagger(C_{(\alpha_1,\alpha_2),(\beta_1,\beta_2)})  = -(\alpha_1 + \alpha_2+\beta_1 + \beta_2) C_{(\alpha_1,\alpha_2),(\beta_1,\beta_2)}\ .
$$
and for $2 \leq (\alpha_1 + \alpha_2+\beta_1 + \beta_2)\leq 4$, 
$$
 \cD^\dagger(C_{(\alpha_1,\alpha_2),(\beta_1,\beta_2)})  = -(\alpha_1 + \alpha_2+\beta_1 + \beta_2) C_{(\alpha_1,\alpha_2),(\beta_1,\beta_2)} + S\ .
$$
where $S$ is a multiple of $(\widehat{{\boldsymbol \varphi}}_2^\dagger)^{\alpha_2} (\widehat{{\boldsymbol \varphi}}_2)^{\beta_2}$.

To see this, note that by Lemma~\ref{DUALBASIS}, except when $(\alpha_1,\beta_1) = (1,1)$; i.e., $1\in J\cap L$,  
$C_{(\alpha_1,\alpha_2),(\beta_1,\beta_2)}$ is an eigenvector of $\cD^\dagger = \cD_A^\dagger\otimes \one_B$ with eigenvalue
$-(\alpha_1 + \alpha_2+\beta_1 + \beta_2)$.

Next note that by the CAR, $\widehat{{\boldsymbol \varphi}}_1^\dagger \widehat{{\boldsymbol \varphi}}_1= \one - \widehat{{\boldsymbol \varphi}}_1\widehat{{\boldsymbol \varphi}}_1^\dagger$,
and by Lemma~\ref{DUALBASIS}, this is a difference of eigenvectors of $\cD = \cD_A\otimes \one_B$:
$$
\cD^\dagger (\widehat{{\boldsymbol \varphi}}_1^\dagger \widehat{{\boldsymbol \varphi}}_1) = \cD^\dagger \one - \cD( \widehat{{\boldsymbol \varphi}}_1\widehat{{\boldsymbol \varphi}}_1^\dagger) = 
2 \widehat{{\boldsymbol \varphi}}_1\widehat{{\boldsymbol \varphi}}_1^\dagger = -2 \widehat{{\boldsymbol \varphi}}_1^\dagger\widehat{{\boldsymbol \varphi}}_1+2\one \ .
$$
This takes care of the first exceptional case, and the remaining cases are handled in the same way.  Then since $P{\boldsymbol \varphi_k} = {\boldsymbol \varphi_k}$ for $k=1,2$, 
$d\Gamma(P)C_{(\alpha_1,\alpha_2),(\beta_1,\beta_2)} = (\alpha_1 + \alpha_2+\beta_1 + \beta_2)C_{(\alpha_1,\alpha_2),(\beta_1,\beta_2)}$,
we can rephrase what we have proved above as
$$
\cD C_{(\alpha_1,\alpha_2),(\beta_1,\beta_2)} = -d\Gamma(P) C_{(\alpha_1,\alpha_2),(\beta_1,\beta_2)} + S\ .
$$

Now note that since $P{\boldsymbol \varphi_j} =0$ for $j\geq 3$, $d\Gamma(P) X = d\Gamma(P)Y =0$, and hence
\begin{eqnarray*}
\cD A_{J,L} =X\cD(C_{(\alpha_1,\alpha_2),(\beta_1,\beta_2)} )Y &=& -X (d\Gamma(P)C_{(\alpha_1,\alpha_2),(\beta_1,\beta_2)}  + S)Y\\
&=& -d\Gamma(P) (X C_{(\alpha_1,\alpha_2),(\beta_1,\beta_2)} Y) + R  = -d\Gamma(P)A_{J,L} + R
\end{eqnarray*}
where $R = XSY$.  This proves \eqref{NUSQSB4}, and then \eqref{NUSQSB6} follows from this and \eqref{NUSQSB3}. 
\end{proof}

\begin{cor}\label{SPEPP2} The spectrum of $\cL_\gamma^\dagger $ is the same  as the spectrum of $d\Gamma(G_\gamma^\dagger)$. 
\end{cor}

\begin{proof} Order the basis elements $A_{J,L}$ so that $A_{J',L'}$ comes after $A_{J,L}$ in case $|J'|+|L'| > |J|+|J|$. Then the matrix representatives of $\cL_\gamma^\dagger $ and 
$d\Gamma(G_\gamma^\dagger)$ will have a block upper diagonal structure, with the same diagonal blocks, where for $0 \leq m \leq 2N$, the  $m^{{\rm th}}$ block  corresponds to action of
$d\Gamma(G_\gamma^\dagger)$  on the space spanned by  all $A_{J,L}$ such that 
$|J|+|L| =m$.  The eigenvalues -- but not the eigenvectors -- of such a matrix depend only on the diagonal blocks. 
\end{proof}

Once \eqref{NUSQSB6} is proved for one orthonormal basis, it remains valid for use if we replace the vectors in $\{{\boldsymbol \varphi}_1, \dots, {\boldsymbol \varphi}_N\}$
with any other basis $\{{\boldsymbol \psi}_1, \dots, {\boldsymbol \psi}_N\}$, not even necessarily orthonormal. Indeed, let $\{{\boldsymbol \psi}_1, \dots, {\boldsymbol \psi}_N\}$ be any basis of 
$\C^N$, and define the $N\times N$ change of basis matrix $B$ by 
$$
B_{j,r} = \langle {\boldsymbol \varphi}_r,{\boldsymbol \psi}_j\rangle \quad{\rm so\ that}\quad {\boldsymbol \psi}_j = \sum_{j=1}^N B_{j,r}{\boldsymbol \varphi}_r\ .
$$
Then 
$$
\widehat{{\boldsymbol \psi}}_{j_m}^\dagger\cdots \widehat{{\boldsymbol \psi}}_{j_1}^\dagger \widehat{{\boldsymbol \psi}}_{\ell_1} \cdots \widehat{{\boldsymbol \psi}}_{\ell_n}  =
\sum_{r_1,\dots,r_m,s_1,\dots s_n =1}^N B_{j_m,r_m}\cdots B_{j_1,r_1} \overline{B}_{\ell_1,s_1}\cdots \overline{B}_{\ell_n,s_n}
\widehat{{\boldsymbol \varphi}}_{r_m}^\dagger\cdots \widehat{{\boldsymbol \varphi}}_{r_1}^\dagger \widehat{{\boldsymbol \varphi}}_{s_1} \cdots \widehat{{\boldsymbol \varphi}}_{s_n}\ .
$$

Define
$\widetilde{A}_{J,L}$  by
$$
\widetilde{A}_{J,L} := \widehat{{\boldsymbol \psi}}_{j_m}^\dagger\cdots \widehat{{\boldsymbol \psi}}_{j_1}^\dagger \widehat{{\boldsymbol \psi}}_{\ell_1} \cdots \widehat{{\boldsymbol \psi}}_{\ell_n} \ .
$$
Because the matrix $B$ is invertible,
$\{\widetilde{A}_{J,L} \:\ J,L\subseteq\{1,\dots,N\}\}$ is a basis for $\cL(\cH)$, and  in fact, for each $m$, 
$\{\widetilde{A}_{J,L} \:\ J,L\subseteq\{1,\dots,N\}\ , |J|+|L| \leq m\}$ is a basis for $\cL_m(\cH)$. Moreover, \eqref{NUSQSB6} becomes
\begin{equation}\label{NUSQSB6V}
\cL_\gamma (\widetilde{A}_{J,L})  = d\Gamma(G_\gamma^\dagger) \widetilde{A}_{J,L} + \widetilde{R}\ ,
\end{equation}
where again $\widetilde{R} \in d\Gamma(G_\gamma^\dagger) A_{J,L} + R$.

We now choose $\{{\boldsymbol \psi}_1, \dots, {\boldsymbol \psi}_N\}$ to be a basis of $\C^N$ consisting of generalized eigenvectors of $G_\gamma$. Recall that 
for every $N\times N$ matrix $X$, if $\lambda\in \sigma(X)$,  the {\em generalized $\lambda$-eigenspace} of $X$ is the space $\cV_\lambda$ spanned by all ${\boldsymbol \psi}$ such that $(X- \lambda \one)^N{\boldsymbol \psi} = 0$.  A basic theorem in linear algebra asserts that  $\C^N = \bigoplus_{\lambda\in \sigma(X)}\cV_\lambda$.  It follows that there is a basis 
$\{{\boldsymbol \psi}_1, \dots, {\boldsymbol \psi}_N\}$ of $\C^N$ consisting of generalized eigenvectors of $X$. Let $\lambda_j$ be the unique value of $\lambda\in \sigma(X)$ such that 
${\boldsymbol \psi}_j\in \cV_\lambda$. Then one may chose the basis $\{{\boldsymbol \psi}_1, \dots, {\boldsymbol \psi}_N\}$ so that if $(X - \lambda_j\one){\boldsymbol \psi}_j\neq 0$, 
then $(X - \lambda_j\one){\boldsymbol \psi}_j = {\boldsymbol \psi}_k$ for some $1 \leq k \leq N$, $k\neq j$.   Define the {\em height} of ${\boldsymbol \psi}_j$, denoted $h_j$, to be the least value of $h$ such that $(X - \lambda)^h{\boldsymbol \psi}= 0$.  For each $j$, $1\leq h_j \leq N$, and $h_j =1$ if and only if $X {\boldsymbol \psi}_j = \lambda_j{\boldsymbol \psi}_j$. 
The existence of such a basis is the fundamental  fact underlying the construction of the Jordan canonical form. 

We now choose 
$\{{\boldsymbol \psi}_1,\dots {\boldsymbol \psi}_N\}$ to be such a basis of $\C^N$ consisting of generalized eigenvectors of $G_\gamma$. 
For small values of $\gamma$, $G_\gamma$ is a small perturbation of $iH$ and $H$ has non-degenerate spectrum by Lemma~\ref{HAMSYMDIAG}. Hence for small $\gamma$, $G_\gamma$ is diagonalizable, but we do not presently know that this is true for all $\gamma$ and all $N$.  However, this is not an impediment.

\begin{thm}\label{SPCREDUCTHM} The spectrum of $d\Gamma(G_\gamma)$ is given by
\begin{equation}\label{SPCREDUCTHM1}
\sigma(d\Gamma(G_\gamma)) = \{ \lambda_{J,L}\ :\ J,L\subseteq\{1,\dots,N\}\ \}\ .
\end{equation}
where
\begin{equation}\label{SPCREDUCTHM2}
\lambda_{J,L} = \sum_{k\in J}\lambda_k + \sum_{k\in L}\overline{\lambda_k}
\end{equation}
\end{thm}

\begin{proof} It suffices to show that each 
$\widetilde{A}_{J,L}$ is a generalized eigenvector of $d\Gamma(G_\gamma)$ with eigenvalue  $\lambda_{J,L}$.
By the definitions of $d\Gamma(G_\gamma)$ and $\lambda_{J,L}$, 
\begin{eqnarray}
(d\Gamma(G_\gamma) - \lambda_{J,L}\one) \widetilde{A}_{J,L} &=& \widehat{(G_\gamma - \lambda_{j_m}\one ){\boldsymbol \psi}_{j_m}^\dagger} \widehat{{\boldsymbol \psi}}_{j_{m-1}}^\dagger \cdots \widehat{{\boldsymbol \psi}}_{\ell_{n-1}} \widehat{{\boldsymbol \psi}}_{\ell_n}\nonumber\\
&+& \widehat{{\boldsymbol \psi}}_{j_m}^\dagger \widehat{(G_\gamma - \lambda_{j_{m-1}}\one ){\boldsymbol \psi}}_{j_{m-1}}^\dagger \cdots \widehat{{\boldsymbol \psi}}_{\ell_{n-1}} \widehat{{\boldsymbol \psi}}_{\ell_n}\nonumber\\
&& \phantom{XXXXX}\vdots \nonumber\\
&+& \widehat{{\boldsymbol \psi}}_{j_m}^\dagger \widehat{{\boldsymbol \psi}}_{j_{m-1}}^\dagger \cdots \widehat{(\overline{G}_\gamma - \overline{\lambda}_{\ell_{n-1}}\one ){\boldsymbol \psi}}_{\ell_{n-1}} \widehat{{\boldsymbol \psi}}_{\ell_n}\nonumber\\
&+& \widehat{{\boldsymbol \psi}}_{j_m}^\dagger \widehat{{\boldsymbol \psi}}_{j_{m-1}}^\dagger \cdots \widehat{{\boldsymbol \psi}}_{\ell_{n-1}} \widehat{(\overline{G}_\gamma - \overline{\lambda}_{\ell_{n}}\one ){\boldsymbol \psi}}_{\ell_n}\ .\label{NUSQSB2}
\end{eqnarray}

Consider the first term on the right in \eqref{NUSQSB2}. $\widehat{(G_\gamma - \lambda_{j_m}\one ){\boldsymbol \psi}_{j_m}^\dagger}  =0$ if and only if 
${\boldsymbol \psi}_{j_m}$ is an eigenvector of $G_\gamma$. Therefore, if for all $\ell\in J\cup L$, ${\boldsymbol \psi}_\ell$ is an eigenvector of $G_\gamma$,  
$(d\Gamma(G_\gamma) - \lambda_{J,L}\one) A_{J,L} =0$.

Otherwise, by the choice of the basis,  
$(G_\gamma - \lambda_{j_m}\one){\boldsymbol \psi}_{j_m} = {\boldsymbol \psi}_{k}$ for some $k\neq j_m$.  If $k\in J$, then again 
$\widehat{(G_\gamma - \lambda_{j_m}\one ){\boldsymbol \psi}_{j_m}}^\dagger \widehat{{\boldsymbol \psi}}_{j_{m-1}}^\dagger \cdots \widehat{{\boldsymbol \psi}}_{\ell_{n-1}} \widehat{{\boldsymbol \psi}}_{\ell_n} = 0$ 
since $\widehat{{\boldsymbol \psi}}^2_{k}= 0$.  

Otherwise, 
\begin{equation}\label{SPCREDUCTHM21}
\widehat{(G_\gamma - \lambda_{j_m}\one ){\boldsymbol \psi}_{j_m}}^\dagger \widehat{{\boldsymbol \psi}}_{j_{m-1}}^\dagger \cdots \widehat{{\boldsymbol \psi}}_{\ell_{n-1}} \widehat{{\boldsymbol \psi}}_{\ell_n} = \widetilde{A}_{J',L}
\end{equation}
where $J' = (J\backslash\{j_m\})\cup\{k\}$.  For $J,L\subseteq\{1,\dots,N\}$, define 
$$
h_{J,L} = \sum_{k\in J} h_j + \sum_{k\in L}h_L\ .
$$
Note that 
$|J|+|L| \leq h_{J,L} \leq N(|J|+|L|)$, and that with $J'$ as in \eqref{SPCREDUCTHM21}, $h_{J',L} = h_{J,L} -1$.  Moreover, $h_{J,L} = |J|+|L|$ if and only if 
for each $k\in J\cup L$, ${\boldsymbol \psi}_k$ is an eigenvector of $G_\lambda$, in which case, as noted above, $(d\Gamma(G_\gamma) - \lambda_{J,L}\one) A_{J,L} =0$. 

The same reasoning applies to all of the terms in \eqref{NUSQSB2}, and we conclude that $(d\Gamma(G_\gamma) - \lambda_{J,L}\one) A_{J,L}$ is either zero, 
or else  sum of at most $N$ basis vectors
$A_{J',L}$ with $|J'| = |J|$ and $h_{J',L} = h_{J,L} -1$  or $A_{J,L'}$ where  $|L'| =|L|$  and $h_{J,L'} = h_{J,L} -1$. Therefore, applying $(G_\gamma - \lambda_{j_m}\one)$ to $\widehat{A}_{J,L}$
$(N-1)(|J|+|L|)$ times yields either $0$ or a sum of terms of the form $\widehat{A}_{J',L'}$ where $|J'|= |J|$ and $|L'| =|L|$ and $h_{J',L'} = |J'|+|L'|$. Since these terms have the minimal height,
$(G_\gamma - \lambda_{j_m}\one)$ to $\widehat{A}_{J',L'}= 0$. Thus 
$$
(G_\gamma - \lambda_{j_m}\one)^{(N-1)(|J|+|L|)+1}\widetilde{A}_{J,L} = 0\ ,
$$
and hence $\widetilde{A}_{J,L}$ is a generalized eigenvector for the eigenvalue $\lambda_{J,L}$, and we have already observed that $\{\widetilde{A}_{J,L}\ :\ J,L\subseteq\{1,\dots,N\}\}$ is a basis for $\cL(\cH)$. 
\end{proof}

\section{The spectral gap of $G_\gamma$}\label{PERT}

For small $\gamma$, the first order perturbation of $iH$ by $-\gamma P$  pushes the eigenvalues of $iH$ off the imaginary axis into the left half plane. This is an instance of 
non-self-adjoint perturbation theory, but  the familiar formula from self-adjoint first order perturbation theory remains valid, as we explain below.

\begin{thm}\label{SMALLGAMTHM} For every $N$,  for all sufficiently small $\gamma$ the spectrum of $G_\gamma$ is non-degenerate and the eigenvalues $\lambda_\ell(\gamma)$, $\ell=1,\dots,N$,  are given by
\begin{equation}\label{SMALLGAM1}
\lambda_\ell(\gamma) = i 2\cos\left(\frac{\pi \ell}{N+1}\right)  - \gamma \frac{2}{N+1}\left(\sin^2\left(\frac{\pi \ell}{N+1}\right) + \sin^2\left(\frac{2\pi \ell}{N+1}\right)\right) + \mathcal{O}(\gamma^2)\ .
\end{equation}
Therefore, the spectral gap $a_{G_\gamma}$ satisfies
\begin{equation}\label{SMALLGAM2}
a_{G_\gamma} = \gamma \frac{2}{N+1}\left(\sin^2\left(\frac{\pi }{N+1}\right) + \sin^2\left(\frac{2\pi }{N+1}\right)\right) + \mathcal{O}(\gamma^2)\ .
\end{equation}\ .
\end{thm}

\begin{proof} For small values of $\gamma$, $G_\gamma$ is a small perturbation of $iH$, and by Lemma~\ref{HAMSYMDIAG} the spectrum of $H$ is non-degenerate. 
Also by Lemma~\ref{HAMSYMDIAG}, in the basis that diagonalizes $H$, the entries of $P$ are all bounded in magnitude by $\frac{4}{N+1}$.  By the Gershgorin Circle Theorem,
every eigenvalue of $G_\gamma$ lies within a distance $\gamma \frac{4N}{N+1}$ of one of the eigenvalues of $iH$.  It follows that $a_{G_\gamma}$,  the spectral gap of $G_\gamma$,
satisfies
$$
a_{G_\gamma} \leq \gamma \frac{4N}{N+1}\ .
$$
Moreover, also by Lemma~\ref{HAMSYMDIAG}, the distance between the two closest eigenvalues of $iH$ is
$$
2\cos\left(\frac{\pi}{N+1}\right) -  2\cos\left(\frac{2\pi}{N+1}\right) = 3\frac{\pi^2}{(N+1)^2} + \mathcal{O}\left(\frac{1}{N^4}\right)\ ,
$$
and hence when  $\gamma \frac{8}{N+1}$ is less than this distance, none of the circles overlap, and each contains one eigenvalue, so that the spectrum of $G_\gamma$ is 
non-degenerate, and hence $G_\gamma$ is diagonalizable for such $\gamma$. 

Let  ${\boldsymbol \psi}_\ell(\gamma)$ denote an eigenvector of $G_\gamma$
with eigenvalue $\lambda_\ell(\gamma)$
in the Gershgorin circle centered on $\Lambda_\ell$. Write
$$
{\boldsymbol \psi}_\ell(\gamma) = {\boldsymbol \varphi}_\ell + \sum_{j=1}^\infty \gamma^j {\boldsymbol \psi}_{\ell, j}\quad{\rm and}\quad 
\lambda_\ell(\gamma) = i\lambda_\ell + \sum_{j=1}^\infty \gamma^j a_{\ell,j}\ .
$$
Then  $0 =(iH + \gamma P){ \boldsymbol \psi}_\ell(\gamma) -  \lambda_\ell(\gamma)  {\boldsymbol \psi}_\ell(\gamma)$ 
becomes
$0 = \gamma(P {\boldsymbol \varphi}_\ell + iH {\boldsymbol \psi}_{\ell,1} - a_{\ell,1} {\boldsymbol \varphi}_\ell  - i\lambda_\ell {\boldsymbol \psi}_{\ell,1} ) + \mathcal{O}(\gamma^2)$. 
We conclude that
$$
a_{\ell,1}{\boldsymbol \varphi}_\ell  + P{\boldsymbol \varphi}_\ell = (iH - i\lambda_\ell){\boldsymbol \psi}_{\ell,1}  \ .
$$
Taking the inner product of both sides with ${\boldsymbol \varphi}_\ell$ yields
$$
a_{\ell,1} + \langle {\boldsymbol \varphi}_\ell,P {\boldsymbol \varphi}_\ell\rangle = i\langle {\boldsymbol \varphi}_\ell,(H-\lambda\ell){\boldsymbol \psi}_{\ell,1} \rangle = 
 i\langle (H-\lambda\ell){\boldsymbol \varphi}_\ell,{\boldsymbol \psi}_{\ell,1} \rangle = 0\ .
$$
Therefore,
$$
a_{\ell,1} = -\langle {\boldsymbol \varphi}_\ell,P {\boldsymbol \varphi}_\ell\rangle = -\frac{2}{N+1}\left(\sin^2\left(\frac{\pi\ell}{N+1}\right) + \sin^2\left(\frac{2\pi\ell}{N+1}\right)\right)\ ,
$$
just as one would expect from the familiar formulas for first order perturbation theory of self-adjoint matrices. 
\end{proof}

Now consider large values of $\gamma$. Then $\frac1\gamma G_\gamma = -P + \frac{i}{\gamma} H$, and we are led to consider perturbation of $-P$ by $\frac{i}{\gamma} H$.
In this case, the first order corrections are purely imaginary, so that the zero eigenspace of $P$ yields a set of purely imaginary eigenvalues at first order. Therefore, to see the spectral gap, 
we must go to second order. 

\begin{thm}\label{BIGGAMTHM} For every $N$,  for all sufficiently large $\gamma$ the spectrum of $G_\gamma$ is non-degenerate. There are two eigenvalues
$\lambda_\pm(\gamma)$ close to $-\gamma$ given by
\begin{equation}\label{BIGGAMMTHM1}
\lambda_\pm(\gamma) = -\gamma \pm 1 +\mathcal{O}(\gamma^{-2})\ .
\end{equation}
There are another $N-2$ eigenvalues $\lambda_\ell(\gamma)$, $1 \leq \ell \leq N-2$, given by 
\begin{equation}\label{BIGGAMMTHM2}
\lambda_\ell(\gamma) = - i2\cos\left(\frac{\pi\ell}{N-1}\right) - \frac{1}{\gamma} \frac{2}{N-1}\sin^2\left(\frac{\pi \ell}{N-1}\right)  + \mathcal{O}(\gamma^{-2})\ .
\end{equation}
The spectral gap $a_{G_\gamma}$ is given by 
\begin{equation}\label{BIGGAMMTHM3}
a_{G_\gamma}  = \frac{1}{\gamma} \frac{2}{N-1}\sin^2\left(\frac{\pi }{N-1}\right)  + \mathcal{O}(\gamma^{-2})\ .
\end{equation}
\end{thm} 

\begin{proof}
To simplify the notation in what follows, we write $\epsilon$ in place of $\frac{1}{\gamma}$. Now suppose that
\begin{equation}\label{BIGGAM5}
{\boldsymbol \psi}(\epsilon) = \sum_{j=1}^\infty \epsilon^j {\boldsymbol \psi}_j \quad{\rm and}\quad  \mu(\epsilon) = \sum_{j=0}^\infty \epsilon^j \mu_j
\end{equation}
satisfy 
\begin{equation}\label{BIGGAM6}
(-P + i\epsilon H){\boldsymbol \psi}(\epsilon) = \mu(\epsilon){\boldsymbol \psi}(\epsilon)\ .
\end{equation}
The left side of \eqref{BIGGAM6} can be written as
$$
-P{\boldsymbol \psi}_0 + \epsilon( iH {\boldsymbol \psi}_0 -P {\boldsymbol \psi}_1) + \epsilon^2 ( iH {\boldsymbol \psi}_1 -P {\boldsymbol \psi}_2) + \mathcal{O}(\epsilon^3)\ .
$$
The right side of \eqref{BIGGAM6} can be written as
$$
\mu_0 {\boldsymbol \psi}_0 + \epsilon(\mu_1{\boldsymbol \psi}_0+\mu_0 {\boldsymbol \psi}_1) + \epsilon^2(\mu_2 {\boldsymbol \psi}_0 + \mu_1 {\boldsymbol \psi}_1 + \mu_0 {\boldsymbol \psi}_2) + \mathcal{O}(\epsilon^3)\ .
$$
Equating like powers of $\epsilon$, 
\begin{eqnarray*}
-P{\boldsymbol \psi}_0  &=& \mu_0 {\boldsymbol \psi}_0\label{BIGGAM8A}\\
 iH {\boldsymbol \psi}_0 -P {\boldsymbol \psi}_1 &=&  \mu_1{\boldsymbol \psi}_0+\mu_0 {\boldsymbol \psi}_1\label{BIGGAM8B}\\
 iH {\boldsymbol \psi}_1 -P {\boldsymbol \psi}_2 &=& \mu_2{\boldsymbol \psi}_0 + \mu_1 {\boldsymbol \psi}_1 + \mu_0 {\boldsymbol \psi}_2\ .\label{BIGGAM8C}
\end{eqnarray*} 
By \eqref{BIGGAM8A}, either $\mu_0 =-1$ and $P{\boldsymbol \psi}_0 = {\boldsymbol \psi}_0$ or else $\mu_0 =0$ and $P{\boldsymbol \psi}_0 =0$.  

Assume first that 
$\mu_0 =-1$, so that $P{\boldsymbol \psi}_0 = {\boldsymbol \psi}_0$. let $P^\perp$ denote the complementary orthogonal projection. Applying $P$ and $P^\perp$ to both sides of \eqref{BIGGAM8B} yields
\begin{equation}\label{BIGGAM7}
iPH{\boldsymbol \psi}_0 = \mu_1{\boldsymbol \psi}_0\quad{\rm and}\quad  iP^\perp H {\boldsymbol \psi}_0 = -P^\perp {\boldsymbol \psi}_1\ .
\end{equation}
Since $P{\boldsymbol \psi}_0 = {\boldsymbol \psi}_0$, the first equation in \eqref{BIGGAM7} can be written as
\begin{equation}\label{BIGGAM7B}
iPHP{\boldsymbol \psi}_0 = \mu_1P{\boldsymbol \psi}_0\ .
\end{equation}
Thus $\mu_1$ is an eigenvalue of $iPHP$. 
Since  ${\boldsymbol \psi}_0  = P{\boldsymbol \psi}_0 $ and  $iPHP$ has $-i\left[\begin{smallmatrix} 0 & 1\\ 1 & 0\end{smallmatrix}\right]$ as its upper=left $2\times 2$ block,  either $\mu_1 = -i$ and 
${\boldsymbol \psi}_0$ is a non-zero multiple of  $\frac{1}{\sqrt{2}}(1,1,0,\dots,0)$, or else $\mu_1 = i$ and 
${\boldsymbol \psi}_0$ is a non-zero multiple of  $\frac{1}{\sqrt{2}}(-1,1,0,\dots,0)$. We fix the multiple to be $1$. In either case, $iP^\perp H {\boldsymbol \psi}_0 = -\frac{i}{\sqrt{2}}(0,0,1,0\dots,0)$, and hence 
$$
P^\perp {\boldsymbol \psi}_1 = -iP^\perp H {\boldsymbol \psi}_0 = -\frac{i}{\sqrt{2}}(0,0,1,0\dots,0)\ .
$$

Applying $P$ and $P^\perp$ to both sides of \eqref{BIGGAM8C} yields
\begin{equation}\label{BIGGAM9}
iPH{\boldsymbol \psi}_1 = \mu_2{\boldsymbol \psi}_0 + \mu_1 P{\boldsymbol \psi}_1  \quad{\rm and}\quad  iP^\perp H {\boldsymbol \psi}_0 = -P^\perp {\boldsymbol \psi}_1\ .
\end{equation}
Since we seek $\mu_2$, only the first equation is of interest to us.  Taking the inner product of both sides with ${\boldsymbol \psi}_0$ and using $P{\boldsymbol \psi}_0 = {\boldsymbol \psi}_0$, and the fact that $\mu_1$ is purely imaginary,
$$
\mu_2\langle {\boldsymbol \psi}_0,{\boldsymbol \psi}_0\rangle = \langle {\boldsymbol \psi}_0, (iPH- \mu_1)P{\boldsymbol \psi}_1\rangle =
-\langle (iPHP- \mu_1P){\boldsymbol \psi}_0, {\boldsymbol \psi}_1\rangle  = 0
$$
where the final equality comes from \eqref{BIGGAM7B}.  Thus, the case $\mu_0 =-1$ yields two eigenvalues
\begin{equation}\label{BIGGAM10}
\mu_\pm (\lambda) = -1 \pm i \epsilon  + \mathcal{O}(\epsilon^3)\ .
\end{equation}

Now consider the case $\mu_0 =0$, and hence $P^\perp {\boldsymbol \psi}_0 = {\boldsymbol \psi}_0$.  Applying $P^\perp$ to both sides of \eqref{BIGGAM8B} yields 
\begin{equation}\label{BIGGAM8B2}
i P^\perp H P^\perp (P^\perp {\boldsymbol \psi}_0) = \mu_1 P^\perp {\boldsymbol \psi}_0\ .
\end{equation}
The matrix $P^\perp H P^\perp$ has the matrix $H_P$ diagonalized in Lemma~\ref{HAMSYMDIAGVAR}  and hence for some $1 \leq \ell \leq N-2$, 
\begin{equation}\label{BIGGAM20}
\mu_1   := -i2\cos\left(\frac{\pi\ell}{N-1}\right)\ .
\end{equation}
and fixing a scalar multiple, 
\begin{equation}\label{BIGGAM21}
{\boldsymbol \psi}_0 =  (0,0,{\boldsymbol \varphi}_\ell) 
\end{equation}
where ${\boldsymbol \varphi}_\ell$ is given by \eqref{HPDIAGN1P}. 

Next,  applying $P$ to both sides of \eqref{BIGGAM8B} yields $P{\boldsymbol \psi}_1 = iPHP{\boldsymbol \psi}_0$.  Then by \eqref{BIGGAM21} and \eqref{HPDIAGN1P},
\begin{equation}\label{BIGGAM22}
P{\boldsymbol \psi}_1 =  i(0,({\boldsymbol \varphi}_\ell)_1,0\dots,0)  = i\sqrt{\frac{2}{N-1}}\sin\left(\frac{\pi \ell}{N-1}\right) (0,1,0,\dots,0) \ .
\end{equation}

As before, we obtain an equation for $\mu_2$ by applying $P^\perp$ to both sides of the first equation in  \eqref{BIGGAM8C}. This yields 
\begin{eqnarray*}
\mu_2 P^\perp {\boldsymbol \psi}_0   &=& iP^\perp H {\boldsymbol \psi}_1 - \mu_1 P^\perp {\boldsymbol \psi}_1\\
&=& iP^\perp H P{\boldsymbol \psi}_1+  (iP^\perp H  P^\perp{\boldsymbol \psi}_1  - \mu_1 P^\perp ) P^\perp {\boldsymbol \psi}_1\\
\end{eqnarray*}
Since $P^\perp {\boldsymbol \psi}_0 =  {\boldsymbol \psi}_0$, $\|P^\perp {\boldsymbol \psi}_0 \| = \|{\boldsymbol \psi}_0 \| = \|{\boldsymbol \varphi}_\ell\| =1$,  and then taking the inner product of both sides with $P^\perp {\boldsymbol \psi}_0$ yields
$$
\mu_2 =  i \langle {\boldsymbol \psi}_0, H P{\boldsymbol \psi}_1\rangle  = -({\boldsymbol \varphi}_\ell)_1^2 = -\frac{2}{N-1}\sin^2\left(\frac{\pi \ell}{N-1}\right) 
$$
This yields $N-2$ eigenvalues, $\mu_\ell(\epsilon)$, $1 \leq \ell \leq N-2$, given by
\begin{equation}\label{BIGGAM11}
\mu_\ell(\epsilon)  =   -\epsilon i2\cos\left(\frac{\pi\ell}{N-1}\right) - \epsilon^2 \frac{2}{N-1}\sin^2\left(\frac{\pi \ell}{N-1}\right)  + \mathcal{O}(\epsilon^3)\ .
\end{equation}
Now replacing $\epsilon$ by $\frac{1}{\gamma}$ and translating \eqref{BIGGAM10} and \eqref{BIGGAM11} into results about $-\gamma P + iH$ instead of  $-P + i\frac{1}{\gamma}H$ yields \eqref{BIGGAMMTHM1}  and \eqref{BIGGAMMTHM2}, and then \eqref{BIGGAMMTHM3} follows from \eqref{BIGGAMMTHM2}  and the definition of the spectral gap. 
\end{proof}

\bibliographystyle{unsrtnat}

\end{document}